\PassOptionsToPackage{unicode}{hyperref}
\PassOptionsToPackage{hyphens}{url}
\documentclass[
  12pt]{article}
\usepackage{xcolor}
\usepackage[top=1in,bottom=1in,right=1.25in,left=1.25in]{geometry}
\usepackage{amsmath,amssymb}
\usepackage{iftex}
\ifPDFTeX
  \usepackage[T1]{fontenc}
  \usepackage[utf8]{inputenc}
  \usepackage{textcomp} 
\else 
  \usepackage{unicode-math} 
  \defaultfontfeatures{Scale=MatchLowercase}
  \defaultfontfeatures[\rmfamily]{Ligatures=TeX,Scale=1}
\fi
\usepackage{lmodern}
\ifPDFTeX\else
\fi
\IfFileExists{upquote.sty}{\usepackage{upquote}}{}
\IfFileExists{microtype.sty}{
  \usepackage[]{microtype}
  \UseMicrotypeSet[protrusion]{basicmath} 
}{}
\makeatletter
\@ifundefined{KOMAClassName}{
  \IfFileExists{parskip.sty}{%
    \usepackage{parskip}
  }{
    \setlength{\parindent}{0pt}
    \setlength{\parskip}{6pt plus 2pt minus 1pt}}
}{
  \KOMAoptions{parskip=half}}
\makeatother
\usepackage{color}
\usepackage{fancyvrb}

\DefineVerbatimEnvironment{Highlighting}{Verbatim}{commandchars=\\\{\}}
\newenvironment{Shaded}{}{}

\newcommand{\CommentTok}[1]{\textcolor[rgb]{0.38,0.63,0.69}{\textit{#1}}}

\newcommand{\DataTypeTok}[1]{\textcolor[rgb]{0.56,0.13,0.00}{#1}}
\newcommand{\DecValTok}[1]{\textcolor[rgb]{0.25,0.63,0.44}{#1}}

\newcommand{\KeywordTok}[1]{\textcolor[rgb]{0.00,0.44,0.13}{\textbf{#1}}}
\newcommand{\NormalTok}[1]{#1}

\newcommand{\OtherTok}[1]{\textcolor[rgb]{0.00,0.44,0.13}{#1}}

\NewDocumentCommand\citeproctext{}{}
\NewDocumentCommand\citeproc{mm}{%
  \begingroup\def\citeproctext{#2}\cite{#1}\endgroup}
\makeatletter
 \let\@cite@ofmt\@firstofone
 \def\@biblabel#1{}
 \def\@cite#1#2{{#1\if@tempswa , #2\fi}}
\makeatother
\newlength{\cslhangindent}
\newlength{\csllabelwidth}
\newenvironment{CSLReferences}[2] 
 {\begin{list}{}{%
  \setlength{\itemindent}{0pt}
  \setlength{\leftmargin}{0pt}
  \setlength{\parsep}{0pt}
  \ifodd #1
   \setlength{\leftmargin}{\cslhangindent}
   \setlength{\itemindent}{-1\cslhangindent}
  \fi
  \setlength{\itemsep}{#2\baselineskip}}}
 {\end{list}}
\usepackage{calc}

\providecommand{\tightlist}{%
  \setlength{\itemsep}{0pt}\setlength{\parskip}{0pt}}
\usepackage[vvarbb, amsthm, cochineal, frenchmath, smallerops]{newtx}
\usepackage{lettrine}
\usepackage[utf8]{inputenc}
\usepackage{newunicodechar}
\usepackage{mathpartir}
\usepackage{array}
\usepackage{longtable}

\makeatletter
\newif\ifcodeblock
\newcommand{\cellchar}[1]{%
  \ifmmode #1\else
    \ifcodeblock
      \setbox\z@\hbox{x}\makebox[\wd\z@]{\ensuremath{#1}}%
    \else\ensuremath{#1}\fi
  \fi}
\makeatother
\newunicodechar{λ}{\cellchar{\lambda}}
\newunicodechar{Π}{\cellchar{\Pi}}
\newunicodechar{Σ}{\cellchar{\Sigma}}
\newunicodechar{∘}{\cellchar{\circ}}
\newunicodechar{∀}{\cellchar{\forall}}
\newunicodechar{→}{\cellchar{\to}}
\newunicodechar{≡}{\cellchar{\equiv}}
\newunicodechar{ℓ}{\cellchar{\ell}}
\newunicodechar{₀}{\cellchar{_0}}
\newunicodechar{₁}{\cellchar{_1}}
\newunicodechar{₂}{\cellchar{_2}}
\newunicodechar{₃}{\cellchar{_3}}
\newunicodechar{₄}{\cellchar{_4}}
\newunicodechar{₅}{\cellchar{_5}}
\newunicodechar{⁺}{\cellchar{^+}}
\newunicodechar{⊔}{\cellchar{\sqcup}}
\newunicodechar{⊤}{\cellchar{\top}}
\newunicodechar{≐}{\cellchar{\doteq}}
\newunicodechar{κ}{\cellchar{\kappa}}
\newunicodechar{Δ}{\cellchar{\Delta}}
\newunicodechar{Λ}{\cellchar{\Lambda}}
\newunicodechar{δ}{\cellchar{\delta}}
\newunicodechar{≤}{\cellchar{\leq}}
\newunicodechar{∈}{\cellchar{\in}}
\newunicodechar{∩}{\cellchar{\cap}}
\newunicodechar{¬}{\cellchar{\neg}}
\newunicodechar{∧}{\cellchar{\wedge}}
\newunicodechar{∨}{\cellchar{\vee}}
\newunicodechar{β}{\cellchar{\beta}}
\usepackage{hyperref}
\usepackage[capitalise]{cleveref}
\newtheorem{theorem}{Theorem}[section]
\newtheorem{proposition}[theorem]{Proposition}
\newtheorem{lemma}[theorem]{Lemma}
\newtheorem{corollary}[theorem]{Corollary}
\theoremstyle{definition}
\newtheorem{definition}[theorem]{Definition}
\newtheorem{example}[theorem]{Example}
\theoremstyle{remark}
\newtheorem{remark}[theorem]{Remark}

\newunicodechar{⊥}{\cellchar{\bot}}
\newunicodechar{⊕}{\cellchar{\oplus}}
\newunicodechar{⊙}{\cellchar{\odot}}
\newunicodechar{⇒}{\cellchar{\Rightarrow}}
\newunicodechar{×}{\cellchar{\times}}
\newunicodechar{∣}{\cellchar{\mid}}
\newunicodechar{⊗}{\cellchar{\otimes}}
\newunicodechar{𝟙}{\cellchar{\mathbb{1}}}
\newunicodechar{≅}{\cellchar{\cong}}
\newunicodechar{↪}{\cellchar{\hookrightarrow}}
\newunicodechar{↑}{\cellchar{\uparrow}}
\newunicodechar{↓}{\cellchar{\downarrow}}
\newunicodechar{⊢}{\cellchar{\vdash}}
\newunicodechar{‖}{\cellchar{\parallel}}
\newunicodechar{η}{\cellchar{\eta}}
\newunicodechar{ε}{\cellchar{\varepsilon}}
\newunicodechar{μ}{\cellchar{\mu}}
\newunicodechar{γ}{\cellchar{\gamma}}
\newunicodechar{χ}{\cellchar{\chi}}
\newunicodechar{φ}{\cellchar{\varphi}}
\newunicodechar{ρ}{\cellchar{\rho}}
\newunicodechar{σ}{\cellchar{\sigma}}
\newunicodechar{τ}{\cellchar{\tau}}
\newunicodechar{π}{\cellchar{\pi}}
\newunicodechar{ω}{\cellchar{\omega}}
\newunicodechar{ζ}{\cellchar{\zeta}}
\newunicodechar{ξ}{\cellchar{\xi}}
\newunicodechar{ι}{\cellchar{\iota}}
\newunicodechar{ψ}{\cellchar{\psi}}
\newunicodechar{α}{\cellchar{\alpha}}
\newunicodechar{Γ}{\cellchar{\Gamma}}
\newunicodechar{Θ}{\cellchar{\Theta}}
\newunicodechar{Ω}{\cellchar{\Omega}}
\newunicodechar{∅}{\cellchar{\emptyset}}
\newunicodechar{≠}{\cellchar{\neq}}
\newunicodechar{≥}{\cellchar{\geq}}
\newunicodechar{⟨}{\cellchar{\langle}}
\newunicodechar{⟩}{\cellchar{\rangle}}
\newunicodechar{ℕ}{\cellchar{\mathbb{N}}}
\newunicodechar{ℝ}{\cellchar{\mathbb{R}}}
\newunicodechar{∃}{\cellchar{\exists}}
\newunicodechar{∄}{\cellchar{\nexists}}
\newunicodechar{⊂}{\cellchar{\subset}}
\newunicodechar{⊃}{\cellchar{\supset}}
\newunicodechar{∪}{\cellchar{\cup}}
\newunicodechar{·}{\cellchar{\cdot}}
\newunicodechar{∫}{\cellchar{\int}}
\newunicodechar{∏}{\cellchar{\prod}}
\newunicodechar{∐}{\cellchar{\coprod}}
\newunicodechar{∷}{\cellchar{\mathbin{::}}}
\newunicodechar{∥}{\cellchar{\parallel}}
\newunicodechar{⁻}{\cellchar{^-}}
\newunicodechar{¹}{\cellchar{^1}}
\newunicodechar{′}{\cellchar{'}}
\usepackage{dashrule}
\usepackage{fourier-orns}
\usepackage{quiver}

\usepackage{fvextra}
\fvset{commandchars=\\\{\},fontsize=\footnotesize,breaklines,breakanywhere,breakafter=*,breaknonspaceingroup,formatcom=\codeblocktrue}
\DefineVerbatimEnvironment{Highlighting}{Verbatim}{commandchars=\\\{\},fontsize=\footnotesize,breaklines,breakanywhere,breakafter=*,breaknonspaceingroup,formatcom=\codeblocktrue}

\usepackage{tikz}
\usepackage{tikz-cd}
\usetikzlibrary{arrows.meta, calc, decorations.pathmorphing, decorations.markings, fit, positioning, shapes.geometric, backgrounds}

\newcommand{\unit}{\mathbf{1}}

\usepackage{fancyhdr}
\usepackage[explicit]{titlesec}

\titleformat{\section}{\normalfont\Large}{\aldine \enspace \thesection}{1ex}{#1}
\titlespacing{\section}{0pt}{1ex}{1em}

\titleformat{\subsection}{\normalfont\large}{\aldinesmall \enspace \thesubsection}{1ex}{#1}
\titlespacing{\subsection}{0pt}{1ex}{1em}

\titleformat{\subsubsection}[runin]{\normalfont\normalsize\bfseries}{$\S$ \enspace \thesubsubsection}{
    \ifstrempty{#1}{0pt}{1em}}{
    \ifstrempty{#1}{#1}{\guillemets{#1}}}
\titlespacing{\subsubsection}{0pt}{1ex}{1em}

\titleformat{\paragraph}[runin]{\normalfont\normalsize\bfseries}{}{0pt}{\guillemets{#1}}
\titlespacing{\paragraph}{0pt}{1ex}{1em}

\titleformat{\subparagraph}[runin]{\normalfont\normalsize\bfseries}{\lefthand}{1em}{#1}
\titlespacing{\subparagraph}{0pt}{1ex}{1em}

\renewcommand{\thesection}{\arabic{section}}
\renewcommand{\thesubsection}{\arabic{section}.\arabic{subsection}}
\renewcommand{\thesubsubsection}{\arabic{section}.\arabic{subsection}.\arabic{subsubsection}}

\newcommand{\secend}{\noindent\centerline{\Large \decotwo}\\}

\newcommand{\guillemets}[1]{\guillemetleft #1\guillemetright}

\usepackage{lipsum}
\usepackage{blindtext}

\theoremstyle{plain}

\theoremstyle{definition}
\newtheorem{axiom}[theorem]{Axiom}
\newtheorem{construction}[theorem]{Construction}
\theoremstyle{remark}

\crefname{conjecture}{Conjecture}{Conjectures}
\crefname{axiom}{Axiom}{Axioms}
\crefname{construction}{Construction}{Constructions}
\crefname{question}{Question}{Questions}
\crefname{definition}{Definition}{Definitions}
\crefname{remark}{Remark}{Remarks}
\crefname{example}{Example}{Examples}
\crefname{figure}{Figure}{Figures}
\crefname{lemma}{Lemma}{Lemmas}
\crefname{proposition}{Proposition}{Propositions}
\crefname{corollary}{Corollary}{Corollaries}
\crefname{appendix}{Appendix}{Appendices}
\makeatletter
\newcommand{\shareTheoremCounter}[1]{\AddToHook{env/#1/begin}{\crefalias{theorem}{#1}}}
\shareTheoremCounter{proposition}\shareTheoremCounter{lemma}\shareTheoremCounter{corollary}
\shareTheoremCounter{definition}\shareTheoremCounter{example}\shareTheoremCounter{remark}
\shareTheoremCounter{conjecture}\shareTheoremCounter{axiom}\shareTheoremCounter{construction}
\shareTheoremCounter{question}
\AddToHook{env/theorem/begin}{\global\let\cref@theorem@alias\relax}
\AddToHook{cmd/appendix/after}{\crefalias{section}{appendix}}
\makeatother

\newunicodechar{∞}{\cellchar{\infty}}
\newunicodechar{≃}{\cellchar{\simeq}}
\newunicodechar{●}{\cellchar{\bullet}}
\newunicodechar{∙}{\cellchar{\cdot}}
\newunicodechar{ₚ}{\cellchar{_p}}
\newunicodechar{ᵒ}{\cellchar{^o}}
\newunicodechar{ᵖ}{\cellchar{^p}}
\newunicodechar{₊}{\cellchar{_+}}
\newunicodechar{ν}{\cellchar{\nu}}
\newunicodechar{↦}{\cellchar{\mapsto}}
\newunicodechar{𝕀}{\cellchar{\mathbb{I}}}
\newunicodechar{ʳ}{\cellchar{^r}}
\newunicodechar{ᵉ}{\cellchar{^e}}
\newunicodechar{⌈}{\cellchar{\lceil}}
\newunicodechar{⌉}{\cellchar{\rceil}}
\newunicodechar{𝔸}{\cellchar{\mathbb{A}}}
\newunicodechar{ˡ}{\cellchar{^l}}
\newunicodechar{ε}{\cellchar{\varepsilon}}
\newcommand{\paperepigraph}[2]{%
  \begin{flushright}\begin{minipage}{0.62\textwidth}\raggedleft\itshape #1\\[0.6ex]
  \normalfont\small --- #2\end{minipage}\end{flushright}\vspace{1.5ex}}

\newcommand{\Prop}{\mathsf{Prop}}
\newcommand{\U}{\mathcal{U}}
\newcommand{\Id}{\mathsf{Id}}
\newcommand{\fib}{\mathsf{fib}}
\newcommand{\GI}{\mathsf{Gl}}
\newcommand{\Endo}{\mathsf{End}}
\newcommand{\Hm}{\mathsf{Hom}}
\newcommand{\Tp}{\mathsf{Top}}
\newcommand{\Str}{\mathsf{S}}
\newcommand{\can}{\mathsf{can}}
\newcommand{\Comp}{\mathsf{Comp}}
\newcommand{\Fam}{\mathsf{Fam}}
\newcommand{\Yon}{\mathsf{Yon}}
\newcommand{\PA}{\mathsf{PA}_{\U}}
\newcommand{\Axinf}{\mathsf{Ax}_\infty}

\newcommand{\ap}{\mathsf{ap}}
\newcommand{\refl}{\mathsf{refl}}
\newcommand{\const}{\mathsf{const}}
\newcommand{\isContr}{\mathsf{isContr}}
\newcommand{\isProp}{\mathsf{isProp}}
\newcommand{\Partial}{\mathsf{Partial}}
\newcommand{\Oracle}{\mathsf{Oracle}}
\newcommand{\restr}{\mathsf{restrict}}
\newcommand{\SST}{\mathsf{SST}}

\newcommand{\T}{\mathbb{T}}
\newcommand{\I}{\mathbb{I}}
\newcommand{\Hott}{\mathsf{HoTT}}
\usepackage{bookmark}
\IfFileExists{xurl.sty}{\usepackage{xurl}}{} 
\makeatletter
\@ifundefined{xmpquote}{}{}
\makeatother
\hypersetup{
  hidelinks,
  pdfcreator={LaTeX via pandoc}}

\title{\Large\decothreeleft\aldineright\decotwo\floweroneleft~~\LARGE Coherence from Cayley\Large~~\floweroneright\decotwo\aldineleft\decothreeright}
\usepackage{etoolbox}
\makeatletter
\providecommand{\subtitle}[1]{
  \apptocmd{\@title}{\par {\large #1 \par}}{}{}
}
\makeatother
\subtitle{A Solution to the Coherence Problem in Homotopy Type Theory\\(plus one axiom)}
\author{\lefthand~~Corinthia Beatrix Aberlé~~\righthand\\ \small Carnegie Mellon University\\ \small\texttt{caberle@andrew.cmu.edu}}
\date{December 2026}

\begin{document}
\maketitle
\begin{abstract}
We give a construction in homotopy type theory (HoTT) extended with Jem
Lord's Parametricity Axiom \(\mathsf{PA}_\mathcal{U}\) that defines
infinitely coherent structures, including \(\infty\)-semicategories,
\(\infty\)-semigroups, and semi-simplicial types. The key observation is
that the \((n+1)\)-dimensional associativity data of an
\(\infty\)-semicategory are exactly those that satisfy a higher analogue
of Cayley's theorem over their \(n\)-dimensional data, a pattern we call
the \emph{Cayley recursion}. To state it uniformly in \(n\), we define
homomorphisms of structures as sections of collages fibred over
propositions, and require that the universe itself carry the
corresponding structure at every level. \(\mathsf{PA}_\mathcal{U}\)
ensures that these homomorphisms are the homotopy-coherent ones, and
that the structures required of the universe are unique. We prove, for
every \(n\), that a structure of level \(n\) is a composition law with
fillers for the associahedral cells \(K_3, \dots, K_{n+2}\), and that
the resulting \(n\)-truncated semi-simplicial types are the usual towers
of families over boundaries. Both proofs are formalized in Agda, each as
a single theorem of two-level type theory. We then construct, in bare
HoTT, a subuniverse
\(\mathcal{U}_{\mathsf{Prop}} \subseteq \mathcal{U}\) that satisfies the
Parametricity Axiom, and that HoTT cannot prove to differ from
\(\mathcal{U}\): \(\mathsf{PA}_\mathcal{U}\) says exactly that it is all
of \(\mathcal{U}\). So HoTT can already define \(\infty\)-semicategories
and \(\infty\)-semigroups over \(\mathcal{U}_{\mathsf{Prop}}\), and our
construction of semi-simplicial types additionally goes through there if
weak excluded middle is assumed to fail. On this basis, we propose a
synthetic method whereby axioms such as \(\mathsf{PA}_\mathcal{U}\)
serve to ``unlock'' the latent higher-dimensional coherences of type
theory.
\end{abstract}

\secend

\pagebreak

\paperepigraph{All that is transient is parable only;\\ the unattainable here becomes reality;\\ the indescribable here is done;}{Goethe, \emph{Faust, Part Two}, 1832}

\section{Introduction}\label{sec:intro}

\lettrine{U}{nivalence is an unlocking principle.} Without it, the
identity types of intensional Martin-Löf type theory (MLTT) already give
rise to the structure of higher groupoids (\citeproc{ref-HoTTBook}{The
Univalent Foundations Program 2013}), but cannot prove that this
structure is non-trivial. Adding univalence to MLTT allows one to
recognize non-trivial higher groupoid structures, effectively
``unlocking'' the higher-dimensional content inherent in the identity
types.

It is natural to ask whether the same is possible for other higher
structures one may wish to work with in HoTT: \(\infty\)-categories,
\(A_\infty\)-spaces, and the like. Voevodsky's problem of defining
\emph{semi-simplicial types} in HoTT is the prototypical example: define
a single family \(\mathsf{SST}\) whose instances at each numeral
\(\lceil n \rceil\) are provably equivalent to the type of
\(n\)-truncated semi-simplicial types. The latter are easy to write down
one \(n\) at a time and notoriously hard---some have even said
impossible---to define uniformly for all \(n\) within HoTT itself. The
same problem arises for \(A_\infty\)-spaces, for
\((\infty,1)\)-categories, and for most of the higher-categorical
structures one would like to reason about synthetically. Known
workarounds either pass to a two-level type theory
(\citeproc{ref-AltenkirchCapriottiKraus2016}{Altenkirch et al. 2016};
\citeproc{ref-Voevodsky2013HTS}{Voevodsky 2013}), where a layer of
strict equality lets one write down the infinite tower directly, or move
to more intricate type theories defined for the purpose
(\citeproc{ref-KolomatskaiaShulman2023}{Kolomatskaia and Shulman 2023};
\citeproc{ref-RiehlShulman2017}{Riehl and Shulman 2017};
\citeproc{ref-GratzerWeinbergerBuchholtz2024}{Gratzer et al. 2024}). In
all cases, the judgmental structure of HoTT, and its semantics in
\(\infty\)-topoi (\citeproc{ref-Shulman2019}{Shulman 2019}), are
changed.

The purpose of the present paper is to exhibit an \emph{axiomatic}
extension of HoTT that defines such infinitely coherent structures
uniformly, where to our knowledge no such extension was known prior to
the month in which this paper was written (December 2026).\footnote{We
  do not, strictly speaking, claim our construction to be the
  \emph{first} of this kind: during the same month, Ulrik Buchholtz gave
  at least two others, one of which also uses Lord's Parametricity
  Axiom. Ours was found independently of these; see \cref{sec:related}.}
Our extension is by a single axiom, Jem Lord's \emph{Parametricity
Axiom} \(\mathsf{PA}_\mathcal{U}\) (\citeproc{ref-Lord2026PA}{Lord
2026}). We moreover show that HoTT itself already possesses a
subuniverse \(\mathcal{U}_{\mathsf{Prop}} \subseteq \mathcal{U}\)
satisfying this axiom, over which one can therefore define infinitely
coherent structures (for semi-simplicial types, our construction also
uses the negation of weak excluded middle), although HoTT cannot on its
own prove that this subuniverse contains many of the ``interesting''
types (higher inductive types, etc.) that one would typically wish to
define such structures over. The Parametricity Axiom, which is
equivalent to the statement that \(\mathcal{U}_{\mathsf{Prop}}\) is the
whole universe \(\mathcal{U}\), thus serves as a way to ``unlock'' such
infinitely coherent structures for application to the full universe of
types, just as univalence serves to unlock their \(\infty\)-groupoidal
structure. In closing, we outline a synthetic programme based on
\emph{parametric universes}, that is, universes that satisfy the
Parametricity Axiom, and on the steps by which more types can be placed
in them, from bare HoTT to HoTT extended with
\(\mathsf{PA}_\mathcal{U}\). This allows one to canvass the range of
semantic domains in which HoTT can be interpreted while retaining
control over the higher-coherent structures that can be defined at each
step.

The constructions of this paper have been formalized in Agda
\texttt{-\/-without-K}, extended only with postulates for univalence,
function extensionality, and the Parametricity Axiom. We have also
formalized proofs that they agree with the expected homotopy-coherent
definitions at every level: a structure of level \(n\) is a composition
law with fillers for the associahedral cells
\(\mathsf{K}_3, \dots, \mathsf{K}_{n+2}\) (\cref{thm:correct}), and the
semi-simplicial types truncated at degree \(N\) are the usual towers of
families over boundaries (\cref{thm:sst-all}). Each of these is a single
theorem about all numerals, stated and proved in two-level type theory
(via Agda's \texttt{-\/-two-level} flag), with the standard further
assumption of function extensionality for the outer equality. In
particular, \(N \mapsto \SST_{\leq N}\) is a single family of the kind
that Voevodsky's problem asks for, over a universe that satisfies the
Parametricity Axiom.

\subsection{Cayley's theorem as a strictification}

Our starting point is a very old observation. Every semigroup
\((X, \otimes)\) maps, by its left-regular representation \[
L : X \to \Endo(X), \qquad L(x) := x \otimes {-},
\] homomorphically into the monoid of its own endomorphisms. For a
monoid the map is injective, which is Cayley's theorem in its form for
monoids (\citeproc{ref-Cayley1854}{Cayley 1854}), and for a group the
codomain \(\Endo(X)\) is replaced with the symmetric group
\(\mathsf{Sym}(X)\) of endo-bijections on \(X\), which is the classical
form of Cayley's
theorem.\footnote{For a semigroup, $L$ need not be injective: in a right-zero semigroup, where $x \otimes y = y$, every $L(x)$ is the identity. The recursion below uses only the homomorphism property.}
In all cases, what matters for our purposes is that the target is
\emph{strictly} associative. In type theory, composition of functions is
associative by \(\beta\eta\) judgmental equality, with no propositional
witness required other than \(\mathsf{refl}\). Moreover, the
associativity of \(\otimes\) is not merely preserved by \(L\); it is
\emph{equivalent} to the homomorphism law for \(L\): \[
L(x \otimes y) = L(x) \circ L(y) \quad\iff\quad \forall w.\ (x \otimes y) \otimes w = x \otimes (y \otimes w).
\]

In other words, Cayley's theorem is not merely a useful property of
semigroups, monoids, and groups; it is a \emph{characteristic} of them
and the coherence they exhibit. A set with a binary operation is a
semigroup exactly when its left-regular map is a homomorphism into
\((\Endo(X), \circ)\); one with a two-sided unit is a monoid exactly
when the map is a homomorphism of monoids; and a monoid is a group
exactly when the map lands in the automorphisms. Since the map of a
monoid is injective, and every semigroup embeds in a monoid by adjoining
a unit, the semigroups, monoids, and groups are, up to isomorphism,
exactly the semigroups and monoids of functions under composition and
the groups of bijections. Among essentially algebraic structures, the
Yoneda lemma does the same for semicategories, categories, and
groupoids: they are exactly the structures of functions between sets
under composition, and of bijections for groupoids. One is tempted to
say that this result captures the \emph{essence} of these
structures---categories and their ilk abstract the compositional
behavior of functions, and we find, via Cayley and Yoneda, that these
abstractions are exact. This is the property that any higher analogue of
these structures must keep, and which the higher analogues defined here
indeed keep.

\begin{figure}[ht]
\centering
\begin{tikzcd}[column sep=large, row sep=large]
X \times X \arrow[r, "\otimes"] \arrow[d, "L \times L"'] \arrow[dr, phantom, "\scriptstyle\varphi\ \Downarrow"] & X \arrow[d, "L"] \\
\Endo(X) \times \Endo(X) \arrow[r, "\circ"'] & \Endo(X)
\end{tikzcd}
\qquad\qquad
\begin{tikzcd}[row sep=large]
(x \otimes y) \otimes w \arrow[d, equal, "{\varphi(x,y)(w)}"] \\
x \otimes (y \otimes w)
\end{tikzcd}
\caption{The first step of the Cayley recursion. A homotopy $\varphi$ filling the square (left) is, pointwise, an associator (right). The bottom edge is strictly associative.}
\label{fig:cayley-square}
\end{figure}
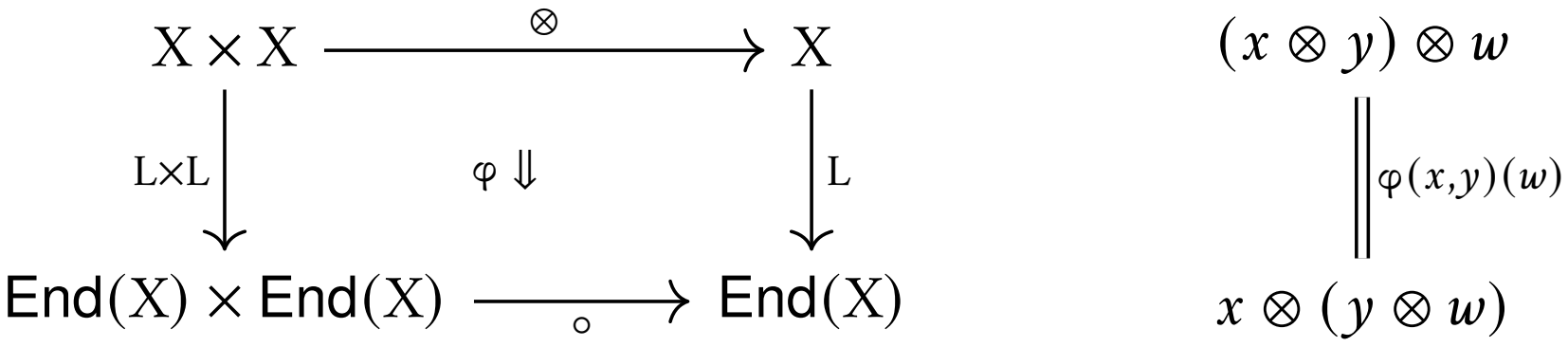

In HoTT, where \(X\) is an arbitrary type, the left-hand side of the
above equivalence is \emph{structure}, not (merely) property: a homotopy
\(\varphi : \prod_{x,y} L(x \otimes y) = L(x) \circ L(y)\) is, by
function extensionality, precisely an associator. Cayley's theorem thus
trades a coherence problem on \(X\) for a homomorphism problem into a
target with no coherence problem at all. This suggests a recursion
(\cref{fig:cayley-square}).

\begin{construction}[The Cayley recursion, informally]\label{con:informal}

Let \(\mathsf{S}_0(X)\) be the type of binary operations on \(X\). Given
\(\mathsf{S}_n\), together with its notion of homomorphism and a
canonical \(\mathsf{S}_n\)-structure \(\can_n\) on each strict target
\(\Endo(X)\), let an \(\mathsf{S}_{n+1}\)-structure on \(X\) be an
\(\mathsf{S}_n\)-structure \(s\) together with the data extending
\(L : (X, s) \to (\Endo(X), \can_n)\), viewed as an
\(\mathsf{S}_{n-1}\)-homomorphism with its data from the previous step
(if \(n > 0\)), to an \(\mathsf{S}_n\)-homomorphism, i.e.~such that only
the \emph{top cell} of its homomorphism data is new.

\end{construction}

The last clause matters, and getting it right is the first technical
point of the paper (\cref{sec:informal}). Once it is right, the
recursion produces exactly Stasheff's associahedral coherences
(\citeproc{ref-Stasheff1963}{Stasheff 1963})
(\cref{thm:correct,prop:cayley-facets}). The reason is that the
homomorphism data for \(L\) is shaped like a \emph{multiplihedron}, and
the strictness of the target collapses each multiplihedron onto the next
associahedron (\cref{fig:hex-pent}).

\subsection{Internalizing the recursion}

To run this recursion inside type theory, two things are needed that
HoTT does not obviously provide.

The first is a \emph{uniform} notion of homomorphism. Each level of the
recursion introduces a new kind of structure, and we need, for each, the
type of homomorphisms between two such structures along a given map. For
ordinary algebraic structures one can read this off from the signature,
and the relational interpretation of type theory
(\citeproc{ref-Reynolds1983}{Reynolds 1983}) does so in general, but
only externally, by induction on syntax. Internally we have only the
structure family \(\mathsf{S} : \mathcal{U} \to \mathcal{U}_1\) itself,
an opaque function. Our answer is to take the homomorphism data along
\(f : X \to Y\) to be the type of \emph{sections} of \(\mathsf{S}\) over
a collage \[
\GI_f(p) := \textstyle\sum_{y : Y} (p \to \fib_f(y)) \qquad (p : \Prop),
\] which interpolates between \(X\) (at \(p = \top\)) and \(Y\) (at
\(p = \bot\)). The definition makes sense for any \(\mathsf{S}\)
whatsoever. What makes it \emph{correct} is that \(\Prop\) behaves, for
small types, like a directed interval. This is exactly what Jem Lord's
Parametricity Axiom \(\PA\) (\citeproc{ref-Lord2025}{Lord 2025},
\citeproc{ref-Lord2026PA}{2026}) provides: every map from \(\Prop\) into
a small type is constant.

The second is a supply of \emph{canonical structures} on the strict
targets, uniformly in \(n\). At each numeral, the canonical
\(\mathsf{S}_n\)-structure on \(\Endo(X)\) is built from reflexivities.
But the recursion needs these structures as a single function of an
internal natural number, and it needs them to be unique, so that nothing
depends on a choice. \(\PA\) provides this too (\cref{thm:axinf}). Under
\(\PA\) the universe is a \emph{uniform category}: for every \(k\),
internally, the polymorphic \(k\)-fold compositions of functions are
unique
(\cref{thm:uniform}).\footnote{Readers familiar with the literature on parametricity will recognize the $k=0$ case as the usual proof that the type of the polymorphic identity function is uniquely inhabited.}
A \emph{dimension theorem}, which tracks the dimension and the arity of
each new coherence cell, then shows that the canonical towers are unique
at every level.

\subsection{Outline}

\Cref{sec:informal} develops the recursion informally, explains the
double-counting problem and its repair, and shows how the pentagon
emerges from a hexagon. \Cref{sec:collage} introduces collages over
\(\Prop\), the hom operator, and Lord's axiom, and proves the
structure-homomorphism principles used subsequently.
\Cref{sec:recursion} gives the recursion in type theory, constructs the
canonical towers from \(\PA\), and proves correctness, first at levels
1, 2, and 3, and then at every level. \Cref{sec:instances} specializes
to \(\infty\)-semigroups, \(\infty\)-semicategories, and semi-simplicial
types, and compares the last with the standard definition in every
degree. \Cref{sec:coherence} returns to the coherence problem, shows
that HoTT possesses a universe satisfying the Parametricity Axiom, and
outlines a synthetic method based on such universes. \Cref{sec:related}
discusses related work, and \cref{sec:agda} describes the formalization,
followed by a statement of how AI was used in this work.
\Cref{app:level2,app:level3} contain the computations at levels 2 and 3.

\section{The Cayley recursion, informally}\label{sec:informal}

\textbf{Setting.} We work in intensional Martin-Löf type theory with a
univalent universe \(\mathcal{U}\) closed under the usual type formers
along with inductive and higher inductive types, i.e.~the setting of
``book HoTT'' (\citeproc{ref-HoTTBook}{The Univalent Foundations Program
2013}).\footnote{We follow the standard informal practice of suppressing
  universe levels and size issues in this paper. We subscript the
  universe \(\mathcal{U}\) wherever a larger universe
  (e.g.~\(\mathcal{U}_1\)) is needed, and leave more complex universe
  level arithmetic to Agda.} In this section, we work with one object
(semigroups); the general case of semicategories is identical with more
indices. The goal is to see what the recursion \emph{should} produce
before building the machinery that makes it feasible.

\subsection{Level one}

A level-0 structure on a type \(X\) is a binary operation \(\otimes\),
and a homomorphism of level-0 structures
\(f : (X, \otimes) \to (Y, \otimes)\) is a homotopy
\(f(x \otimes y) = f(x) \otimes f(y)\). The strict target
\(\Endo(X) := X \to X\) carries the level-0 structure
\(\can_0 := \circ\). Following \cref{con:informal}, a level-1 structure
on \(X\) is then a level-0 structure \(\otimes\) together with a
homomorphism structure on \(L : X \to \Endo(X)\), i.e.~a homotopy \[
\varphi : \textstyle\prod_{x, y : X} L(x \otimes y) = L(x) \circ L(y).
\] There is no lower homomorphism data for the top cell to be compared
against, so the whole of \(\varphi\) is new. By function extensionality,
\(\varphi\) is a family of paths
\((x \otimes y) \otimes w = x \otimes (y \otimes w)\), i.e.~an
associator (\cref{fig:cayley-square}). So level-1 structures are
\(A_3\)-structures (non-unital \(H\)-spaces with an associator, in
Stasheff's indexing), as they should be. \Cref{thm:level1} makes this
precise and formal.

\subsection{Level two, and the problem of double counting}\label{sec:double-counting}

At the next level, the naïve version of \cref{con:informal}, without its
last clause, goes wrong. A level-1 homomorphism
\(f : (X, \otimes, \alpha) \to (Y, \otimes, \alpha)\) consists of a
homotopy \(\varphi_f : f(x \otimes y) = f(x) \otimes f(y)\)
\emph{together with} a 2-cell relating \(\alpha\), \(\varphi_f\), and
\(\alpha\) along the familiar hexagon. The strict target \(\Endo(X)\)
carries the canonical level-1 structure \(\can_1 := (\circ, \refl)\). If
we now define a level-2 structure to be a level-1 structure
\((\otimes, \alpha)\) together with an arbitrary level-1 homomorphism
structure on \(L : (X, \otimes, \alpha) \to (\Endo(X), \can_1)\), then
the data includes a \emph{second} homotopy
\(\varphi_L : L(x \otimes y) = L(x) \circ L(y)\), which is a second
associator, a priori unrelated to the first. The recursion has counted
the associator twice! Worse still, the double count makes the naïve type
too big, as the following example shows.

\begin{example}[Overcounting on $K(A,1)$]\label{ex:KA1}

Let \(A\) be an abelian group and \(X := K(A,1)\), with its
multiplication \(\otimes\) as an abelian group object, and let
\(\alpha_0\) be its canonical associator. The loop spaces of \(X\) are
all canonically \(A\), a set, and \(X^3\) is connected. So any two
associators for \(\otimes\) differ by a constant \(c : A\), and every
associator, including any candidate for the second associator
\(\varphi_L\), has the form \(\alpha_0 + c\). The hexagon relating
\(\alpha\), \(\varphi_L\), and \(\refl\) (\cref{fig:hex-pent}, top) has
one \(\alpha\)-edge and two \(\varphi_L\)-edges on one side, and two
\(\varphi_L\)-edges on the other, so the \(c\)-contributions of the
\(\varphi_L\)-edges cancel in \(A\). Taking \(\alpha := \alpha_0\) and
\(\varphi_L := \alpha_0 + c\), the hexagon therefore reduces to the
pentagon for \(\alpha_0\), which holds, and every \(c : A\) gives a
solution. The same count shows that \(\alpha\) itself is forced to be
\(\alpha_0\). So, over the fixed multiplication \(\otimes\), the naïve
level-2 type is equivalent to \(A\), whereas the type of
\(A_4\)-structures extending \(\otimes\) is contractible.

\end{example}

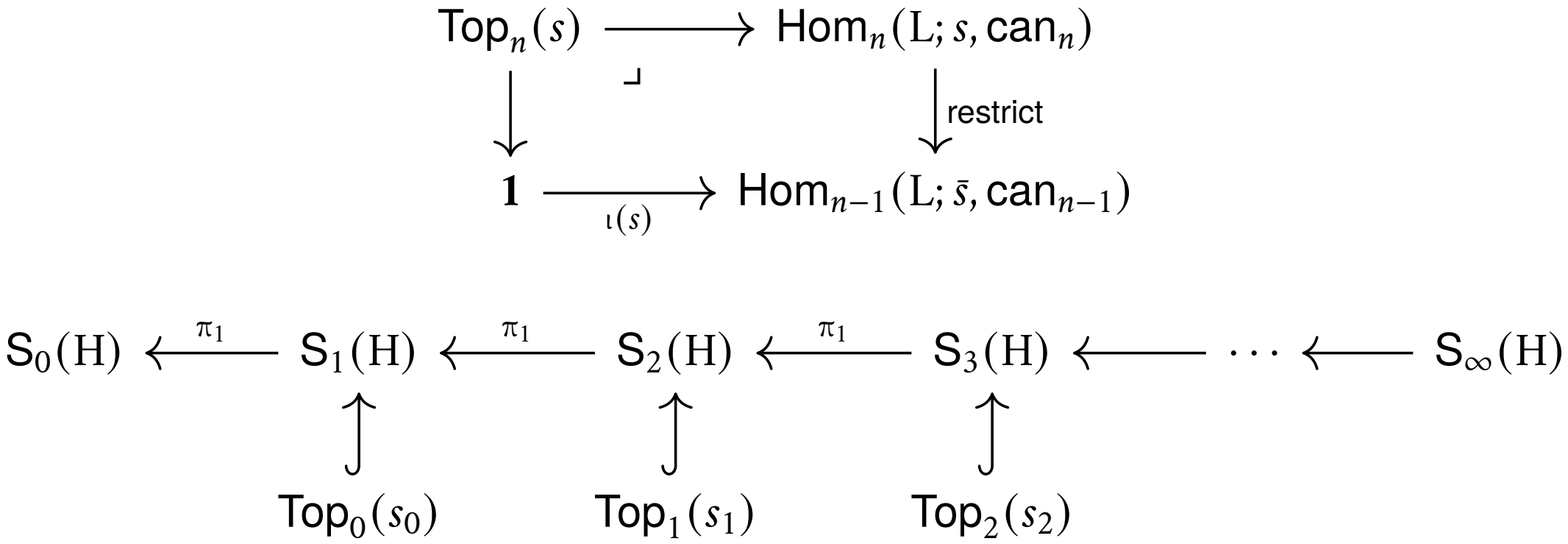
\begin{figure}[ht]
\centering
\begin{tikzcd}
\Tp_n(s) \arrow[r] \arrow[d] \arrow[dr, phantom, "\lrcorner", very near start] & \Hm_n(L; s, \can_n) \arrow[d, "\restr"] \\
\unit \arrow[r, "\iota(s)"'] & \Hm_{n-1}(L; \bar s, \can_{n-1})
\end{tikzcd}
\\[3ex]
\begin{tikzcd}[column sep=normal]
\Str_0(H) & \Str_1(H) \arrow[l, "\pi_1"'] & \Str_2(H) \arrow[l, "\pi_1"'] & \Str_3(H) \arrow[l, "\pi_1"'] & \cdots \arrow[l] & \Str_\infty(H) \arrow[l] \\
& \Tp_0(s_0) \arrow[u, hook] & \Tp_1(s_1) \arrow[u, hook] & \Tp_2(s_2) \arrow[u, hook] & &
\end{tikzcd}
\caption{Top: the new data at level $n+1$ is the fibre of restriction over the hom data $\iota(s)$ that $s$ already provides ($\bar s$ is $s$ with its top layer forgotten). Bottom: the resulting tower, with $\Str_{n+1}(H) = \sum_{s : \Str_n(H)} \Tp_n(s)$, so that the fibre of each projection is a type of top cells.}
\label{fig:tower}
\end{figure}

The repair is to count only the top cell. A level-1 structure
\(s = (\otimes, \alpha)\) \emph{already provides} the level-0
homomorphism data \(\iota(s) := \alpha\) for \(L\), read as the homotopy
\(\varphi\) above. The new data at level 2 should be a level-1
homomorphism structure on \(L\) \emph{extending} \(\iota(s)\). In
general, write \(\Hm_n(L; s, \can_n)\) for the type of level-\(n\)
homomorphism structures on \(L\) from \(s\) to \(\can_n\), and
\(\restr : \Hm_n \to \Hm_{n-1}\) for the map forgetting the top layer.
Then the new data over a level-\(n\) structure \(s\) is the fibre \[
\Tp_n(s) := \fib_{\restr}(\iota(s)),
\] as in \cref{fig:tower}.

Each \(\mathsf{S}_{n+1}\)-structure \((s, t)\) then provides
\(\iota(s, t) := \pi_1(t) : \Hm_n(L; s, \can_n)\) for the next level, so
the recursion closes up. With this repair, the \(K(A,1)\) example
collapses as it should: \(\varphi_L\) is forced to be \(\alpha\).

\subsection{The pentagon from a hexagon}\label{sec:level2}

\begin{figure}[ht]
\centering
\begin{tikzpicture}[
  v/.style={font=\small, inner sep=3pt},
  e/.style={->, >=Stealth, shorten >=1pt, shorten <=1pt},
  lab/.style={font=\scriptsize, inner sep=2pt}]
  \node[v] (h1) at (-3.6, 0)   {$L((xy)z)$};
  \node[v] (h2) at (-1.8, 1.7) {$L(x(yz))$};
  \node[v] (h3) at (1.8, 1.7)  {$Lx \circ L(yz)$};
  \node[v] (h4) at (3.6, 0)    {$Lx \circ (Ly \circ Lz)$};
  \node[v] (h5) at (1.8, -1.7) {$(Lx \circ Ly) \circ Lz$};
  \node[v] (h6) at (-1.8, -1.7){$L(xy) \circ Lz$};
  \draw[e] (h1) -- node[lab, above left] {$L(\alpha_{x,y,z})$} (h2);
  \draw[e] (h2) -- node[lab, above] {$\varphi_{x,yz}$} (h3);
  \draw[e] (h3) -- node[lab, above right] {$Lx \circ \varphi_{y,z}$} (h4);
  \draw[e] (h1) -- node[lab, below left] {$\varphi_{xy,z}$} (h6);
  \draw[e] (h6) -- node[lab, below] {$\varphi_{x,y} \circ Lz$} (h5);
  \draw[e, dashed, red!70!black] (h5) -- node[lab, below right, red!70!black] {$\alpha^{\Endo} = \refl$} (h4);
  \node[font=\small] at (0,0) {$\Downarrow$ top cell};
  \node[font=\small, anchor=west] at (-6.6,1.7) {$J_3$};
  \draw[-{Stealth[length=3mm]}, line width=0.8pt] (0,-2.35) -- node[right, font=\small, align=left] {collapse $\alpha^{\Endo}$, evaluate at $w$} (0,-3.35);
  \begin{scope}[shift={(0,-5.4)}]
  \node[v] (p1) at (-3.6, 0)   {$((xy)z)w$};
  \node[v] (p2) at (-1.8, 1.7) {$(x(yz))w$};
  \node[v] (p3) at (1.8, 1.7)  {$x((yz)w)$};
  \node[v] (p4) at (3.6, 0)    {$x(y(zw))$};
  \node[v] (p5) at (0, -1.7)   {$(xy)(zw)$};
  \draw[e] (p1) -- node[lab, above left] {$\alpha_{x,y,z}\, w$} (p2);
  \draw[e] (p2) -- node[lab, above] {$\alpha_{x,yz,w}$} (p3);
  \draw[e] (p3) -- node[lab, above right] {$x\, \alpha_{y,z,w}$} (p4);
  \draw[e] (p1) -- node[lab, below left] {$\alpha_{xy,z,w}$} (p5);
  \draw[e] (p5) -- node[lab, below right] {$\alpha_{x,y,zw}$} (p4);
  \node[font=\small] at (0,0.1) {$\Downarrow$ $\mathsf{Pent}$};
  \node[font=\small, anchor=west] at (-6.6,1.7) {$K_4$};
  \end{scope}
\end{tikzpicture}
\caption{At level 2, the top cell for $L$ fills a hexagon, the multiplihedron $J_3$ (top). The edge labeled by the target's associator is reflexivity, because composition in $\Endo(X)$ is strictly associative. Collapsing it and evaluating at a fourth argument $w$ gives the associahedron $K_4$, Mac Lane's pentagon (bottom). Here $\varphi = \iota(s) = \alpha$, so every edge of the pentagon is an instance of $\alpha$.}
\label{fig:hex-pent}
\end{figure}
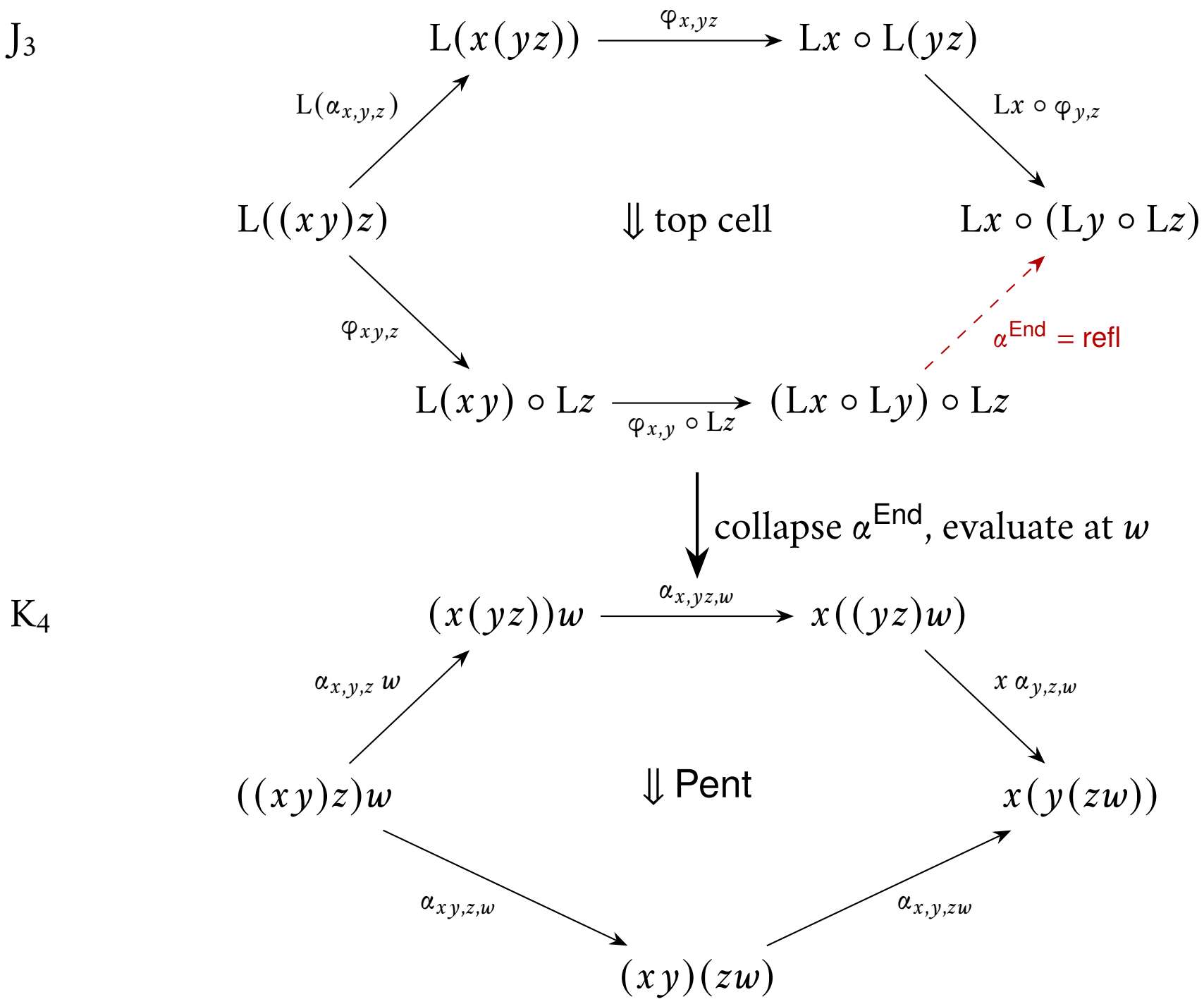

Let us see what the repaired recursion produces at level 2. Over
\(s = (\otimes, \alpha)\), a top cell is a 2-cell filling the hexagon
whose six edges are \[
L(\alpha_{x,y,z}), \quad \varphi_{x, yz}, \quad L(x) \circ \varphi_{y,z}, \quad \varphi_{xy, z}, \quad \varphi_{x,y} \circ L(z), \quad \alpha^{\Endo}_{L x, L y, L z},
\] where \(\varphi := \iota(s) = \alpha\) and \(\alpha^{\Endo}\) is the
associator of the canonical structure on \(\Endo(X)\). Since composition
of functions is strictly associative, \(\alpha^{\Endo} = \refl\), and
that edge collapses. Evaluating the remaining five edges at an extra
argument \(w\) turns them into the five edges of Mac Lane's pentagon on
the four letters \(x, y, z, w\) (\citeproc{ref-MacLane1963}{Mac Lane
1963}), as shown in \cref{fig:hex-pent}. The type of top cells is, up to
exchanging the two sides and reassociating a path composite, the type
\(\mathsf{Pent}(\otimes, \alpha)\) of fillers of this pentagon.
\Cref{thm:level2}, where this type is displayed, makes this a theorem,
and \cref{app:level2} gives the computation in full.

\subsection{The general pattern: multiplihedra collapse onto associahedra}\label{sec:stasheff}

The level-2 picture outlined above generalizes to all dimensions. An
\(A_\infty\)-map \(f : A \to B\) of \(A_\infty\)-spaces has higher
homotopies parametrized by Stasheff's multiplihedra \(J_k\)
(\citeproc{ref-Stasheff1970}{Stasheff 1970};
\citeproc{ref-Forcey2008a}{Forcey 2008a}). The facets of \(J_k\) come in
two kinds. Facets of the first kind, \(J_{k-j+1} \times K_j\) for
\(2 \leq j \leq k\), correspond to multiplying a block of \(j\)
consecutive inputs in the source \emph{before} applying \(f\). Facets of
the second kind, \(K_r \times J_{i_1} \times \cdots \times J_{i_r}\)
with \(r \geq 2\) and \(i_1 + \cdots + i_r = k\), correspond to
multiplying \(r\) outputs of \(f\) in the target \emph{afterwards}. When
the target is strictly associative, every facet of the second kind with
\(r \geq 3\) is degenerate, because the \(K_r\)-factor is filled by
reflexivities. The multiplihedron then collapses onto the associahedron
\(K_{k+1}\), which is a classical observation
(\citeproc{ref-Stasheff1970}{Stasheff 1970};
\citeproc{ref-Forcey2008a}{Forcey 2008a}). In the Cayley recursion the
surviving facets match up with the facets of \(K_{k+1}\) as follows.

\begin{proposition}[Facet correspondence]\label{prop:facets}

Let \(f = L : X \to \Endo(X)\) and label the inputs of \(J_k\) by
\(x_1, \dots, x_k\), and the vertices of \(K_{k+1}\) by bracketings of
\(x_1 \cdots x_k\, w\), where \(w\) is the argument at which \(L\)'s
output is evaluated. Then the nondegenerate facets of \(J_k\) (strict
target) correspond bijectively to the facets of \(K_{k+1}\):

\begin{enumerate}
\def\labelenumi{\arabic{enumi}.}
\tightlist
\item
  a facet \(J_{k-j+1} \times K_j\) of the first kind, multiplying the
  block \(x_{i+1} \cdots x_{i+j}\) in the source, corresponds to the
  facet of \(K_{k+1}\) for the same block, which does not contain \(w\);
\item
  a facet \(K_2 \times J_i \times J_{k-i}\) of the second kind,
  \(1 \leq i \leq k-1\), which composes \(L(x_1 \cdots x_i)\) with
  \(L(x_{i+1} \cdots x_k)\), corresponds to the facet of \(K_{k+1}\) for
  the block \(x_{i+1} \cdots x_k\, w\), which contains \(w\);
\item
  the facets \(K_r \times \prod_j J_{i_j}\) with \(r \geq 3\) are
  degenerate.
\end{enumerate}

\end{proposition}

\begin{proof}

A facet of \(K_{k+1}\) is a block of between \(2\) and \(k\) consecutive
letters of the word \(x_1 \cdots x_k\, w\). Blocks not containing \(w\)
are blocks of \(x\)'s of length \(j\), \(2 \leq j \leq k\), and
correspond to facets of the first kind. Blocks containing \(w\) have the
form \(x_{i+1} \cdots x_k\, w\) with \(1 \leq i \leq k-1\), since a
block must be proper and of length at least two. Evaluating
\(L(x_1 \cdots x_i) \circ L(x_{i+1} \cdots x_k)\) at \(w\) multiplies
exactly that block first, so these correspond to the facets of the
second kind with \(r = 2\). The remaining facets are those of the second
kind with \(r \geq 3\), which are degenerate by strictness. Inductively,
each factor \(J_i\) collapses onto \(K_{i+1}\), so the surviving facets
also match the product decompositions of the corresponding facets of
\(K_{k+1}\).

\end{proof}

For \(k = 3\) this is \cref{fig:hex-pent}: three facets of the first
kind, \(\varphi_{xy,z}\), \(\varphi_{x,yz}\), and \(L(\alpha_{x,y,z})\);
two facets of the second kind with \(r = 2\); and one degenerate facet,
\(\alpha^{\Endo}\). The dual situation, a strictly associative
\emph{source}, gives Forcey's composihedra
(\citeproc{ref-Forcey2008b}{Forcey 2008b}). For the identity-on-objects
functors of \cref{sec:sst}, the source, the semicategory
\(\Delta_+^{\mathrm{op}}\), and the target are both strict, and only
cubes remain. Additionally, the differential-graded shadow of the
recursion is the familiar fact that an \(A_\infty\)-structure on \(A\)
is the same as an \(A_\infty\)-module structure on \(A\) over itself,
making the Yoneda map \(A \to \mathrm{End}(A)\) into a dg algebra an
\(A_\infty\)-morphism (\citeproc{ref-Seidel2008}{Seidel 2008};
\citeproc{ref-LefevreHasegawa2003}{Lefèvre-Hasegawa 2003}). The Cayley
recursion is the space-level, recursive form of that statement. That the
cells it generates have the facets of the associahedra, at every level,
is \cref{prop:cayley-facets}.

\section{Homomorphisms as sections over collages}\label{sec:collage}

Recall that the type of propositions in \(\U\) is \[
\Prop := \textstyle\sum_{P : \U} \isProp(P)
\] which is a set by univalence. We write \(\langle p \rangle\) for the
underlying type of \(p : \Prop\), and \(\top, \bot : \Prop\) for the
unit and empty propositions.

\subsection{The collage of a map}

\begin{definition}[Collage, formalized]\label{def:collage}

Given \(f : X \to Y\) for \(X,Y : \U\) and \(p : \Prop\), the
\emph{collage} of \(f\) at \(p\) is \[
\GI_f(p) := \sum_{y : Y} \big(\langle p \rangle \to \fib_f(y)\big).
\]

\end{definition}

An element of \(\GI_f(p)\) is a point \(y\) of the codomain together
with a \emph{partial} preimage of it, defined to the extent that \(p\)
holds.

\begin{lemma}[The ends of the collage]\label{lem:collage-ends}

\(\GI_f(\top) \simeq X\), by \((y, u) \mapsto \pi_1(u(\star))\), and
\(\GI_f(\bot) \simeq Y\), by the first projection. The inverse of the
first sends \(x\) to \((f(x), \lambda\_.\,(x, \refl))\).

\end{lemma}

\begin{proof}

The first is the contractibility of singletons,
\(\sum_y \fib_f(y) \simeq X\); the second uses
\((\bot \to A) \simeq 1\).

\end{proof}

The collage is thus a family over \(\Prop\) that is \(X\) at \(\top\)
and \(Y\) at \(\bot\) (\cref{fig:collage}, left). It is the directed
glue type of Gratzer et al.
(\citeproc{ref-GratzerWeinbergerBuchholtz2024}{2024}), with their
interval replaced by \(\Prop\). It is also the family of factorizations
of \(f\) with which Lord (\citeproc{ref-Lord2026PA}{2026}, Example
4.3.2) interpolates between \((f, \mathrm{id})\) and
\((\mathrm{id}, f)\). Nothing so far uses any axiom beyond function
extensionality. In particular the collage exists in any model of HoTT,
but it only behaves like a \emph{cylinder} when \(\Prop\) behaves like
an \emph{interval}, which is the job of the Parametricity Axiom below.

\subsection{The hom operator}

Let \(\mathsf{S} : \U \to \U_1\) be any family of structures on types,
such as binary operations, \(\mathsf{S}(X) := X \to X \to X\), or
something much more complicated. The variance of \(\mathsf{S}\) in \(X\)
is arbitrary. Univalence lets us transport elements of \(\mathsf{S}\)
along the equivalences of \cref{lem:collage-ends}; write
\(e_\top : \GI_f(\top) = X\) and \(e_\bot : \GI_f(\bot) = Y\) for the
corresponding paths.

\begin{definition}[The hom operator]\label{def:hom}

For \(f : X \to Y\), \(s : \mathsf{S}(X)\) and \(t : \mathsf{S}(Y)\),
the type of \emph{\(\mathsf{S}\)-homomorphism structures on \(f\) from
\(s\) to \(t\)} is \[
\Hm_{\mathsf{S}}(f; s, t) := \sum_{\sigma : \prod_{p : \Prop} \mathsf{S}(\GI_f(p))} \big(e_{\top *}\,\sigma(\top) = s\big) \times \big(e_{\bot *}\,\sigma(\bot) = t\big).
\]

\end{definition}

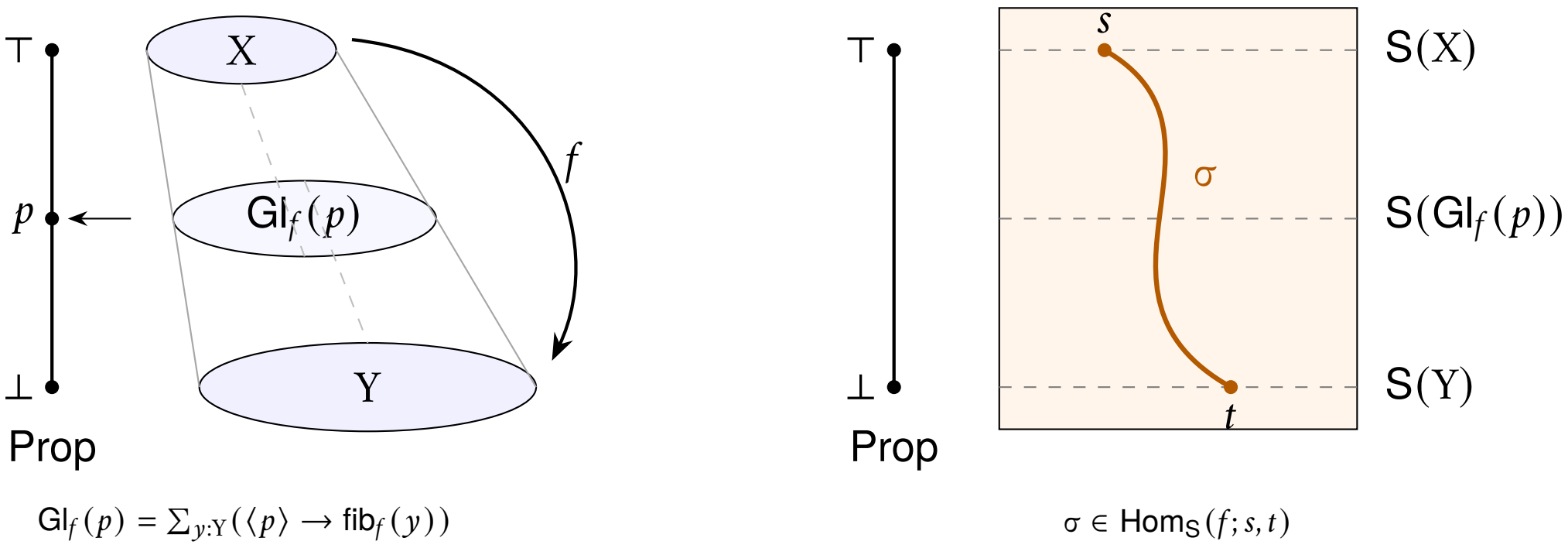
\begin{figure}[ht]
\centering
\begin{tikzpicture}[scale=0.9,
  lab/.style={font=\small},
  pt/.style={circle, fill, inner sep=1.2pt}]
  \begin{scope}
    \draw[thick] (0,0) -- (0,3.2);
    \node[pt] at (0,3.2) {}; \node[lab, left] at (0,3.2) {$\top$};
    \node[pt] at (0,0) {};   \node[lab, left] at (0,0) {$\bot$};
    \node[pt] at (0,1.6) {}; \node[lab, left] at (0,1.6) {$p$};
    \node[lab] at (0,-0.6) {$\Prop$};
    \draw[fill=blue!6] (1.8,3.2) ellipse (0.9 and 0.32);
    \node[lab] at (1.8,3.2) {$X$};
    \draw[fill=blue!6] (3.0,0) ellipse (1.6 and 0.42);
    \node[lab] at (3.0,0) {$Y$};
    \draw[fill=blue!3] (2.4,1.6) ellipse (1.25 and 0.36);
    \node[lab] at (2.4,1.6) {$\GI_f(p)$};
    \draw[gray!70] (0.9,3.2) -- (1.15,1.6) -- (1.4,0);
    \draw[gray!70] (2.7,3.2) -- (3.65,1.6) -- (4.6,0);
    \draw[gray!50, dashed] (1.8,2.88) -- (2.4,1.24);
    \draw[gray!50, dashed] (2.4,1.96) -- (3.0,0.42);
    \draw[->, >=Stealth, thick] (2.85,3.3) .. controls (4.7,3.1) and (5.3,1.4) .. node[lab, right] {$f$} (4.75,0.25);
    \draw[->, >=Stealth] (0.75,1.6) -- (0.15,1.6);
    \node[font=\scriptsize, align=left, anchor=west] at (-0.3,-1.3) {$\GI_f(p) = \sum_{y : Y}(\langle p\rangle \to \fib_f(y))$};
  \end{scope}
  \begin{scope}[shift={(8.0,0)}]
    \draw[thick] (0,0) -- (0,3.2);
    \node[pt] at (0,3.2) {}; \node[lab, left] at (0,3.2) {$\top$};
    \node[pt] at (0,0) {};   \node[lab, left] at (0,0) {$\bot$};
    \node[lab] at (0,-0.6) {$\Prop$};
    \draw[fill=orange!8] (1.0,-0.4) rectangle (4.4,3.6);
    \node[lab, anchor=west] at (4.5,3.2) {$\mathsf{S}(X)$};
    \node[lab, anchor=west] at (4.5,1.6) {$\mathsf{S}(\GI_f(p))$};
    \node[lab, anchor=west] at (4.5,0) {$\mathsf{S}(Y)$};
    \draw[gray, dashed] (1.0,3.2) -- (4.4,3.2);
    \draw[gray, dashed] (1.0,1.6) -- (4.4,1.6);
    \draw[gray, dashed] (1.0,0) -- (4.4,0);
    \draw[very thick, orange!70!black] (2.0,3.2) .. controls (3.4,2.4) and (1.6,0.9) .. (3.2,0);
    \node[pt, orange!70!black] at (2.0,3.2) {}; \node[lab, above] at (2.0,3.2) {$s$};
    \node[pt, orange!70!black] at (3.2,0) {};   \node[lab, below] at (3.2,0) {$t$};
    \node[lab, orange!70!black] at (2.95,2.0) {$\sigma$};
    \node[font=\scriptsize] at (2.7,-1.3) {$\sigma \in \Hm_{\mathsf{S}}(f; s, t)$};
  \end{scope}
\end{tikzpicture}
\caption{Left: the collage of $f : X \to Y$ is a family over $\Prop$ that is $X$ at $\top$ and $Y$ at $\bot$. Right: an $\mathsf{S}$-homomorphism structure on $f$ is a section of $\mathsf{S}$ over the collage that starts at $s$ and ends at $t$.}
\label{fig:collage}
\end{figure}

In words, a homomorphism structure is a \emph{section} of \(\mathsf{S}\)
over the collage, with prescribed values at the two ends
(\cref{fig:collage}, right). The same definition works verbatim for
graphs on a fixed type of objects, with collages taken pointwise, which
is the form used in \cref{sec:recursion}. If
\(\pi : \mathsf{S} \to \mathsf{S}'\) is a natural map of structure
families, applying it pointwise gives a \emph{restriction}
\(\restr_\pi : \Hm_{\mathsf{S}}(f; s, t) \to \Hm_{\mathsf{S}'}(f; \pi s, \pi t)\).

\begin{remark}[What goes wrong without parametricity]\label{rem:lem-degenerate}

The hom operator is uniform: it requires nothing of \(\mathsf{S}\). Its
\emph{meaning}, however, depends on the logic of \(\Prop\). Under the
law of excluded middle for \(\U\), \(\Prop \simeq \mathsf{Bool}\), so a
section over the collage is just a pair of elements
\(\sigma(\top) : \mathsf{S}(X)\) and \(\sigma(\bot) : \mathsf{S}(Y)\),
and the end conditions make \(\Hm_{\mathsf{S}}(f; s, t)\) contractible
for \emph{every} \(f\), \(s\), and \(t\). With excluded middle, every
map is a homomorphism of everything, in exactly one way. For the hom
operator to mean something, the two ends of \(\Prop\) must be
\emph{connected} as far as small types can see, while remaining
distinct.

\end{remark}

\subsection{Lord's Parametricity Axiom}

The required connectedness is precisely what Lord's axiom provides.

\begin{axiom}[Parametricity Axiom, after Lord]\label{ax:PA}

\(\PA\): for every \(A : \U\), the map \(\const : A \to (\U \to A)\) is
an equivalence.

\end{axiom}

The axiom first appeared in an abstract of Lord's
(\citeproc{ref-Lord2025}{Lord 2025}), and is close in spirit to the
author's earlier, cohesive account of parametricity
(\citeproc{ref-Aberle2024}{Aberlé 2024}). The reference for it is now
Lord (\citeproc{ref-Lord2026PA}{2026}), where three versions are
distinguished, in decreasing order of strength: the \emph{univalent},
the \emph{realignment}, and the \emph{isomorph} parametricity axiom. The
last, which Lord calls ``the'' parametricity axiom, is designed for
universes that need not be univalent. For a univalent universe \(\U\)
the three are equivalent, and \(\PA\) is the univalent one
(\citeproc{ref-Lord2026PA}{Lord 2026}, Definition 4.2.1 and Propositions
4.2.4 and 4.2.5).

Lord derives from the axiom that many constructions on categories are
automatically coherent. Say that a wild category \emph{factors
orthogonally} to the small types if, for each of its morphisms, every
map from the type of factorizations of that morphism into a small type
is constant. Under \(\PA\) this holds for every complete univalent
category and for every power \(\U^A\) of the universe
(\citeproc{ref-Lord2026PA}{Lord 2026, sec. 4.4}). Between such a
category and a locally small one, every family of maps between functors
is natural, every identity-preserving map of graphs is a functor, and
there is exactly one way to compose \(k\) morphisms, for every \(k\)
(\citeproc{ref-Lord2026PA}{Lord 2026, sec. 3.1} and 3.3).

The axiom has many models. For every Grothendieck \(\infty\)-topos
\(\mathcal{G}\) there is an \(\infty\)-topos of presheaves with values
in \(\mathcal{G}\), for instance
\([\mathsf{FinSet}^{\mathrm{op}}_{\neq \emptyset}, \mathcal{G}]\), with
a universe that satisfies \(\PA\) and contains a copy of the universe of
\(\mathcal{G}\) (\citeproc{ref-Lord2026PA}{Lord 2026}, Theorem 5.2.8).
In cohesive HoTT the universe of discrete types is another example, if
there is sufficient cohesion (\citeproc{ref-Lord2026PA}{Lord 2026},
Theorem 5.2.11), and so is the impredicative universe of modest types in
cubical assemblies (\citeproc{ref-Lord2026PA}{Lord 2026}, Theorem
5.3.4). The consequence of the axiom that we need for our purposes here
is modest.\footnote{Pardon the pun.}

\begin{lemma}[Small types are $\Prop$-null, formalized]\label{lem:prop-null}

Assume \(\PA\). For every \(A : \U\), every \(g : \Prop \to A\) is
constant, and \(\const : A \to (\Prop \to A)\) is an equivalence.

\end{lemma}

\begin{proof}

Let \(\mathsf{c} : \U \to \Prop\) send \(X\) to \(\isContr(X)\). On
propositions, \(\mathsf{c}\) is the identity up to propositional
extensionality: \(\isContr(\langle p \rangle) = p\). So for
\(p, q : \Prop\), \[
g(p) = g(\mathsf{c}\langle p \rangle) = g(\mathsf{c}\langle q \rangle) = g(q),
\] the middle step by \(\PA\) applied to
\(g \circ \mathsf{c} : \U \to A\). (The lemma is also a case of
(\citeproc{ref-Lord2026PA}{Lord 2026}, Corollary 2.0.9).)

\end{proof}

It follows at once that \(\PA\) refutes excluded middle for \(\U\),
since excluded middle would give an equivalence
\(\Prop \simeq \mathsf{Bool}\), and so a non-constant map into a small
type. It refutes even weak excluded middle,
\(\prod_{p : \Prop} \neg p + \neg\neg p\), which gives a map
\(\Prop \to \mathsf{Bool}\) that separates \(\bot\) from \(\top\)
(\citeproc{ref-Lord2026PA}{Lord 2026}, Proposition 2.0.4). So \(\Prop\)
is, from the point of view of small types, a connected interval with two
distinct endpoints. It is also \emph{directed}, ordered by implication
with \(\bot \leq \top\) and not conversely, which is what lets the
collage tell its domain from its codomain.

\subsection{Structure-homomorphism principles}\label{sec:shp}

Under \(\PA\), the hom operator computes the familiar notions of
homomorphism. We prove three instances here, all of which are formalized
(\cref{sec:agda}). The first is the case of the identity family.

\begin{theorem}[SHP for the identity family, formalized]\label{thm:shp-id}

Assume \(\PA\). For \(f : X \to Y\), \(a : X\) and \(b : Y\), let
\(\Hm_{\mathrm{id}}(f; a, b)\) be \cref{def:hom} with
\(\mathsf{S} := \mathrm{id}\), i.e.~sections of the collage itself with
ends \(a\) and \(b\). Then \[
\Hm_{\mathrm{id}}(f; a, b) \;\simeq\; \big(f(a) = b\big).
\]

\end{theorem}

\begin{proof}

Transport along \(e_\top\) and \(e_\bot\) computes to the equivalences
of \cref{lem:collage-ends}, so the end conditions become
\(\pi_1(\sigma(\top)_2(\star)) = a\) and \(\pi_1(\sigma(\bot)) = b\).
Split a section \(\sigma\) into its codomain part \(y : \Prop \to Y\)
and its fibre part \(u : \prod_p (\langle p \rangle \to \fib_f(y(p)))\).
Since the type \(\sum_{p : \Prop} \langle p \rangle\) of inhabited
propositions is contractible, with center \((\top, \star)\), the fibre
part is determined by \(u(\top, \star) : \fib_f(y(\top))\), and the end
condition at \(\top\) contracts it against \(a\), leaving
\(f(a) = y(\top)\). By \cref{lem:prop-null}, \(y\) is constant, say at
\(y_0\). What remains is
\(\sum_{y_0 : Y} (f(a) = y_0) \times (y_0 = b) \simeq (f(a) = b)\).

\end{proof}

The above proof shows the division of labor between univalence and
parametricity. The \(\top\)-end is handled by the contractibility of
\(\sum_p \langle p\rangle\), a consequence of univalence. The
\emph{codomain} part of the section is handled by parametricity, which
makes it constant. For structures with inputs, the codomain part is a
function of \emph{partial} elements, and we need a version of
\cref{lem:prop-null} that accounts for them.

\begin{lemma}[Cone contraction, formalized]\label{lem:cone}

Assume \(\PA\). Let \(A, B, C : \U\) and
\(g : \prod_{p : \Prop} (\langle p \rangle \to A) \to (\langle p \rangle \to B) \to C\).
Then for all \(p\), \(u\), and \(v\), \[
g(\bot, !, !) = g(p, u, v),
\] where \(!\) is the unique map out of \(\bot\). Hence a map out of
pairs of partial elements into a small type is determined by its value
on the empty
one.\footnote{One could just as well state the lemma for $n$-tuples of partial elements, with the same proof; we state the binary case here because it will be most directly useful for the applications in this paper.}

\end{lemma}

\begin{proof}

Consider \(k(q) := g(p \wedge q,\, u \circ \pi_1,\, v \circ \pi_1)\) for
\(q : \Prop\). Then \[
\begin{tikzcd}[column sep=3.2em]
g(\bot, !, !) \arrow[r, equal, "\text{(i)}"] & k(\bot) \arrow[r, equal, "\PA"] & k(\top) \arrow[r, equal, "\text{(i)}"] & g(p, u, v),
\end{tikzcd}
\] where (i) holds because \(g\) respects logical equivalence of its
proposition argument (by propositional extensionality and path
induction), \(p \wedge \bot \leftrightarrow \bot\) and
\(p \wedge \top \leftrightarrow p\), and the middle step is
\cref{lem:prop-null} applied to \(k\).

\end{proof}

The family \(q \mapsto (p \wedge q, u \circ \pi_1)\) is a path, indexed
by \(\Prop\), from an arbitrary partial element to the empty one. It is
the ``cone'' on the type of partial elements, and parametricity says
small types cannot see anything that would obstruct it from being a
path. With this in hand, the binary case goes through as follows.

\begin{theorem}[SHP for binary operations, formalized]\label{thm:shp-bin}

Assume \(\PA\). Let \(f_i : X_i \to Y_i\) for \(i = 1, 2, 3\), and let
\(m : X_1 \to X_2 \to X_3\) and \(n : Y_1 \to Y_2 \to Y_3\). The type of
families of operations
\(\tau_p : \GI_{f_1}(p) \to \GI_{f_2}(p) \to \GI_{f_3}(p)\) whose
\(\top\)-end is \(m\) and whose \(\bot\)-end is \(n\) (in the sense of
transport along \cref{lem:collage-ends}) is equivalent to \[
\textstyle\prod_{x_1, x_2} f_3(m(x_1, x_2)) = n(f_1(x_1), f_2(x_2)).
\]

\end{theorem}

\begin{proof}

Split \(\tau\) into a codomain part \(\nu_p(y_1, u_1, y_2, u_2) : Y_3\)
and a fibre part. By \cref{lem:cone}, \(\nu\) is determined by
\(n' := \nu_\bot(-, !, -, !) : Y_1 \to Y_2 \to Y_3\), and the
\(\bot\)-end condition says \(n' = n\). As in \cref{thm:shp-id}, the
fibre part is determined by its value at \((\top, \star)\). Precomposing
with the inverse of \(\GI_{f_i}(\top) \simeq X_i\), it becomes a family
\(\chi(x_1, x_2) : \fib_{f_3}(n'(f_1 x_1, f_2 x_2))\), and the
\(\top\)-end condition contracts the first component of \(\chi\) against
\(m\).

\end{proof}

A composition law on a graph is a family of binary operations, and the
end conditions for such a law are pointwise, so the binary case
assembles into the categorical one. We write
\(\Comp(H) := \prod_{x,y,z : \mathsf{Ob}} H(y,z) \to H(x,y) \to H(x,z)\)
for the type of composition laws on a graph
\(H : \mathsf{Ob} \to \mathsf{Ob} \to \U\) and work with
identity-on-objects maps \(F : H \to K\) for graphs
\(H,K : \mathsf{Ob} \to \mathsf{Ob} \to \U\) on the same type
\(\mathsf{Ob}\) of objects, where \(F : H \to K\) is then shorthand for
\(F : \prod_{x,y : \mathsf{Ob}} H(x,y) \to K(x,y)\).

\begin{theorem}[SHP for composition laws, formalized]\label{thm:shp-comp}

Assume \(\PA\). For an identity-on-objects map of graphs
\(F : H \to K\), \(m : \Comp(H)\) and \(n : \Comp(K)\), \[
\Hm_{\Comp}(F; m, n) \;\simeq\; \textstyle\prod_{a,b,c} \prod_{g : H(b,c)} \prod_{f : H(a,b)} F(m(g, f)) = n(F g, F f).
\]

\end{theorem}

\begin{proof}

Transport of a composition law along the path of graphs built by
univalence from pointwise equivalences \(e\) computes to conjugation by
\(e\). This is proved by path induction and the computation rules for
function extensionality and univalence. The end conditions are then
pointwise, and after reordering quantifiers, \cref{thm:shp-bin} applies
at each triple of objects.

\end{proof}

More generally, for structure families built from \(\Pi\), \(\Sigma\),
identity types, and small constant types, \(\Hm_{\mathsf{S}}(f; s, t)\)
should be the relational interpretation of \(\mathsf{S}\) at the graph
of \(f\), in the sense of the logical relations of Reynolds
(\citeproc{ref-Reynolds1983}{1983}) and the internal parametricity of
Bernardy et al. (\citeproc{ref-BernardyCoquandMoulin2015}{2015}). We do
not prove this in general, but the correctness theorem of
\cref{sec:cayley-translation} rests on a case of it, for a small
language in which the coherences of an \(\infty\)-semicategory can be
written: for the types of coherence cells, sections over the collage are
the same as relational data, in every dimension. To that extent, \(\PA\)
yields relational parametricity internally, a possibility that Lord
raises in (\citeproc{ref-Lord2026PA}{Lord 2026, sec. 6.2}). The three
theorems above already exhibit the pattern. Parametricity makes the
codomain part constant, and contractibility of
\(\sum_p \langle p \rangle\) evaluates the fibre part at \(\top\). What
the recursion needs is narrower, and it can be isolated in a single
shape of type.

\subsection{Glue types}\label{sec:glue}

\begin{definition}[Glue types]\label{def:glue}

\emph{Glue data} consist of a type \(W\) of \emph{codomain data}, a
family \(\Phi(w)\) over \(w : W\) of \emph{fibres}, a family \(C(w)\)
over \(w : W\), and a family \(D(w, c, e)\) over \(w : W\),
\(c : C(w)\), and \(e : \Phi(w)\), all small. For \(p : \Prop\),
\(w : W\), and a partial element \(u : \langle p \rangle \to \Phi(w)\),
the \emph{glue type} is \[
\mathsf{G}_p(w, u) := \sum_{c : C(w)} \prod_{\pi : \langle p \rangle} D(w, c, u(\pi)).
\] \emph{Normal data} are pairs \((c, d)\) with \(c : \prod_w C(w)\) and
\(d : \prod_{w, e} D(w, c(w), e)\). They determine the section
\(\mathsf{rec}(c,d)_p(w, u) := (c(w), \lambda \pi.\, d(w, u(\pi))) : \prod_{p, w, u} \mathsf{G}_p(w, u)\).

\end{definition}

The codomain part \(c\) is small and does not depend on \(p\). The fibre
part exists only to the extent that \(p\) holds. The collage
\(\GI_f(p)\) is the glue type with no arguments: \(W := 1\), \(C := Y\),
and \(D(\star, y, \star) := \fib_f(y)\). Similarly, a family of binary
operations \(\tau_p : \GI_{f_1}(p) \to \GI_{f_2}(p) \to \GI_{f_3}(p)\)
is, after uncurrying, a section of the glue type with
\(W := Y_1 \times Y_2\),
\(\Phi(y_1, y_2) := \fib_{f_1}(y_1) \times \fib_{f_2}(y_2)\),
\(C := Y_3\), and \(D(w, y, e) := \fib_{f_3}(y)\).

\begin{proposition}[Normal forms of glue types, formalized]\label{prop:glue}

Assume \(\PA\), and fix glue data \((W, \Phi, C, D)\).

\begin{enumerate}
\def\labelenumi{\arabic{enumi}.}
\tightlist
\item
  The map \(\mathsf{rec}\) from normal data to sections
  \(\prod_{p, w, u} \mathsf{G}_p(w, u)\) is an equivalence.
\item
  For normal data \((c_L, d_L)\) and \((c_R, d_R)\), the identity types
  \(\mathsf{rec}(c_L, d_L)_p(w, u) = \mathsf{rec}(c_R, d_R)_p(w, u)\)
  are, naturally in \(p\), \(w\), and \(u\), the glue types of the glue
  data \((W, \Phi, C', D')\), where \[
  C'(w) := \big(c_L(w) = c_R(w)\big), \qquad D'(w, q, e) := \big(q_*(d_L(w, e)) = d_R(w, e)\big).
  \]
\end{enumerate}

\end{proposition}

\begin{proof}

For (1), the codomain part of a section is a map out of partial elements
into a small type, so it is constant by \cref{lem:cone}. The fibre part
is determined by its value at \((\top, \star)\), because
\(\sum_{p} \langle p \rangle\) is contractible. Both moves are those of
the proof of \cref{thm:shp-id}. Part (2) is the characterization of
paths in \(\Sigma\)-types together with function extensionality, and it
does not use \(\PA\).

\end{proof}

Part (2) is what makes the above principle iterable. Every coherence
cell of the recursion is an iterated identity type between composites of
operations. So once the cells below it are in normal form, it is again a
section of a glue type, and (1) applies one dimension up. In the
formalization the forward map of the equivalence in (1) is
\(\mathsf{rec}\) \emph{judgmentally}, so data depending on a section can
be carried along this change of variables with no transport at all.
Combined with the hom operator, \cref{prop:glue} gives a uniform
structure-homomorphism principle for glue-shaped families. If
\(\mathsf{S}(\GI_F(p))\) is equivalent, pointwise in \(p\), to the
sections of a glue type at \(p\), then \(\Hm_{\mathsf{S}}(F; s, t)\) is
the relational condition \(\prod_{w, e} t(w) = \pi_1(s(w, e))\) between
the two ends. \Cref{thm:shp-comp} is re-derived in this way in the
formalization, and \cref{thm:level2} below is its first new application.

\section{The recursion in type theory}\label{sec:recursion}

We now give the recursion as a definition in HoTT, uniformly in \(n\),
given canonical structures on the strict targets, which \cref{sec:axinf}
constructs from \(\PA\). The structures are semicategory structures on
graphs with a fixed type of objects \(\mathsf{Ob} : \U\). Everything in
this section is uniform in \(\mathsf{Ob}\), and the oracles below will
be required to be uniform in it too (\cref{rem:why-poly}). The
presentation follows the Agda development (\cref{sec:agda}) closely, and
we quote it where the Agda is clearer than the mathematics.

\subsection{Graphs, family categories, and the Yoneda map}

As mentioned in \cref{sec:shp}, a \emph{graph} is a family
\(H : \mathsf{Ob} \to \mathsf{Ob} \to \U\), and an
\emph{identity-on-objects map} \(F : H \to K\) for graphs
\(H,K : \mathsf{Ob} \to \mathsf{Ob} \to \U\) is a family of functions
\(F_{a,b} : H(a,b) \to K(a,b)\). Collages of such maps are taken
pointwise, \(\GI_F(p)(a, b) := \GI_{F_{a,b}}(p)\), so \cref{def:hom}
applies to any structure family
\(\mathsf{S} : (\mathsf{Ob} \to \mathsf{Ob} \to \U) \to \U_1\). A
\emph{composition law} is an element of \[
\Comp(H) := \textstyle\prod_{a, b, c : \mathsf{Ob}} H(b,c) \to H(a,b) \to H(a,c).
\] The strict targets of the recursion are \emph{family graphs}. For any
\(\mathsf{Ob}' : \U\) and \(P : \mathsf{Ob} \to \mathsf{Ob}' \to \U\),
let \[
\Fam_P(a, b) := \textstyle\prod_{x : \mathsf{Ob}'} P(a, x) \to P(b, x), \qquad \mathsf{fc}_P(\varphi, \psi) := \lambda x.\, \varphi_x \circ \psi_x,
\] so that \(\mathsf{fc}_P : \Comp(\Fam_P)\) is function composition,
and is associative by \(\beta\eta\). The \emph{Yoneda target} of a graph
\(H\) is the family graph of its representables: \[
\Yon(H) := \Fam_{H^\dagger}, \quad H^\dagger(a, x) := H(x, a), \qquad\text{i.e.}\quad \Yon(H)(a, b) = \textstyle\prod_{x} H(x, a) \to H(x, b).
\] The \emph{Yoneda} (or Cayley) map of a composition law \(m\) is the
identity-on-objects map \(L_m : H \to \Yon(H)\),
\(L_m(f)_x(g) := m(f, g)\). We note the following: first,
\(\Yon(H) = \Fam_{H^\dagger}\) by definition, so the canonical
structures need only be supplied on family graphs; second, the class of
family graphs is closed under \(\Yon\), since \(\Yon(\Fam_P)\) is
\(\Fam_{(\Fam_P)^\dagger}\), so the supply of canonical structures never
has to leave it. For \(\mathsf{Ob} = 1\), \(\Yon(H) = (1 \to H \to H)\)
is \(\Endo(H)\) up to a trivial \(\Pi\), and \(L_m\) is the left-regular
representation of \cref{sec:intro}.

\subsection{Stages}

A \emph{stage} packages everything the recursion needs about one level:

\begin{definition}[Stages]\label{def:stage}

A stage \(\mathit{st}\) consists of

\begin{itemize}
\tightlist
\item
  a structure family \(\Str : \mathsf{Graph} \to \U_1\) and the family
  \(\mathsf{Prev}\) of the level below, with a projection
  \(\mathsf{down} : \Str(H) \to \mathsf{Prev}(H)\);
\item
  the underlying composition \(\mathsf{mul} : \Str(H) \to \Comp(H)\);
\item
  canonical structures \(\can(\mathsf{Ob}', P) : \Str(\Fam_P)\) on all
  family graphs;
\item
  for each \(s : \Str(H)\), the hom data that \(s\) already provides one
  level down, \[
  \iota(s) : \Hm_{\mathsf{Prev}}\big(L_{\mathsf{mul}(s)};\ \mathsf{down}(s),\ \mathsf{down}(\can(\mathsf{Ob}, H^\dagger))\big).
  \]
\end{itemize}

\end{definition}

Given a stage, the type of possible \emph{top cells} over
\(s : \Str(H)\) is the fibre of \cref{fig:tower}: \[
\Tp_{\mathit{st}}(s) := \sum_{h : \Hm_{\Str}(L_{\mathsf{mul}(s)};\ s,\ \can(\mathsf{Ob}, H^\dagger))} \big(\restr_{\mathsf{down}}(h) = \iota(s)\big),
\] and an \emph{oracle} for the stage is a choice of top cells over all
the canonical structures, for every type of objects: \[
\Oracle(\mathit{st}) := \textstyle\prod_{\mathsf{Ob} : \U} \prod_{\mathsf{Ob}' : \U} \prod_{P : \mathsf{Ob} \to \mathsf{Ob}' \to \U} \Tp_{\mathit{st}}(\can(\mathsf{Ob}', P)).
\] Here \(\mathit{st}\) stands for the stage at every type of objects;
all of the stages below are uniform in \(\mathsf{Ob}\). In Agda, the
module \texttt{Recursion.Step} fixes \(\mathsf{Ob}\) and defines top
cells and the oracles at that \(\mathsf{Ob}\); the module
\texttt{Recursion.Oracles}, which imports it as \texttt{C}, quantifies
over it:

\begin{Shaded}
\begin{Highlighting}[]
\NormalTok{Top st }\OtherTok{\{}\NormalTok{H}\OtherTok{\}}\NormalTok{ s }\OtherTok{=}
\NormalTok{  Σ }\OtherTok{(}\NormalTok{Hom }\OtherTok{(}\NormalTok{Str st}\OtherTok{)} \OtherTok{(}\NormalTok{L }\OtherTok{(}\NormalTok{mul st s}\OtherTok{))}\NormalTok{ s }\OtherTok{(}\NormalTok{can st Ob }\OtherTok{(}\NormalTok{YonP H}\OtherTok{)))}
    \OtherTok{(λ}\NormalTok{ h }\OtherTok{→}\NormalTok{ restrict }\OtherTok{(}\NormalTok{down st}\OtherTok{)}\NormalTok{ h ≡ ι st s}\OtherTok{)}

\NormalTok{Oracle st }\OtherTok{=} \OtherTok{(}\NormalTok{Ob\textquotesingle{} }\OtherTok{:} \DataTypeTok{Set}\OtherTok{)} \OtherTok{(}\NormalTok{P }\OtherTok{:}\NormalTok{ Ob }\OtherTok{→}\NormalTok{ Ob\textquotesingle{} }\OtherTok{→} \DataTypeTok{Set}\OtherTok{)} \OtherTok{→}\NormalTok{ Top st }\OtherTok{(}\NormalTok{can st Ob\textquotesingle{} P}\OtherTok{)}

\CommentTok{{-}{-} in Recursion.Oracles: stages and oracles for every type of objects}
\NormalTok{Stage\textquotesingle{} }\OtherTok{=} \OtherTok{(}\NormalTok{Ob }\OtherTok{:} \DataTypeTok{Set}\OtherTok{)} \OtherTok{→}\NormalTok{ C}\OtherTok{.}\NormalTok{Stage Ob}
\NormalTok{Oracle\textquotesingle{} st }\OtherTok{=} \OtherTok{(}\NormalTok{Ob }\OtherTok{:} \DataTypeTok{Set}\OtherTok{)} \OtherTok{→}\NormalTok{ C}\OtherTok{.}\NormalTok{Oracle Ob }\OtherTok{(}\NormalTok{st Ob}\OtherTok{)}
\end{Highlighting}
\end{Shaded}

The quantification over \(\mathsf{Ob}\) is needed: with \(\mathsf{Ob}\)
fixed, \(\Axinf\) is false in general (\cref{rem:why-poly}).

The base stage \(st_0\) has \(\Str(H) := \Comp(H)\), a trivial
\(\mathsf{Prev}\), and canonical structures \(\mathsf{fc}_P\). Given a
stage and an oracle \(c\), the next stage is \[
\begin{array}{rcl}
\mathsf{step}(\mathit{st}, c).\Str(H) & := & \sum_{s : \Str(H)} \Tp_{\mathit{st}}(s), \\
\mathsf{step}(\mathit{st}, c).\can(\mathsf{Ob}', P) & := & (\can(\mathsf{Ob}', P),\ c(\mathsf{Ob}', P)), \\
\mathsf{step}(\mathit{st}, c).\iota(s, t) & := & \pi_1(t),
\end{array}
\] with \(\mathsf{Prev} := \Str\), \(\mathsf{down} := \pi_1\), and
\(\mathsf{mul}\) inherited. The last line is the repair of
\cref{sec:double-counting}: a structure of the new level provides, for
the level after, exactly the hom data its top cell consists of.

\subsection{Canonical towers}\label{sec:axinf}

The only non-syntactic input to the recursion is the sequence of
oracles. A \emph{partial canonical tower} of length \(n\) is a sequence
of oracles, each for the stage built from the previous ones. Formally,
\(\Partial_n\) and
\(\mathsf{stageAt}_n : \Partial_n \to \mathsf{Stage}\) are defined by
simultaneous recursion on \(n : \mathbb{N}\): \[
\begin{array}{rcl}
\Partial_0 & := & 1, \\
\Partial_{n+1} & := & \sum_{\vec c : \Partial_n} \Oracle(\mathsf{stageAt}_n(\vec c)),
\end{array}
\] \[
\begin{array}{rcl}
\mathsf{stageAt}_0(\star) & := & \mathit{st}_0, \\
\mathsf{stageAt}_{n+1}(\vec c, c) & := & \mathsf{step}(\mathsf{stageAt}_n(\vec c), c).
\end{array}
\]

We write \(\Axinf\) for the statement that \(\Partial_n\) is
contractible for every \(n : \mathbb{N}\): an axiom of infinity for the
recursion, as it were, except that it is a theorem of \(\Hott + \PA\)
(\cref{thm:axinf} below).

From \(\Axinf\) one extracts a canonical tower: by induction,
\(\mathsf{canon}_0 := \star\) and
\(\mathsf{canon}_{n+1} := (\mathsf{canon}_n, \mathsf{ext}_n)\), where
\(\mathsf{ext}_n\) is the oracle component of the center of
\(\Partial_{n+1}\), transported along the unique path between its first
component and \(\mathsf{canon}_n\). Then \[
\Str_n(H) := \mathsf{stageAt}_n(\mathsf{canon}_n).\Str(H),
\] and, \emph{judgmentally}, \[
\Str_0(H) \equiv \Comp(H), \qquad \Str_{n+1}(H) \equiv \textstyle\sum_{s : \Str_n(H)} \Tp_n(s),
\] the first up to a universe lift in the Agda. In particular \(\Str_0\)
and \(\Str_1\) do not mention any oracle, and \(\Axinf\) enters only
from \(\Str_2\) on. An \emph{\(\infty\)-semicategory structure} on \(H\)
is a compatible sequence of structures of all levels, \[
\mathsf{SC}(H) := \sum_{s : \prod_n \Str_n(H)} \prod_n \pi_1(s_{n+1}) = s_n,
\] and the canonical structures assemble into
\(\can_\infty(P) : \mathsf{SC}(\Fam_P)\), the compatibility holding by
\(\refl\). Given \(\infty\)-structures \(s\) on \(H\) and \(t\) on \(K\)
and an identity-on-objects \(F : H \to K\), the type of
\emph{\(\infty\)-functor data} \(\mathsf{Fun}_\infty(F; s, t)\) consists
of hom data \(h_n : \Hm_{\Str_n}(F; s_n, t_n)\) at every level,
compatible under restriction.

A remark is in order first. Then come the two theorems of this section:
the universe is uniform, and the top cells have the dimension and arity
of the cells they should be. Together they give the canonical towers.

\begin{remark}[Why the oracles are polymorphic in the objects]\label{rem:why-poly}

If the oracles are polymorphic only in \((\mathsf{Ob}', P)\), with
\(\mathsf{Ob}\) fixed, then \(\Axinf\) constrains \(\mathsf{Ob}\)
itself. A level-1 oracle is, by \cref{thm:level1}, a family of loops at
\(g \circ f \circ h\) in every family graph \(\Fam_P\). A global 2-loop
\(\theta : \prod_{c : \mathsf{Ob}} \refl_c = \refl_c\) gives such a
family that is not \(\refl\): transport along \(\theta_c\) in
\(z \mapsto P(z, y)\) turns every point of \(P(c, y)\) into a loop. At
the representable family \(P(z, \star) := (c = z)\) this loop is
\(\theta_c\) itself. So the fixed-\(\mathsf{Ob}\) form of
\(\isContr(\Partial_1)\) implies that every global 2-loop of
\(\mathsf{Ob}\) is trivial (formalized in
\texttt{LowLevels.FixedObjectsObstruction}). It therefore already fails
whenever the universe contains a type with a non-trivial global 2-loop,
such as \(K(\mathbb{Z}, 2)\), whose global 2-loops form \(\mathbb{Z}\).
Its higher instances similarly kill global loops of higher dimension.

Polymorphism in \(\mathsf{Ob}\) removes the problem. A twist of this
kind would need a global 2-loop of every type at once, and under \(\PA\)
every polymorphic family of 2-loops is trivial (formalized in
\texttt{LowLevels.PolymorphicLoops}).

\end{remark}

Under \(\PA\) the universe is a \emph{uniform category}: for every
\(m\), the type of polymorphic \(m\)-fold compositions is contractible.
This is the property that \cref{thm:axinf} rests on. Write
\(\mathsf{Fin}(m+1)\) for the standard finite types, and for a sequence
\(Q : \mathsf{Fin}(m+1) \to \U\) write
\(\mathsf{Maps}(Q) := \prod_{i < m} Q_i \to Q_{i+1}\).

\begin{theorem}[The universe is uniform, formalized]\label{thm:uniform}

Assume \(\PA\). For every \(m : \mathbb{N}\), internally, the types \[
\mathsf{comp}_m := \prod_{Q : \mathsf{Fin}(m+1) \to \U} \mathsf{Maps}(Q) \to Q_0 \to Q_m
\] and \[
\mathsf{famComp}_m := \prod_{\mathsf{Ob}, \mathsf{Ob}', P} \ \prod_{x : \mathsf{Fin}(m+1) \to \mathsf{Ob}} \Big(\prod_{i < m} \Fam_P(x_i, x_{i+1})\Big) \to \Fam_P(x_0, x_m)
\] are contractible, with center composition.

\end{theorem}

\begin{proof}

For \(\mathsf{comp}_m\), fix \(c\), \(Q\), \(f\), and \(u : Q_0\), and
let \(u_i : 1 \to Q_i\) pick out the image of \(u\) in \(Q_i\). For
\(p : \Prop\), collage every \(Q_i\) along \(u_i\); the maps \(f_i\)
lift to the collages, and so does \(u\). Projecting the value of \(c\)
at the collages to \(Q_m\) gives a map \(\Prop \to Q_m\), which is
constant by \cref{lem:prop-null}. At \(\bot\) the collages are the
\(Q_i\) themselves, up to a fibrewise equivalence that commutes with the
maps up to homotopy, which univalence absorbs. So the value there is
\(c(Q, f, u)\). At \(\top\) every collage is contractible, so the value
is \(u_m = f_{m-1}(\cdots f_0(u))\).

For \(\mathsf{famComp}_m\), two more collage arguments reduce to
\(\mathsf{comp}_m\). A family polymorphic in a type of objects is
determined by its values at free objects: collage \(\mathsf{Ob}\) along
\(x : \mathsf{Fin}(m+1) \to \mathsf{Ob}\), with \(P\) pulled back along
the projection. A family polymorphic in a type of parameters,
contravariant in it, is determined pointwise by its values at a single
parameter: collage \(\mathsf{Ob}'\) along \(y : 1 \to \mathsf{Ob}'\). At
\(\mathsf{Ob} = \mathsf{Fin}(m+1)\) and \(\mathsf{Ob}' = 1\), an element
of \(\mathsf{famComp}_m\) is an element of \(\mathsf{comp}_m\).

\end{proof}

This is the uniform-category property of the universe, internally and
uniformly in \(m\). Since iterated path spaces of a contractible type
are contractible, it also says that every family of \(k\)-cells at
polymorphic composites, for any \(k\), is trivial, \emph{whatever its
boundary}. The theorem is closely related to one of Lord's: in a wild
category that factors orthogonally to its own hom-types, there is
exactly one \(k\)-ary composition operation that sends identities to the
identity, for every \(k\) (\citeproc{ref-Lord2026PA}{Lord 2026}, Theorem
3.3.2 and Corollary 3.3.3), and under \(\PA\) this applies to the
universe and its powers. \Cref{thm:uniform} is the version of this that
the canonical towers need. It is about family graphs, polymorphically in
the objects and the parameters; it does not ask that composites of
identities be identities; and it has a direct proof by collages.

The construction of the canonical towers never looks at what the cells
are. It only keeps track of their \emph{dimension} and their
\emph{arity}. For graphs \(H\) and \(K\), write \[
\mathsf{M}_k(H, K) := \prod_{x : \mathsf{Fin}(k+1) \to \mathsf{Ob}} \Big(\prod_{i < k} H(x_i, x_{i+1})\Big) \to K(x_0, x_k), \qquad \mathsf{Op}_k(H) := \mathsf{M}_k(H, H)
\] for the types of \(k\)-ary maps from \(H\) to \(K\) and of \(k\)-ary
operations on \(H\). So \(\mathsf{Op}_2(H) \simeq \Comp(H)\), and
\(\prod_{\mathsf{Ob}, \mathsf{Ob}', P} \mathsf{Op}_k(\Fam_P)\) is
\(\mathsf{famComp}_k\). By recursion on \(d : \mathbb{N}\), let
\(\mathsf{D}_d(A, T)\) be the type of data exhibiting \(T\) as a
\(d\)-fold iterated identity type in \(A\): \[
\mathsf{D}_0(A, T) := (T \simeq A), \qquad \mathsf{D}_{d+1}(A, T) := \textstyle\sum_{B} \mathsf{D}_d(A, B) \times \sum_{x, y : B} \big(T \simeq (x = y)\big).
\] This is structure, not property: in a family of witnesses, the
intermediate types and the end points vary with the parameters. Two
closure properties follow by induction on \(d\). Witnesses are closed
under \(\Pi\), by function extensionality. And if \(A\) is contractible,
then so is every \(T\) with \(\mathsf{D}_d(A, T)\), whatever its
boundary, since the identity types of a contractible type are
contractible.

\begin{theorem}[Dimension of the top cells, formalized]\label{thm:dim}

Assume \(\PA\). For every \(n : \mathbb{N}\), internally, every partial
tower \(\vec c : \Partial_n\), every graph \(H\), and every structure
\(s : \Str(H)\) at the stage \(\mathsf{stageAt}_n(\vec c)\), the type of
top cells over \(s\) is an \((n+1)\)-fold identity type in the
\((n+3)\)-ary operations on \(H\)---that is, the following type is
inhabited: \[
\mathsf{D}_{n+1}\big(\mathsf{Op}_{n+3}(H),\ \Tp(s)\big).
\]

\end{theorem}

The two ingredients of the recursion act on the two indices separately.
Taking sections over the collage with fixed ends raises the dimension by
one (\cref{lem:raise} below), and currying through the Yoneda target
raises the arity by one.

For \(T : \Prop \to \U_1\) and \(t : T(\top) \times T(\bot)\), write
\(\mathsf{Sec}(T; t)\) for the type of sections of \(T\) whose values at
\(\top\) and \(\bot\) are \(t\). Homs and dependent homs are of this
form, up to the transports at the two ends.

\begin{lemma}[Fixing the ends raises the dimension, formalized]\label{lem:raise}

Let \(A : \Prop \to \U_1\), and suppose that \(\mathsf{Sec}(A; a)\) is a
1-fold identity type in \(M\) for every \(a\). If
\(\prod_p \mathsf{D}_d(A(p), T(p))\), then \(\mathsf{Sec}(T; t)\) is a
\((d+1)\)-fold identity type in \(M\) for every \(t\).

\end{lemma}

\begin{proof}

By induction on \(d\). For \(d = 0\), \(T\) is pointwise equivalent to
\(A\). For the step, \(T\) is pointwise equivalent to a family
\(p \mapsto (x_p = y_p)\), with \(x\) and \(y\) sections of a family
\(B\) of \(d\)-fold identity types in \(A\). By function extensionality,
a section of this family is a path \(r : x = y\), and its value at the
two ends is \(\ap_e(r)\), where \(e\) evaluates sections of \(B\) at
\(\top\) and \(\bot\). So, if \(q : e(x) = e(y)\) is the path
corresponding to \(t\), \[
\mathsf{Sec}(T; t) \;\simeq\; \textstyle\sum_{r : x = y} \big(\ap_e(r) = q\big) \;\simeq\; \big((x, q) =_{\fib_e(e(y))} (y, \refl)\big).
\] This is an identity type in \(\fib_e(e(y)) = \mathsf{Sec}(B; e(y))\),
which is a \((d+1)\)-fold identity type in \(M\) by the induction
hypothesis.

\end{proof}

The hypothesis of \cref{lem:raise} is where \(\PA\) enters. It is the
structure-homomorphism principle for operations of every arity.

\begin{lemma}[SHP for operations, formalized]\label{lem:shp-op}

Assume \(\PA\). For \(F : H \to K\) and any ends \(a\),
\(\mathsf{Sec}\big(p \mapsto \mathsf{Op}_k(\GI_F(p));\ a\big)\) is
equivalent to the type of homotopies \(F \circ u = v \circ F^k\) in
\(\mathsf{M}_k(H, K)\), where \(u\) and \(v\) are the two ends of \(a\),
read as operations on \(H\) and on \(K\), and \(F^k\) applies \(F\) to
each letter of a word.

\end{lemma}

\begin{proof}

A product of collages is the collage of the product map, so a \(k\)-ary
operation on \(\GI_F(p)\) is, for each \(x\), a map
\(\GI_{F^k}(p) \to \GI_F(p)\). For maps \(\GI_f(p) \to \GI_g(p)\) the
argument of \cref{thm:shp-bin} applies with one input in place of two:
the codomain part is constant by \cref{lem:cone}, and the fibre part is
determined at \(\top\).

\end{proof}

\begin{proof}[Proof of \cref{thm:dim}]

Fix the type of objects, and argue by induction on \(n\), for
\emph{every} partial tower \(\vec c : \Partial_n\), not only the
canonical one. For \(n = 0\), a top cell over \(s = m\) is a hom of
composition laws along \(L_m\). That is a section of
\(p \mapsto \Comp(\GI_{L_m}(p))\) with fixed ends, so by
\cref{lem:shp-op} it is an identity type in
\(\mathsf{M}_2(H, \Yon(H))\). Currying through
\(\Yon(H)(a, b) = \prod_y H(y, a) \to H(y, b)\) gives \[
\mathsf{M}_k(H, \Yon(H)) \;\simeq\; \mathsf{Op}_{k+1}(H),
\] the extra input \(y\) becoming the first letter of the word. For the
step, let \(c\) be any oracle for
\(\mathit{st} := \mathsf{stageAt}_n(\vec c)\). A top cell over
\((s, t) : \mathsf{step}(\mathit{st}, c).\Str(H)\) is a dependent hom
over \(\iota(s, t) = \pi_1(t)\), in the family of level-\(n\) top cells,
from \(t\) to the canonical top cell (step (i) of the proof of
\cref{thm:level2}). That is a section with fixed ends of
\(p \mapsto \Tp_{\mathit{st}}(\sigma_p)\) over the collage of \(L_m\),
where \(\sigma\) is the section of \(\pi_1(t)\). By the induction
hypothesis at the graphs \(\GI_{L_m}(p)\), each
\(\Tp_{\mathit{st}}(\sigma_p)\) is an \((n+1)\)-fold identity type in
\(\mathsf{Op}_{n+3}(\GI_{L_m}(p))\). So \cref{lem:raise,lem:shp-op} make
the top cell an \((n+2)\)-fold identity type in
\(\mathsf{M}_{n+3}(H, \Yon(H)) \simeq \mathsf{Op}_{n+4}(H)\).

\end{proof}

\begin{corollary}[Canonical towers, formalized]\label{thm:axinf}

Assume \(\PA\). For every \(n : \mathbb{N}\), internally, and every
partial tower \(\vec c : \Partial_n\), the type
\(\Oracle(\mathsf{stageAt}_n(\vec c))\) of its extensions is
contractible. Hence \(\Axinf\) holds: \(\Partial_n\) is contractible for
every \(n\).

\end{corollary}

\begin{proof}

An oracle for \(\mathit{st} := \mathsf{stageAt}_n(\vec c)\) is a product
of top cells over the canonical structures \(\can(\mathsf{Ob}', P)\) on
all family graphs, for all \(\mathsf{Ob}\). By \cref{thm:dim} and
closure under \(\Pi\), \(\Oracle(\mathit{st})\) is an \((n+1)\)-fold
identity type in
\(\prod_{\mathsf{Ob}, \mathsf{Ob}', P} \mathsf{Op}_{n+3}(\Fam_P) = \mathsf{famComp}_{n+3}\),
which is contractible by \cref{thm:uniform}. So \(\Oracle(\mathit{st})\)
is contractible, and
\(\Partial_{n+1} = \sum_{\vec c : \Partial_n} \Oracle(\mathsf{stageAt}_n(\vec c))\)
is contractible by induction on \(n\).

\end{proof}

The proof uses nothing about the boundaries of the cells. It does not
need to know that they are associahedra, or that the canonical cells are
built from \(\refl\). \Cref{thm:uniform} is an \emph{unbiased} statement
about the universe, and \(\Axinf\) is the corresponding \emph{biased}
statement, about the Cayley presentation; counting dimensions is what
connects them. \Cref{sec:dim-consequences} draws further consequences
from \cref{thm:dim}.

\subsection{Correctness}\label{sec:correctness}

At level 1 the recursion is provably correct, from \(\PA\) alone.

\begin{theorem}[Level 1, formalized]\label{thm:level1}

Assume \(\PA\). For every graph \(H\) there is an equivalence \[
\Str_1(H) \;\simeq\; \sum_{m : \Comp(H)} \mathsf{Assoc}(m),
\] where \[
\mathsf{Assoc}(m) := \prod_{a,b,c} \prod_{g, f} \prod_{x} \prod_{h : H(x,a)} m(m(g, f), h) = m(g, m(f, h)).
\]

\end{theorem}

\begin{proof}

By definition, \(\Str_1(H) \equiv \sum_{m : \Comp(H)} \Tp_0(m)\). Over
the base stage, \(\mathsf{Prev}\) is trivial, so the type of hom data
valued in it is contractible, and the coherence condition in
\(\Tp_0(m)\) is vacuous:
\(\Tp_0(m) \simeq \Hm_{\Comp}(L_m; m, \mathsf{fc}_{H^\dagger})\). By
\cref{thm:shp-comp}, this is \[
\textstyle\prod_{a,b,c,g,f} L_m(m(g, f)) = \mathsf{fc}(L_m g, L_m f),
\] an equation in \(\Yon(H)(a, c) = \prod_x H(x, a) \to H(x, c)\), whose
two sides are \(\lambda x\, h.\ m(m(g, f), h)\) and
\(\lambda x\, h.\ m(g, m(f, h))\). Function extensionality finishes the
proof.

\end{proof}

Specializing to one object: \(\mathsf{S}_1\)-structures on \(Y\) are
exactly associative operations on \(Y\).

At level 2 the recursion is correct as well. The proof applies
\cref{prop:glue} one dimension up.

\begin{theorem}[Level 2, formalized]\label{thm:level2}

Assume \(\PA\). For every graph \(H\) there is an equivalence \[
\Str_2(H) \;\simeq\; \sum_{m : \Comp(H)} \ \sum_{\alpha : \mathsf{Assoc}(m)} \mathsf{Pent}(m, \alpha),
\] where, writing \(gf\) for \(m(g, f)\) and leaving the objects
implicit, \[
\mathsf{Pent}(m, \alpha) := \prod_{g, f, h, k} \ \alpha_{gf, h, k} \cdot \alpha_{g, f, hk} \;=\; \ap_{(-)\,k}(\alpha_{g,f,h}) \cdot \alpha_{g, fh, k} \cdot \ap_{g\,(-)}(\alpha_{f,h,k}).
\]

\end{theorem}

The proof uses the canonical oracle only through its uniqueness
(\cref{thm:axinf}), which identifies it with the explicit oracle built
from reflexivities.

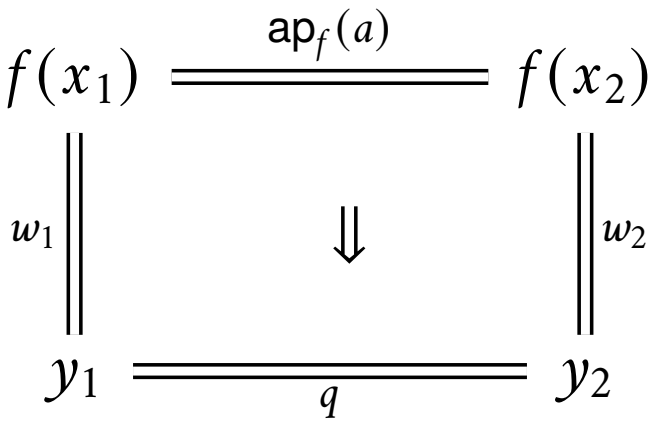
\begin{figure}[ht]
\centering
\begin{tikzcd}[column sep=5em, row sep=3.2em]
f(x_1) \arrow[r, equal, "\ap_f(a)"] \arrow[d, equal, "w_1"'] \arrow[dr, phantom, "\Downarrow"] & f(x_2) \arrow[d, equal, "w_2"] \\
y_1 \arrow[r, equal, "q"'] & y_2
\end{tikzcd}
\caption{Paths in fibres. Over a path $q : y_1 = y_2$, a path from $(x_1, w_1)$ to $(x_2, w_2)$ in the family $\fib_f$ is a path $a : x_1 = x_2$ together with a filler $w_1 \cdot q = \ap_f(a) \cdot w_2$ of this square. In the proof of \cref{thm:level2}, the $\bot$-end fixes $q$ to $\alpha'$, the $\top$-end fixes $a$ to $\alpha$, and the filler is the hexagon.}
\label{fig:fibre-square}
\end{figure}

\begin{proof}

By definition, \(\Str_2(H) \equiv \sum_{s : \Str_1(H)} \Tp_1(s)\). We
proceed in four steps.

\begin{enumerate}
\def\labelenumi{(\roman{enumi})}
\item
  \emph{Top cells are dependent homs.} A level-1 structure is a pair
  \(s = (m, t)\), and its top cell \(t\) provides the level-0 hom data
  \(\iota(s) : \Hm_{\Comp}(L_m; m, \mathsf{fc})\). The hom operator on a
  \(\Sigma\)-family of structures decomposes into a hom together with a
  \emph{dependent} hom over it. So \(\Tp_1(s)\) is the type of dependent
  homs over \(\iota(s)\), in the family of level-1 top cells, from \(t\)
  to the canonical top cell of the strict target. By \cref{thm:axinf},
  the latter is the explicit oracle built from reflexivities, so its
  associator is \(\refl\).
\item
  \emph{An explicit base.} Running the proof of \cref{thm:shp-comp}
  through \cref{prop:glue}, and using forward maps only, gives an
  equivalence \[
  \Theta : \textstyle\prod_{g, f} F(gf) = n(Fg, Ff) \;\simeq\; \Hm_{\Comp}(F; m, n)
  \] whose section is, judgmentally, \(\mathsf{rec}\) of the normal data
  with codomain part \(n\) and fibre part
  \((x_1, w_1), (x_2, w_2) \mapsto (m(x_1, x_2),\, \varphi_{x_1, x_2} \cdot \ap_n(w_1, w_2))\).
  We use \(\Theta\), rather than the equivalence of \cref{thm:shp-comp},
  to identify level-1 top cells with associators. The two
  identifications differ by an automorphism of \(\mathsf{Assoc}(m)\),
  which is immaterial here. Reparametrizing along \(\Theta\), the base
  of step (i) becomes \(\Theta(\varphi)\), where \(\varphi\) is the
  functoriality witness of \(L_m\).
\item
  \emph{The core lemma.} Over \(\Theta(\varphi)\), an associator at the
  collage is a family of paths between the two sides of associativity of
  a normal-form section. By \cref{prop:glue}(2) it is a section of a
  glue type, with normal data \((c', d')\). Its codomain part
  \(c'_{y_1, y_2, y_3} : n(n(y_1, y_2), y_3) = n(y_1, n(y_2, y_3))\) is
  a candidate associator for \(n\), and its fibre part \(d'\) is a
  family of paths in the fibres of \(F\) over \(c'\). Projecting along
  \(\GI_F(\bot) \simeq K\), the \(\bot\)-end says that \(c' = \alpha'\),
  the associator at the \(\bot\)-end. Projecting along
  \(\GI_F(\top) \simeq H\), the \(\top\)-end says that the domain
  component of \(d'\) is \(\alpha\). What remains is the filler of the
  square of \cref{fig:fibre-square}. At the canonical points
  \((F x, x, \refl)\) of the fibres, it is the hexagon \[
  \big(\varphi_{gf,h} \cdot n(\varphi_{g,f}, Fh)\big) \cdot \alpha'_{Fg,Ff,Fh} \;=\; F(\alpha_{g,f,h}) \cdot \big(\varphi_{g,fh} \cdot n(Fg, \varphi_{f,h})\big).
  \] So, for any \(F\), \(m\), \(n\), \(\varphi\), \(\alpha\), and
  \(\alpha'\), dependent homs of associators over \(\Theta(\varphi)\)
  from \(\alpha\) to \(\alpha'\) are exactly fillers of this hexagon.
\item
  \emph{The pentagon.} Take \(F := L_m\), \(n := \mathsf{fc}\), and
  \(\alpha' := \refl\). The hexagon is then an equation between paths in
  \(\Yon(H)\), and paths between such paths are pointwise. Evaluating at
  a further argument \(k\) turns it into \(\mathsf{Pent}(m, \alpha)\)
  with \(\alpha := \mathsf{happly}^2(\varphi)\), as computed in
  \cref{app:level2}. Reindexing along \(\mathsf{happly}^2\) finishes the
  proof.
\end{enumerate}

\end{proof}

At level 3 the recursion is correct as well. The four steps go through
one level up, and the relational cell is now a polyhedron rather than a
polygon.

\begin{figure}[ht]
\centering
\begin{tikzpicture}[scale=0.85,
  v/.style={font=\scriptsize, inner sep=1.5pt},
  w/.style={font=\scriptsize, inner sep=1pt, fill=white, fill opacity=0.85, text opacity=1},
  e/.style={->, >={Stealth[length=4pt]}, shorten >=2pt, shorten <=2pt},
  top/.style={e, very thick},
  tree/.style={e, thick, black!75},
  sub/.style={e, gray},
  wl/.style={font=\small}]
  \coordinate (A) at (-5.71, 1.85);
  \coordinate (B) at (0.00, 6.00);
  \coordinate (C) at (5.71, 1.85);
  \coordinate (D) at (3.53, -4.85);
  \coordinate (E) at (-3.53, -4.85);
  \coordinate (A1) at (-3.75, 0.00);
  \coordinate (E1) at (-2.87, -2.41);
  \coordinate (B1) at (1.40, 3.48);
  \coordinate (C1) at (3.75, 0.13);
  \coordinate (D1) at (3.11, -2.10);
  \coordinate (PAB) at (-1.18, 1.42);
  \coordinate (PC) at (1.73, 0.80);
  \coordinate (PED) at (-0.00, -2.20);
  \coordinate (X) at (0.00, -0.20);
  \fill[blue!7]   (A) -- (A1) -- (PAB) -- (B1) -- (B) -- cycle;
  \fill[orange!9] (B) -- (B1) -- (PAB) -- (X) -- (PC) -- (C1) -- (C) -- cycle;
  \fill[green!8]  (A) -- (A1) -- (PAB) -- (X) -- (PED) -- (E1) -- (E) -- cycle;
  \fill[red!7]    (E) -- (E1) -- (PED) -- (D1) -- (D) -- cycle;
  \fill[violet!8] (D) -- (D1) -- (PED) -- (X) -- (PC) -- (C1) -- (C) -- cycle;
  \draw[top] (A) -- node[w, above left] {$\alpha_{gf,h,k}\,l$} (B);
  \draw[top] (B) -- node[w, above right] {$\alpha_{g,f,hk}\,l$} (C);
  \draw[top] (A) -- node[w, below left] {$\alpha_{g,f,h}\,kl$} (E);
  \draw[top] (E) -- node[w, below] {$\alpha_{g,fh,k}\,l$} (D);
  \draw[top] (D) -- node[w, below right] {$g\,\alpha_{f,h,k}\,l$} (C);
  \draw[tree] (A) -- (A1); \draw[tree] (A1) -- (PAB); \draw[tree] (PAB) -- (X);
  \draw[tree] (B) -- (B1); \draw[tree] (B1) -- (PAB);
  \draw[tree] (C) -- (C1); \draw[tree] (C1) -- (PC); \draw[tree] (PC) -- (X);
  \draw[tree] (E) -- (E1); \draw[tree] (E1) -- (PED); \draw[tree] (PED) -- (X);
  \draw[tree] (D) -- (D1); \draw[tree] (D1) -- (PED);
  \draw[sub] (A1) -- (E1);
  \draw[sub] (B1) -- (PC);
  \draw[sub] (D1) -- (C1);
  \foreach \p in {A,B,C,D,E,A1,B1,C1,D1,E1,PAB,PC,PED,X} \fill (\p) circle (1.3pt);
  \node[v, left]        at (A)   {$(((gf)h)k)l$};
  \node[v, above]       at (B)   {$((gf)(hk))l$};
  \node[v, right]       at (C)   {$(g(f(hk)))l$};
  \node[v, below right] at (D)   {$(g((fh)k))l$};
  \node[v, below left]  at (E)   {$((g(fh))k)l$};
  \node[w, right]       at (A1)  {$((gf)h)(kl)$};
  \node[w, below right] at (E1)  {$(g(fh))(kl)$};
  \node[w, right]       at (B1)  {$(gf)((hk)l)$};
  \node[w, above]       at (C1)  {$g((f(hk))l)$};
  \node[w, below left]  at (D1)  {$g(((fh)k)l)$};
  \node[w, above left]  at (PAB) {$(gf)(h(kl))$};
  \node[w, above right] at (PC)  {$g(f((hk)l))$};
  \node[w, above right] at (PED) {$g((fh)(kl))$};
  \node[w, below right] at (X)   {$g(f(h(kl)))$};
  \node[font=\small, anchor=west] at (-7.2, 5.6) {top face (outside): $\pi_{g,f,h,k}\,l$};
  \node[wl] at (-2.3, 2.9) {$\hat S_1$};
  \node[wl] at (3.0, 2.3)  {$\hat S_2$};
  \node[wl] at (-2.4, -1.0) {$\hat S_3$};
  \node[wl] at (0.1, -3.6)  {$\hat S_4$};
  \node[wl] at (2.0, -1.1)  {$\hat S_5$};
\end{tikzpicture}
\caption{Mac Lane's associahedron $K_5$, drawn through its top face $\pi_{g,f,h,k}\,l$: that face is the outside of the outer pentagon, and the other eight faces fill it. The vertices are the fourteen bracketings of $gfhkl$, and each edge is an instance of $\alpha$. The darker edges are the lifts $V_l$ (\cref{app:level3}), which lead from the vertices of the top face to the right normal form $g(f(h(kl)))$ and together form a tree. Between the lifts from two adjacent vertices lies the lateral face $\hat S_i$ over the edge that joins them (\cref{tab:K5}), shaded: $\hat S_1$ and $\hat S_4$ are a pentagon each, and $\hat S_2$, $\hat S_3$, and $\hat S_5$ are each a naturality square and a pentagon, divided by a thin edge. A $K_5$-filler is a 3-path from the pasting of the top face, $\hat S_1$, and $\hat S_2$ to the pasting of $\hat S_3$, $\hat S_4$, and $\hat S_5$.}
\label{fig:K5}
\end{figure}
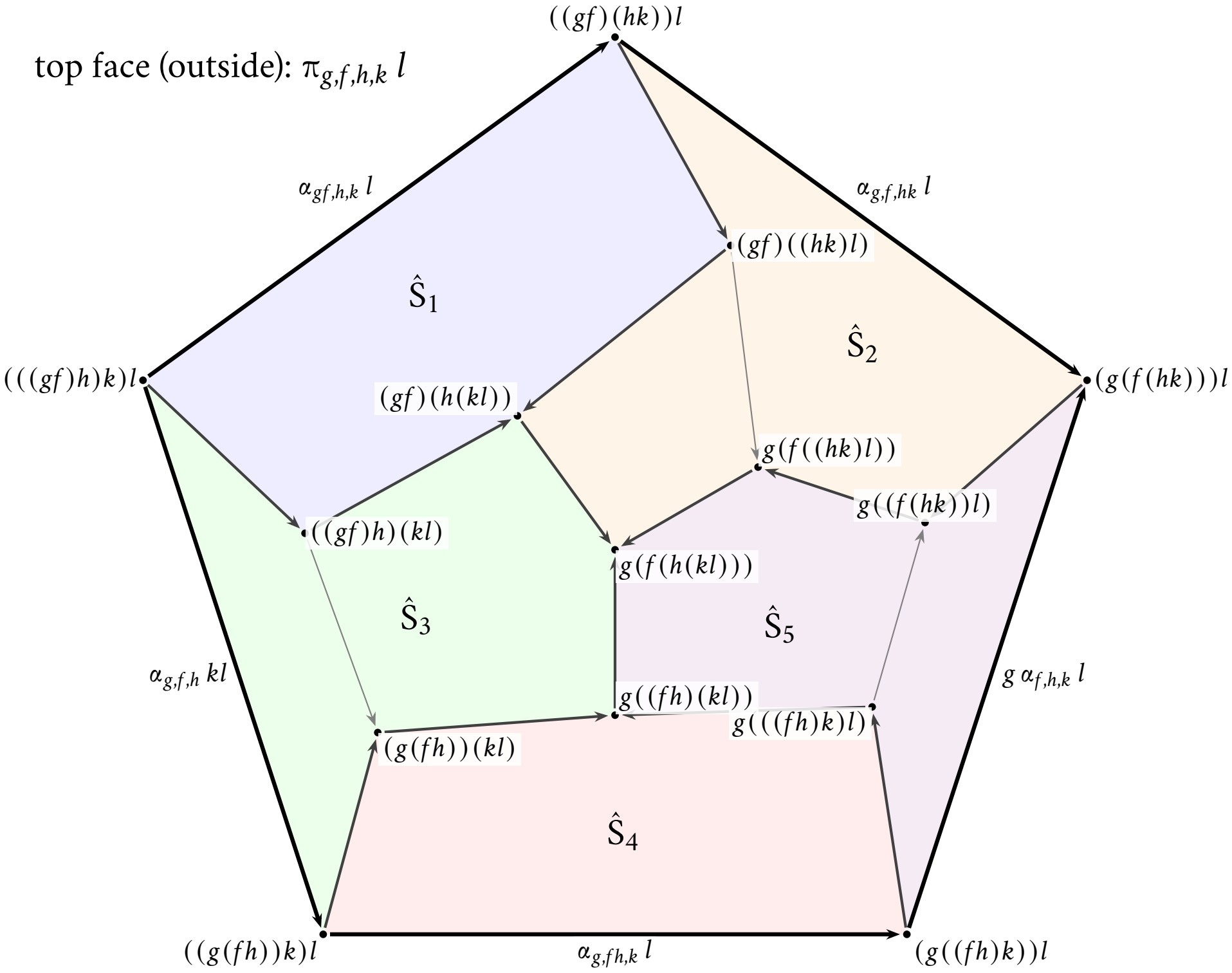

\begin{theorem}[Level 3, formalized]\label{thm:level3}

Assume \(\PA\). For every graph \(H\) there is an equivalence \[
\Str_3(H) \;\simeq\; \sum_{m : \Comp(H)}\ \sum_{\alpha : \mathsf{Assoc}(m)}\ \sum_{\pi : \mathsf{Pent}(m, \alpha)} \mathsf{K}_5(m, \alpha, \pi),
\] where \(\mathsf{K}_5(m, \alpha, \pi)\) is the type of fillers of Mac
Lane's associahedron \(K_5\) (\cref{fig:K5}). For composable
\(g, f, h, k, l\), such a filler is a 3-path between two pastings of the
six pentagons and three naturality squares that make up the boundary of
\(K_5\) (\cref{app:level3}).

\end{theorem}

As at level 2, the proof uses the canonical oracles only through their
uniqueness.

\begin{proof}

Steps (i) and (ii) are as before, one level up, with two refinements
that become necessary at this level.

\begin{itemize}
\tightlist
\item
  \emph{Compatible bases.} The explicit base at level 2 is built over
  the one at level 1. A level-3 structure is read through two sets of
  coordinates: its top cell through the base at level 2, and the
  underlying level-2 structure through the base at level 1 and a core
  lemma. The two readings agree only if the core lemma at level 2 is the
  fibre of the base at level 2 over the base at level 1, so it is
  defined that way.
\item
  \emph{A structure identity principle.} The end conditions of the base
  are analyzed with a structure identity principle, not by transport
  along univalence paths. A level-2 structure, transported along the
  univalence path of a graph equivalence \(E\), equals a given structure
  exactly when the forward maps of \(E\) form explicit relational data.
\end{itemize}

In step (iii), a pentagonator at the collage, over the explicit base, is
again a section of an identity glue type. Its fibre part is now a 2-path
in the fibres of \(F\). Splitting such paths of paths in fibres
identifies dependent homs of pentagonators with fillers of the
multiplihedron \(J_4\). These are hexagons, transported along the
functoriality witnesses of composites or whiskered at outer arguments,
and pasted along the two sides of the pentagon. By \cref{thm:axinf}, the
canonical pentagonator of the strict target is the one built from
\(\refl\).

In step (iv), the \(J_4\)-filler for \(L_m\) is evaluated at a fifth
argument \(l\):

\begin{itemize}
\tightlist
\item
  its top face, the image of \(\pi(g,f,h,k)\) under \(L_m\), becomes the
  pentagon \(\pi(g,f,h,k)\) composed with \(l\);
\item
  each of its five lateral squares becomes the lateral face of \(K_5\)
  over the corresponding edge of that pentagon (\cref{tab:K5}).
\end{itemize}

\end{proof}

\subsection{Correctness at every level}\label{sec:cayley-translation}

The proofs at levels 1, 2, and 3 follow one pattern. The top cell at
level \(n\) is a dependent hom over an explicit base (steps (i) and
(ii)). At the collage it is a section of an identity glue type, whose
fibre part is a \emph{relational cell} of the Cayley map (step (iii)).
Evaluated at one more argument, that cell is the next associahedral cell
(step (iv)). The pattern becomes uniform once the passage from one
level's cell to the next is seen as a translation of type theory. We
describe the two translations involved, state the resulting theorem, and
sketch its proof, which is formalized (\cref{sec:agda}).

\emph{The language of coherences.} Fix a graph \(H\). For \(k \geq 2\),
let \(\mathcal{L}_k\) be the identity-type fragment of dependent type
theory over the signature with a sort \(\mathsf{hom}(a, b)\) for each
pair of objects, a composition \(m\), and constants \(c_3, \dots, c_k\),
where \(c_j\) has the type \(\mathsf{K}_j\) defined below. Its types are
built from the hom sorts by identity types, under an outermost \(\Pi\)
over a word of composable variables, the \emph{letters}. Its terms are
built from letters, \(m\), and the constants by \(\refl\) and path
induction. A composition law on \(H\) with cells \(c_3, \dots, c_k\)
interprets \(\mathcal{L}_k\) in \(H\). Every cell type has the form
\(\mathsf{K}_j = \prod_{x_1, \dots, x_j} \Id\big(L_j(\vec x), R_j(\vec x)\big)\),
for two terms \(L_j\) and \(R_j\) of \(\mathcal{L}_{j-1}\), its
\emph{hemispheres}.

\emph{The relational translation.} Along an identity-on-objects map
\(F : H \to K\), the \emph{relational translation} \(\mathcal{R}_F\) is
the binary parametricity translation of \(\mathcal{L}_k\)
(\citeproc{ref-Reynolds1983}{Reynolds 1983};
\citeproc{ref-BernardyJanssonPaterson2012}{Bernardy et al. 2012}) along
the graph of \(F\). It sends \(\mathsf{hom}(a, b)\) to the relation
\(F(u) = u'\), an identity type to the paths over a related pair, \(m\)
to a functoriality witness, and each constant \(c_j\) to a relational
cell. The functoriality witnesses of \cref{thm:shp-comp}, the hexagons
of step (iii) of the proof of \cref{thm:level2}, and the fillers of
\(J_4\) in the proof of \cref{thm:level3} are the relational cell types
\(\mathcal{R}_F(\Comp)\), \(\mathcal{R}_F(\mathsf{Assoc})\), and
\(\mathcal{R}_F(\mathsf{Pent})\).

\emph{The Cayley translation.} Along the Cayley map \(L_m\), into the
strict structure on \(\Yon(H)\), relational cells can be evaluated
pointwise. The result is a second translation \(\mathcal{C}\), the
\emph{Cayley translation}, indexed by a \emph{world} \(w : H(y, a)\),
the argument at which values of \(L_m\) are evaluated. The target's
composition becomes a shift of world. A term \(t\) of hom sort
translates to its \emph{normal form} \(\mathrm{nf}_w(t)\), the
right-bracketed word \(x_1(x_2(\cdots(x_j\,w)))\), together with a
\emph{lift} \(V_w(t) : m(t, w) = \mathrm{nf}_w(t)\) built from
associators: \[
V_w(x) := \refl, \qquad V_w(t\,s) := \alpha_{t,s,w} \cdot \ap_{t\,(-)}\big(V_w(s)\big) \cdot V_{\mathrm{nf}_w(s)}(t),
\] for a letter \(x\), where \(\mathrm{nf}_w(x) := x\,w\) and
\(\mathrm{nf}_w(t\,s) := \mathrm{nf}_{\mathrm{nf}_w(s)}(t)\). An
identity type translates to squares: over a path \(p : s = t\), its
translation is \(V_w(s) = \ap_{(-)\,w}(p) \cdot V_w(t)\). A constant
translates to the next cell,
\(\mathcal{C}_w(c_j)(\vec x) := c_{j+1}(\vec x, w)\), when its arguments
are letters. At composite arguments \(\vec t\) it is extended by path
induction on the lifts \(V_w(t_i)\), which range over singletons. This
is the \emph{J-extension} of \(c_{j+1}\).

\emph{Cayley cells.} Set \(\mathsf{K}_2 := \Comp\), and for \(j \geq 2\)
let \[
\mathsf{K}_{j+1}(m, c_3, \dots, c_j) := \textstyle\prod_{x_1, \dots, x_j, w} \mathcal{C}_w\big(\Id(L_j, R_j)\big)\big(c_j(\vec x)\big),
\] reading \(\mathcal{C}_w(\Comp)(m)\) for \(j = 2\): the Cayley
translation of \(\mathsf{K}_j\) at \(c_j\), with the world as a new last
letter. Then \(\mathsf{K}_3\) is \(\mathsf{Assoc}(m)\), and
\(\mathsf{K}_4\) is \(\mathsf{Pent}(m, \alpha)\) up to reassociating a
path composite: the evaluation at \(w\) in \cref{app:level2} \emph{is}
the Cayley translation. And \(\mathsf{K}_5\) is Mac Lane's associahedron
(\cref{fig:K5}). Its top face is the translation of \(\pi\), and its
lateral faces are the translations of the edges of the pentagon
(\cref{tab:K5}). Its naturality squares come from J-extensions. For
instance, the edge \(\alpha_{g,f,hk}\) has the composite argument
\(hk\), whose lift at \(l\) is \(\alpha_{h,k,l}\), and the J-extension
of \(\pi_{g,f,hk,l}\) along that lift produces the naturality square of
\(\alpha_{g,f,-}\) along \(\alpha_{h,k,l}\).

\begin{theorem}[Correctness at every level, formalized]\label{thm:correct}

Assume \(\PA\). For every numeral \(n\) and every graph \(H\), \[
\Str_n(H) \;\simeq\; \textstyle\sum_{m : \Comp(H)}\ \sum_{c_3 : \mathsf{K}_3}\ \cdots\ \sum_{c_{n+2} : \mathsf{K}_{n+2}} \unit.
\] That is, a level-\(n\) structure is a composition law together with
fillers of its Cayley cells \(\mathsf{K}_3, \dots, \mathsf{K}_{n+2}\).

\end{theorem}

The proof is by induction on \(n\), in two parts, one for each
translation.

The \emph{hom-operator part} identifies the top cells over a level-\(n\)
structure with the relational cells
\(\mathcal{R}_{L_m}(\mathsf{K}_{n+2})(c_{n+2}, \refl)\). It rests on a
theorem about the language. Say that a value at the collage is in
\emph{normal form} if it is given by a value in the codomain and, to the
extent that \(p\) holds, a related value in the domain. Then every term
of the language takes values in normal form to values in normal form, by
induction on syntax. By \cref{prop:glue}, every section of a cell type
over the collages is the normal form of exactly one relational cell.

The \emph{evaluation lemma} then identifies
\(\mathcal{R}_{L_m}(\mathsf{K}_j)(c_j, \refl)\) with
\(\mathsf{K}_{j+1}\). Its proof relates three readings of each term: its
relational value, its value in the strict target, and its Cayley
translation. That every term respects this relation is again proved by
induction on syntax, and at a cell type the relation is a one-to-one
correspondence.

The induction on \(n\) carries four statements: the theorem itself; an
explicit base \(\Theta_n\) over \(\Theta_{n-1}\), which makes relational
data along any map equivalent to hom data; the statement that the
canonical cells of the strict targets are the ones built from \(\refl\),
by \cref{thm:axinf}; and the agreement of the two readings of a
structure, through its top cell and through the evaluation lemma. At
level 3 the second and the fourth are the compatible bases of the proof
of \cref{thm:level3}. The structure identity principle that was needed
there holds at every level, by an identity-extension lemma for the
language, and is proved separately.

Since the Cayley cells are defined by recursion on syntax,
\cref{thm:correct} is a single statement of two-level type theory, in
which \(n\) is an outer natural number. Two-level type theory is
conservative over HoTT, by a presheaf model over the syntax of its inner
level (\citeproc{ref-Annenkov2023}{Annenkov et al. 2023, sec. 2.6}), and
the argument applies equally when \(\PA\) is added to that level. The
model also validates function extensionality for the outer equality,
which the formalization assumes. So at each numeral \(n\) the theorem is
also one of \(\Hott + \PA\).

\emph{The cells and the associahedra.} The Cayley cells are defined by a
translation, not as polytopes, so it remains to say in what sense they
are the associahedra. For \(\mathsf{K}_3\), \(\mathsf{K}_4\), and
\(\mathsf{K}_5\) this is itself a formalized theorem: they are
equivalent to \(\mathsf{Assoc}\), \(\mathsf{Pent}\), and the type of
fillers of Mac Lane's \(K_5\). In general, the correspondence is one of
facets. Recall that the facets of the associahedron \(K_{k+1}\), on the
letters \(x_1 \cdots x_k\, w\), are given by the blocks of at least two
and at most \(k\) consecutive letters. Call a cell \emph{degenerate} if
it is an instance of a coherence of path algebra, such as a unit,
associativity, or interchange law, whose two sides paste the same lower
cells.

\begin{proposition}[Facets of the Cayley cells]\label{prop:cayley-facets}

For \(k \geq 3\), the boundary of \(\mathsf{K}_{k+1}\) is a pasting of
degenerate cells and of the following cells, one for each facet of
\(K_{k+1}\). Write \(B\) for the block of the facet.

\begin{enumerate}
\def\labelenumi{\arabic{enumi}.}
\tightlist
\item
  For \(B = x_1 \cdots x_k\), the cell is the top face,
  \(c_k(x_1, \dots, x_k)\) composed with \(w\).
\item
  For \(B = x_2 \cdots x_k\, w\), it is \(x_1\) composed with
  \(c_k(x_2, \dots, x_k, w)\).
\item
  For a block of two letters, it is \(c_k\) at the word in which \(B\)
  is one composite letter.
\item
  For a block of \(s\) letters, \(3 \leq s \leq k - 1\), it is the
  naturality cell of \(c_{k+2-s}\), in the argument that \(B\) replaces,
  along \(c_s(B)\).
\end{enumerate}

\end{proposition}

\begin{proof}

By induction on \(k\). The boundary of \(\mathsf{K}_{k+1}\) consists of
the top face and of the translations \(\mathcal{C}_w\) of the facets of
\(\mathsf{K}_k\), so it is enough to know what one facet contributes.

\emph{The clauses.} Let \(F\) be the facet of \(\mathsf{K}_k\) with
block \(B\). Up to degenerate cells, \(\mathcal{C}_w(F)\) is a pasting
of the facet of \(\mathsf{K}_{k+1}\) with the same block; of the facet
with block \(B\,w\), if \(B\) ends the word \(x_1 \cdots x_k\); and of
the facet with block \(x_k\, w\), if \(F\) is the top face of
\(\mathsf{K}_k\). This is read off from the clauses of \(\mathcal{C}\),
one for each kind of facet (\cref{tab:clauses}). It has the form of a
Leibniz rule. In the first facet \(w\) is appended to the outer cell,
and in the second to the inner one; the third comes from the shift of
world in the translation of \(m\). The induction starts with
\(\mathsf{K}_3\), whose facets are its two end points. Their
translations are the lifts \(V_w((x_1x_2)x_3)\) and
\(V_w(x_1(x_2x_3))\), which give four of the five edges of the pentagon.

\emph{The count.} Every facet of \(K_{k+1}\) other than the top face
arises in this way exactly once. If its block does not contain \(w\), it
comes from the facet of \(\mathsf{K}_k\) with the same block. If its
block is \(B\,w\), with \(B\) of at least two letters, it comes from the
one with block \(B\). And if its block is \(x_k\,w\), it comes from the
top face.

\end{proof}

So, apart from degenerate cells, the boundary of \(\mathsf{K}_5\)
consists of nine cells, six pentagons and three naturality squares, as
in \cref{tab:K5}, and that of \(\mathsf{K}_6\) of fourteen, seven of
type \(\mathsf{K}_5\) and seven pentagonal prisms. The count in the
proof is formalized, for every \(k\). The clauses are formalized for
\(\mathsf{K}_5\) and \(\mathsf{K}_6\), where the boundary is shown to be
a pasting in which each facet is a separately defined cell. For larger
\(k\) this step is on paper, and in all cases it is read off from the
definitions, rather than proved, that the remaining cells are
degenerate. We do not pursue the further question whether the types of
\(A_n\)-structures obtained here are equivalent to those given by other
definitions, which present the same boundaries as different pastings.

\subsection{Consequences of the dimension theorem}\label{sec:dim-consequences}

\Cref{thm:dim} says more than \cref{thm:axinf} uses. At the canonical
tower it says, internally for all \(n\), that a structure of the next
level adds one cell of the right shape.

\begin{corollary}[Cells of the right shape, formalized]\label{cor:shape}

Assume \(\PA\). For every \(n : \mathbb{N}\), internally, every graph
\(H\), and every \(s : \Str_n(H)\), the type \(\Tp_n(s)\) of top cells
over \(s\) is a type of \((n+1)\)-cells between two parallel \(n\)-cells
in \(\mathsf{Op}_{n+3}(H)\).

\end{corollary}

These are the dimension and the arity of a filler for the associahedron
\(K_{n+3}\). So it is settled internally that each level adds exactly
one cell of this shape.

The argument of \cref{thm:dim} applies to homomorphisms along any map,
not only along the Yoneda map, and without the final currying.

\begin{proposition}[Restriction fibres, formalized]\label{prop:resfib}

Assume \(\PA\). For every \(n : \mathbb{N}\), internally, every
\(F : H \to K\), and all \(s : \Str_{n+1}(H)\) and
\(t : \Str_{n+1}(K)\), the fibres of restriction \[
\Hm_{\Str_{n+1}}(F; s, t) \longrightarrow \Hm_{\Str_n}(F; \pi_1 s, \pi_1 t)
\] are \((n+2)\)-fold identity types in \(\mathsf{M}_{n+3}(H, K)\).

\end{proposition}

\begin{proof}

As in the step of the proof of \cref{thm:dim}, with \(K\) in place of
\(\Yon(H)\): a fibre is a type of dependent homs over the given hom,
hence a section with fixed ends of a family of \((n+1)\)-fold identity
types in \(\mathsf{Op}_{n+3}(\GI_F(p))\), and
\cref{lem:raise,lem:shp-op} apply.

\end{proof}

Bounds on the ambient types now cut the towers off. Truncating the
hom-types bounds the dimension at which the cells become trivial, and
bounding the length of composable words in the source bounds their
arity.

\begin{corollary}[Truncation, formalized]\label{cor:trunc}

Assume \(\PA\), and let \(r \geq 0\).

\begin{enumerate}
\def\labelenumi{\arabic{enumi}.}
\tightlist
\item
  If the hom-types of \(H\) are \(r\)-types, then \(\Tp_r(s)\) is a
  proposition, and \(\Tp_n(s)\) is contractible for \(n \geq r + 1\).
  Hence \(\mathsf{SC}(H) \simeq \Str_{r+1}(H)\).
\item
  If the hom-types of \(K\) are \(r\)-types, then
  \(\mathsf{Fun}_\infty(F; s, t) \simeq \Hm_{\Str_r}(F; s_r, t_r)\) for
  every \(F : H \to K\).
\end{enumerate}

\end{corollary}

\begin{proof}

The types \(\mathsf{Op}_k(H)\) and \(\mathsf{M}_k(H, K)\) inherit the
truncation of the hom-types, and a \(d\)-fold identity type in an
\(r\)-type is an \((r - d)\)-type, hence contractible once
\(d \geq r + 2\). For (1), use \cref{thm:dim}; for (2),
\cref{prop:resfib}. In both cases the maps of the tower are equivalences
from some stage on, and the limit of a tower whose maps are equivalences
from stage \(N\) on is its stage \(N\).

\end{proof}

With correctness at levels 1 to 3, this describes the whole infinite
tower on graphs of low truncation level, internally:

\begin{center}
\renewcommand{\arraystretch}{1.2}
\begin{tabular}{ll}
hom-types & an $\infty$-semicategory structure is \\ \hline
sets & an associative composition (\cref{thm:level1}) \\
groupoids & a composition with an associator and a filler of the pentagon (\cref{thm:level2}) \\
2-types & the same, with a filler of $K_5$ (\cref{thm:level3}) \\
\end{tabular}
\end{center}

The first line is \cref{thm:set-valued} below, which also has a proof
independent of \cref{thm:dim}.

\begin{corollary}[Bounded words, formalized]\label{cor:words}

Assume \(\PA\), and suppose that \(H\) has no composable words of length
greater than \(N \geq 2\). Then \(\mathsf{SC}(H) \simeq \Str_{N-2}(H)\),
and
\(\mathsf{Fun}_\infty(F; s, t) \simeq \Hm_{\Str_{N-2}}(F; s_{N-2}, t_{N-2})\)
for every \(F : H \to K\).

\end{corollary}

\begin{proof}

For \(k > N\) the types \(\mathsf{Op}_k(H)\) and \(\mathsf{M}_k(H, K)\)
are contractible, since all of their inputs are empty. By \cref{thm:dim}
the top cells over level-\(n\) structures are then contractible once
\(n + 3 > N\), and by \cref{prop:resfib} restriction from level
\(n + 1\) to level \(n\) is an equivalence in the same range, that is,
from level \(N - 2\) on.

\end{proof}

If \(N \leq 1\) there are no composable pairs, and even the data at
level 0 are trivial (\cref{thm:shp-comp}).

\begin{remark}[Small representatives]\label{rem:small}

Although \(\Str_n(H)\) quantifies over \(\Prop\), it is essentially
small for every small graph \(H\). If \(A\) is essentially small and
\(\mathsf{D}_d(A, T)\), then so is \(T\), by induction on \(d\): at the
successor step, form the identity type of the small representative of
the intermediate type. So by \cref{thm:dim} the top cells have small
representatives, uniformly, and so does \(\Str_n(H)\) (formalized). The
same holds for \(\mathsf{SC}(H)\), as a countable limit of small types.
The same induction, with \cref{prop:resfib} in place of \cref{thm:dim},
makes \(\Hm_{\Str_n}(F; s, t)\) and \(\mathsf{Fun}_\infty(F; s, t)\)
essentially small (not formalized). So \(\infty\)-functor data between
small \(\infty\)-semicategories stay in the universe to which \(\PA\)
applies, and the fibre of \(\SST\) over a fixed \(X\) is small.

\end{remark}

\section{Instances}\label{sec:instances}

\subsection{$\infty$-semigroups}

Taking \(\mathsf{Ob} := 1\), a graph is just a type \(Y\), regarded as
the graph \(\mathsf{B}Y\) with \(\mathsf{B}Y(\star, \star) := Y\). We
define \[
A_{n+2}\text{-}\mathsf{Sgp}(Y) := \Str_n(\mathsf{B}Y), \qquad \infty\text{-}\mathsf{Sgp}(Y) := \mathsf{SC}(\mathsf{B}Y), \qquad \infty\text{-}\mathsf{Hom}(f; s, t) := \mathsf{Fun}_\infty(f; s, t).
\] The Yoneda target \(\Yon(\mathsf{B}Y)(\star, \star)\) is
\(1 \to Y \to Y\), judgmentally, and the canonical \(\infty\)-structure
on the endomorphisms of \(Y\) is \(\can_\infty(\lambda\_\,\_.\,Y)\).

\begin{corollary}[Level-1 semigroups, formalized]\label{cor:sgp1}

Assume \(\PA\). For every \(Y : \U\),
\(A_3\text{-}\mathsf{Sgp}(Y) \simeq \sum_{\mu : Y \to Y \to Y} \prod_{x, y, z} \mu(\mu(x, y), z) = \mu(x, \mu(y, z))\).

\end{corollary}

The one-object case is already of interest. By
\cref{thm:correct,prop:cayley-facets}, \(\infty\text{-}\mathsf{Sgp}(Y)\)
is a type of non-unital \(A_\infty\)-structures on an arbitrary type,
defined uniformly in a finitely axiomatized extension of HoTT.

\subsection{$\infty$-semicategories and $\infty$-functors}

For general \(\mathsf{Ob}\), \(\mathsf{SC}(H)\) is a type of
\(\infty\)-semicategory structures on \(H\) with object type
\(\mathsf{Ob}\), and \(\mathsf{Fun}_\infty(F; s, t)\) is the type of
\(\infty\)-functor data on an identity-on-objects map. Restricting to
identity-on-objects maps loses nothing for the purpose of defining
\emph{diagrams}, by a standard trick: a diagram with object part \(X\)
is the same thing as an identity-on-objects functor into the full image
of \(X\), which is a family graph and so carries the canonical
\(\infty\)-structure. \Cref{sec:sst} spells this out for semi-simplicial
types.

\subsection{Semi-simplicial types}\label{sec:sst}

Let \(\Delta_+\) be the semicategory with objects \(\mathbb{N}\) and
with \(\Delta_+(m, n)\) the set of strictly increasing maps
\([m] \to [n]\) for \(m < n\) (the non-identity face maps; we omit
identities because the recursion produces non-unital structures). Its
composition is a composition law
\(\mathsf{fc}_\Delta : \Comp(\Delta_+^{\mathrm{op}})\), strictly
associative, and its hom-types are sets.

\begin{figure}[ht]
\centering
\begin{tikzcd}[column sep=large, row sep=large]
{[0]} & {[1]} \arrow[l, shift left=1.2] \arrow[l, shift right=1.2] & {[2]} \arrow[l, shift left=2] \arrow[l] \arrow[l, shift right=2] & \cdots \arrow[l, shift left=2.4] \arrow[l, shift left=0.8] \arrow[l, shift right=0.8] \arrow[l, shift right=2.4] & \Delta_+^{\mathrm{op}} \arrow[d, "F"', "\text{id on objects}"] \\
X_0 & X_1 \arrow[l, shift left=1.2] \arrow[l, shift right=1.2] & X_2 \arrow[l, shift left=2] \arrow[l] \arrow[l, shift right=2] & \cdots \arrow[l, shift left=2.4] \arrow[l, shift left=0.8] \arrow[l, shift right=0.8] \arrow[l, shift right=2.4] & \mathsf{C}[X]
\end{tikzcd}
\caption{The identity-on-objects trick. A semi-simplicial type is a family $X : \mathbb{N} \to \U$ (bottom row) together with an identity-on-objects $\infty$-functor from $\Delta_+^{\mathrm{op}}$ (top row) to the family graph $\mathsf{C}[X](a,b) = X_a \to X_b$, which is strictly associative and so carries the canonical $\infty$-structure. Only the face maps are drawn; the coherence data live in $\mathsf{Fun}_\infty$.}
\label{fig:sst}
\end{figure}
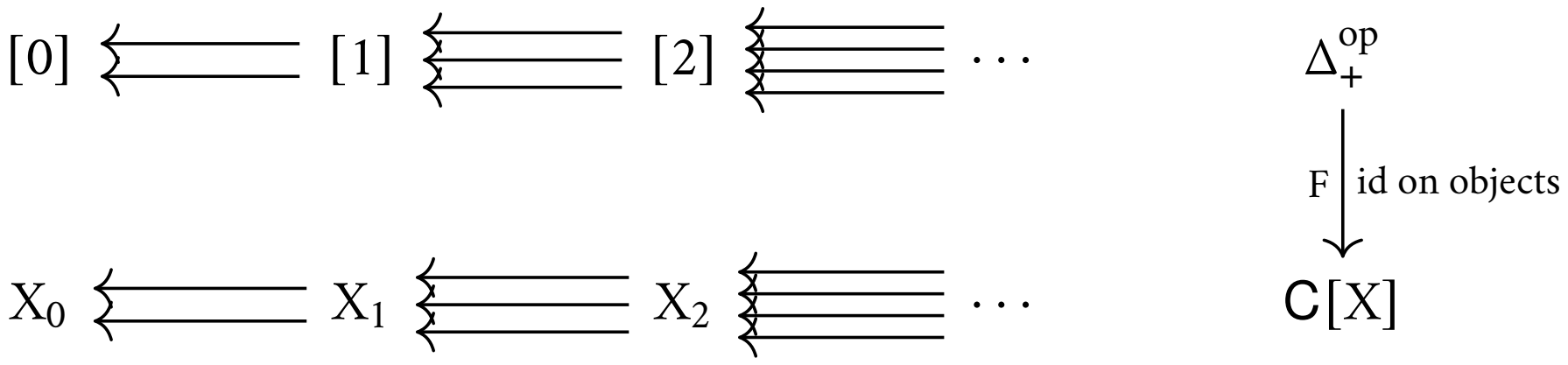

A semi-simplicial type should be a functor
\(\Delta_+^{\mathrm{op}} \to \U\). The universe is not a graph on
\(\mathsf{Ob} = \mathbb{N}\), but the full image of any such functor is.
Given \(X : \mathbb{N} \to \U\), let \(\mathsf{C}[X]\) be the family
graph \[
\mathsf{C}[X](a, b) := X(a) \to X(b), \qquad \text{i.e.}\quad \mathsf{C}[X] \cong \Fam_{P} \text{ with } \mathsf{Ob}' := 1,\ P(a, \star) := X(a),
\] the isomorphism being a trivial \(\Pi\) over \(1\). A functor
\(\Delta_+^{\mathrm{op}} \to \U\) with object part \(X\) is then the
same thing as an identity-on-objects functor
\(\Delta_+^{\mathrm{op}} \to \mathsf{C}[X]\) (\cref{fig:sst}), and
\(\mathsf{C}[X]\), being a family graph, carries the canonical
\(\infty\)-structure.

To define semi-simplicial types we need an \(\infty\)-structure on
\(\Delta_+^{\mathrm{op}}\) that extends \(\mathsf{fc}_\Delta\). The
hom-types of \(\Delta_+^{\mathrm{op}}\) are sets, and on set-valued
graphs the recursion leaves no room to choose.

\begin{theorem}[Structures on set-valued graphs, formalized]\label{thm:set-valued}

Assume \(\PA\), and let \(H\) be a graph whose hom-types are sets. Then:

\begin{enumerate}
\def\labelenumi{\arabic{enumi}.}
\tightlist
\item
  for every \(n : \mathbb{N}\), the projection
  \(\Str_n(H) \to \Comp(H)\) is an embedding, and its fibre over every
  associative composition is inhabited;
\item
  hence every associative \(m : \Comp(H)\) extends to an
  \(\infty\)-semicategory structure on \(H\), and the type of such
  extensions is contractible.
\end{enumerate}

\end{theorem}

Here \(n\) is an \emph{internal} natural number. So
\cref{thm:set-valued} is a single statement of \(\Hott + \PA\), not a
schema.

\begin{proof}

By \cref{cor:trunc}(1) at \(r = 0\), the top cells over level-\(n\)
structures are contractible for \(n \geq 1\), so the projections
\(\Str_{n+1}(H) \to \Str_n(H)\) are equivalences from \(n = 1\) on and
\(\mathsf{SC}(H) \simeq \Str_1(H)\). By \cref{thm:level1},
\(\Str_1(H) \simeq \sum_{m} \mathsf{Assoc}(m)\), and
\(\mathsf{Assoc}(m)\) is a proposition because the hom-types are sets.

\end{proof}

There is also an independent proof, formalized in
\texttt{Instances.SetValuedGraphs}, which uses neither \cref{thm:dim}
nor \cref{thm:axinf}. It is an induction on \(n\), simultaneously for
all set-valued graphs, that also carries the statement that homs of
level-\(n\) structures between set-valued graphs form propositions. Top
cells are then unique because their sections over the collage are
determined and their end conditions are paths in sets, and they exist
because a top cell can be built pointwise on the collage of the Cayley
map, where the hexagon it asks for is a 2-path in a set.

\begin{corollary}[The structure on $\Delta_+$, formalized]\label{cor:delta}

Assume \(\PA\). There is a unique \(\infty\)-semicategory structure
\(\delta\) on \(\Delta_+^{\mathrm{op}}\) whose level-0 component is
\(\mathsf{fc}_\Delta\).

\end{corollary}

\begin{proof}

The hom-types of \(\Delta_+^{\mathrm{op}}\) are sets of strictly
increasing maps between finite ordinals. These are sets by Hedberg's
theorem, since \(\mathsf{Fin}\) has decidable equality and \(<\) is a
proposition. Composition of such maps is associative. Now apply
\cref{thm:set-valued}.

\end{proof}

\begin{definition}[Semi-simplicial types]\label{def:sst}

Let \(\delta : \mathsf{SC}(\Delta_+^{\mathrm{op}})\) be the
\(\infty\)-structure of \cref{cor:delta}. Then \[
\SST := \sum_{X : \mathbb{N} \to \U}\ \sum_{F : \prod_{a,b} \Delta_+^{\mathrm{op}}(a,b) \to \mathsf{C}[X](a,b)} \mathsf{Fun}_\infty\big(F;\ \delta,\ \can_\infty(\lambda a\,\_.\,X(a))\big).
\]

\end{definition}

The trick avoids any need for the universe \emph{itself} to be
\(\Prop\)-null, which it is not (the inclusion \(\Prop \to \U\) is not
constant). Every collage that occurs is a collage of maps between small
types.

Moreover, \(\mathsf{Fun}_\infty(F; \delta, \can_\infty)\) involves the
Cayley recursion for both the source and the target, and both are
strict. The target is a family graph, and the source is set-valued, so
every cell of \(\delta\) above its composition is trivial. So the
multiplihedra degenerate on both sides (\cref{sec:stasheff}), and with
both ends strict they collapse not onto associahedra but onto cubes. The
facets that survive form one opposite pair for each of the \(k - 1\)
gaps in a composable word of length \(k\): compose the two adjacent
letters in the source, or apply \(F\) to each and compose in the target.
This is the cubical form of homotopy-coherent maps of Boardman and Vogt
(\citeproc{ref-BoardmanVogt1973}{1973}), so
\(\mathsf{Fun}_\infty(F; \delta, \can_\infty)\) should be the type of
homotopy-coherent diagrams \(\Delta_+^{\mathrm{op}} \to \U\) with object
part \(X\). Over the inverse category \(\Delta_+^{\mathrm{op}}\), such
diagrams are classically equivalent to Reedy fibrant ones, and these are
given by the usual tower of matching-object conditions.

To make this precise, write \(\SST_{\leq N}\) for \cref{def:sst} formed
on the full subgraph of \(\Delta_+^{\mathrm{op}}\) on the degrees
\(0, \dots, N\). The usual definition of semi-simplicial types up to
degree \(N\), with which we compare it, is a tower of families over
boundaries (\citeproc{ref-Herbelin2015}{Herbelin 2015}).

\begin{definition}[The dependent tower]\label{def:dep}

By recursion on \(k\), let \[
\mathsf{Dep}_{<0} := 1, \qquad \mathsf{Dep}_{<k+1} := \sum_{D : \mathsf{Dep}_{<k}} \big(\mathsf{Sk}_k(D, [k]) \to \U\big),
\] where \(\mathsf{Sk}_k(D, [n])\) is the type of labelings by \(D\) of
the faces of \([n]\) of dimension less than \(k\):
\(\mathsf{Sk}_0 := 1\), and \[
\mathsf{Sk}_{k+1}\big((D, X), [n]\big) := \sum_{\ell : \mathsf{Sk}_k(D, [n])}\ \prod_{\theta : [k] \hookrightarrow [n]} X(\ell|_\theta),
\] with \(\ell|_\theta\) the restriction of the labeling \(\ell\) to the
face \(\theta\). So \(\mathsf{Sk}_k(D, [k])\) is the type of boundaries
of a \(k\)-simplex. Let
\(\mathsf{Dep}_{\leq N} := \mathsf{Dep}_{<N+1}\).

\end{definition}

This definition needs restriction to be functorial. In two-level type
theory it is, up to the equality of the outer level, by the same
recursion, with \(k\) and \(n\) outer natural numbers. At each numeral
the recursion computes away and leaves a type of HoTT. For \(N = 3\), up
to reassociating and currying, it is the familiar \[
\begin{aligned}
\mathsf{Dep}_{\leq 3} \simeq \sum_{V : \U}\ \sum_{E : V \to V \to \U}\ \sum_{T}\ \prod_{a,b,c,d : V}\ \prod_{\substack{ab,\, bc,\, cd,\\ ac,\, bd,\, ad}}\ & T(ab, bc, ac) \to T(ab, bd, ad) \\
& {} \to T(ac, cd, ad) \to T(bc, cd, bd) \to \U,
\end{aligned}
\] with \(T : \prod_{a,b,c : V} E(a,b) \to E(b,c) \to E(a,c) \to \U\)
(the vertices are left implicit in its arguments).

\begin{theorem}[Semi-simplicial types in every degree, formalized]\label{thm:sst-all}

Assume \(\PA\). For every numeral \(N\),
\(\SST_{\leq N} \simeq \mathsf{Dep}_{\leq N}\). There is no hypothesis
on the types of simplices.

\end{theorem}

\begin{proof}[Sketch of the proof]

By induction on \(N\).

\begin{itemize}
\tightlist
\item
  \emph{Cells.} The hom-operator part of the proof of \cref{thm:correct}
  applies to homs along any map of graphs. Along
  \(\Delta_{\leq N}^{\mathrm{op}} \to \mathsf{C}[X]\) it turns the
  \(\infty\)-functor data into relational cells. Read at points, these
  are paths between faces of simplices, paths between such paths, and so
  on, one cell for each chain of composable faces and each simplex.
\item
  \emph{Top degree.} Split off the top degree. The data there are a type
  \(X_N\) with a map \(b_N : X_N \to C\) into the type \(C\) of
  \emph{cones}, the compatible boundaries of an \(N\)-simplex in the
  lower data: a cone has an element for each face, a path for each face
  of a face, and a cell for each longer chain of faces. The equivalence
  \(\sum_{X : \U} (X \to C) \simeq (C \to \U)\) turns \((X_N, b_N)\)
  into a family over \(C\). So it remains to identify \(C\) with the
  type of boundaries in the dependent tower.
\item
  \emph{Faces.} A cone over the faces of dimension at most \(k\) is a
  cone over those of dimension less than \(k\) with, for each
  \(k\)-dimensional face, a label and all the cells that involve the
  face. Each of these cells contains the matching cell of the smaller
  cone exactly once, as a free face. So the cells contract, and what
  remains at each face is a point of the family \(X_k\) over the
  restricted boundary.
\item
  \emph{Splitting.} That cones split in this way requires the language
  of coherences to be natural along maps of graphs, compatibly with
  composites of two and of three maps. This is proved with one model of
  the language, uniform in the number of maps, in diagrams over the
  faces of a simplex.
\item
  \emph{Restriction.} The induction also needs that the identification
  of cones with boundaries commutes with restriction to a face. Here
  \(\PA\) is used once more. Two restrictions of a cone, both
  polymorphic in the data, can differ only by polymorphic loops, and
  these are trivial.
\end{itemize}

\end{proof}

So \(N \mapsto \SST_{\leq N}\) is a uniform definition of the truncated
semi-simplicial types: it is a single family over the internal natural
numbers, and at each numeral, by \cref{thm:sst-all} and the
conservativity of two-level type theory, \(\Hott + \PA\) proves it
equivalent to the explicit type. We have not proved that these
equivalences commute with truncation from degree \(N + 1\) to degree
\(N\), which a comparison for \(\SST\) itself, the type of
semi-simplicial types with simplices in all degrees, would need. In
degrees \(N \leq 4\) the theorem also has a direct proof, by enumeration
of the faces, and the tower of \cref{def:dep} is the explicit one there,
up to reassociating and currying.

When the simplices are truncated, more can be said, for all degrees at
once and internally. For 2-types this rests on a computation of the
multiplihedron \(J_4\) along a map into a family graph, whose strict
cells turn \(J_4\) into a cube.

\begin{theorem}[$J_4$ with a strict target, formalized]\label{thm:j4-cube}

Let \(H\) be a graph with a composition, an associator \(\alpha\), and a
pentagonator \(\pi\) for \(\alpha\), and let \(F : H \to \Fam_P\) be an
identity-on-objects map with functoriality paths \(\varphi\) and, for
each composable triple, a hexagon for \(\alpha\) and the strict
associator of \(\Fam_P\). Fix a composable quadruple in \(H\), write
\(0, \dots, 4\) for its objects, \(F_{ij}\) for the images of its
composites, \(\varphi_{ijk}\) for its ten functoriality paths, and
\(\eta_{ijkl}\) for its five hexagons, which are squares of functions.
Then the type of fillers of \(J_4\) at the quadruple
(\cref{thm:level3}), with the strict cells of \(\Fam_P\), is equivalent
to the type of families of cubes, one at each point \(y\) of \(P\) over
the object \(0\). The cube at \(y\) is an equality between two pastings
of six squares, \(\eta_{0234}\), \(N\), and \(\eta_{0124}\) on one side,
and \((F_{34})_*\eta_{0123}\), \(\eta_{0134}\), and \(\eta_{1234}\) on
the other, where the hexagons are evaluated at \(y\) (the last at
\(F_{01}(y)\)) and \(N\) is the naturality square of \(\varphi_{234}\)
along \(\varphi_{012}(y)\). Here \(\varphi\) and \(\eta\) stand for the
data transported along the five associativity paths of the quadruple and
along \(\pi\).

\end{theorem}

\begin{proof}

By path induction, in two stages. The transported data are defined by
the same inductions, so no hypothesis on \(H\) is needed. First the five
associativity paths are removed: two have a free end, then one more,
\(\pi\) removes a fourth, and the last has a free end once the three
distinct composites are variables. This reduces to a source whose
composition is judgmentally associative, with \(\alpha\) and \(\pi\)
reflexivity. There six of the ten functoriality paths have a free end,
and each of the other four forms a contractible pair with a hexagon.
What is left is one 2-loop, the hexagon \(\eta_{0234}\), and both sides
then say that it is \(\refl\), the second pointwise.

\end{proof}

\begin{theorem}[Levelwise sets, groupoids, and 2-types, formalized]\label{thm:sst-levelwise}

Assume \(\PA\).

\begin{enumerate}
\def\labelenumi{\arabic{enumi}.}
\tightlist
\item
  The part of \(\SST\) whose types of simplices are sets is equivalent
  to the type of semi-simplicial sets: families of sets \(X\) with a
  face map \(d_f : X(n) \to X(m)\) for each \(f : \Delta_+(m, n)\),
  satisfying the simplicial identities
  \(d_{g \circ f} = d_f \circ d_g\).
\item
  The part of \(\SST\) whose types of simplices are 1-types is
  equivalent to the type of non-unital pseudofunctors
  \(\Delta_+^{\mathrm{op}} \to \mathsf{Gpd}\): face maps, a path
  \(\varphi_{g,f} : d_{g \circ f} = d_f \circ d_g\) for each composable
  pair, and for each composable triple the coherence of these paths with
  the associativity of \(\Delta_+\), pointwise.
\item
  The part of \(\SST\) whose types of simplices are 2-types is
  equivalent to the type of families of 2-types with the data of (2),
  the coherences now as squares of functions, and for each composable
  quadruple and each point a cube: an equality of the two pastings of
  the five coherence squares of the quadruple and the naturality square
  of \(\varphi\) along \(\varphi\), as in \cref{thm:j4-cube}, for the
  data transported along the associativity paths of \(\Delta_+\).
\end{enumerate}

All three statements are internal, for all degrees at once.

\end{theorem}

\begin{proof}

If every \(X(n)\) is an \(r\)-type, so are the hom-types of
\(\mathsf{C}[X]\), and by \cref{cor:trunc}(2) the \(\infty\)-functor
data are hom data of level \(r\). At \(r = 0\), \cref{thm:shp-comp}
identifies these with functoriality witnesses, which are the simplicial
identities. At \(r = 1\), the core lemma in the proof of
\cref{thm:level2}, which holds along an arbitrary \(F\), identifies them
with functoriality witnesses and hexagon fillers. The associator of the
target is \(\refl\) by the uniqueness of the canonical towers, and at
points the hexagons are the coherences. At \(r = 2\), the core lemma in
the proof of \cref{thm:level3} also holds along an arbitrary \(F\) into
a family graph, and identifies the data with level-1 data and a filler
of \(J_4\). The canonical level-2 cell of the target is the strict
pentagonator, so \cref{thm:j4-cube} identifies these fillers with the
cubes.

\end{proof}

\section{Which coherence problem are we solving?}\label{sec:coherence}

It is worth being precise about what the construction does and does not
establish. The strongest formulation of the coherence problem asks for a
uniform definition of semi-simplicial types \emph{over the standard
universe \(\mathcal{U}\) in bare HoTT, with no additional assumptions or
structure.} We have, evidently, not achieved quite that, since our
construction relies on \(\PA\). Nevertheless, our construction solves
the coherence problem within an \emph{axiomatic} extension of HoTT,
rather than one which fundamentally alters its judgmental structure and
semantics. Moreover, the axiom \(\PA\), for all its strength, can be had
for relatively little cost semantically: as we show in the following
subsection, every model of a minimal theory \(\T\), which asks only for
a suitable interval, has a univalent universe, closed under \(\Sigma\),
\(\Pi\), and identity types, that satisfies \(\PA\), and such models are
easy to come by. And on a deeper level, there is a sense in which our
construction comes remarkably close to solving the coherence problem
outright: bare HoTT possesses a universe that satisfies \(\PA\), and so
admits the Cayley recursion, but that HoTT cannot prove distinct from
\(\mathcal{U}\), as we demonstrate below.

\subsection{A minimal theory, and its models}

The proofs of \cref{sec:collage} use \(\PA\) in only two ways. They use
\(\Prop\) as a bounded distributive lattice of propositions, with
\(\bot \neq \top\), through which the collage is defined. And they use
the fact that the types involved are \(\Prop\)-null. This suggests
isolating a minimal theory.

\begin{definition}[The theory $\T$]\label{def:T}

\(\T\) is HoTT extended by a locally small set \(\I\) (its identity
types are small, though \(\I\) itself need not be) with the structure of
a bounded distributive lattice \((\I, 0, 1, \wedge, \vee)\), the axiom
\(0 \neq 1\), and the axiom that \(\mathsf{Bool}\) is \(\I\)-null,
i.e.~that \(\const : \mathsf{Bool} \to (\I \to \mathsf{Bool})\) is an
equivalence. Write \(\U_{\I}\) for the subuniverse of \(\I\)-null small
types.

\end{definition}

Collages make sense in \(\T\) with \(\I\) in place of \(\Prop\):
\(\GI_f(i) := \sum_{y} ([i = 1] \to \fib_f(y))\), whose ends are \(X\)
at \(1\) and \(Y\) at \(0\) (using \(0 \neq 1\)). If \(X\) and \(Y\) are
\(\I\)-null, then so is every \(\GI_f(i)\), since null types are closed
under \(\Sigma\) and under exponentials by arbitrary types. The proofs
of \cref{lem:cone,thm:shp-id,thm:shp-bin,thm:shp-comp} then go through
for graphs valued in \(\U_{\I}\), using the lattice laws
\(i \wedge 1 = i\) and \(i \wedge 0 = 0\) in place of propositional
extensionality, and the contractibility of \(\sum_{i : \I}[i = 1]\) in
place of that of \(\sum_{p : \Prop}\langle p \rangle\). (By
\cref{prop:prop-null}(4) below, \(\I\)-null types are \(\Prop\)-null, so
these results also follow from the ones for \(\Prop\).) The relationship
between \(\T\) and \(\PA\) is as tight as one could want:

\begin{proposition}[$\T$ and $\PA$]\label{prop:T-PA}

\begin{enumerate}
\def\labelenumi{\arabic{enumi}.}
\tightlist
\item
  \(\Hott + \PA\) interprets \(\T\), with \(\I := \Prop_{\U}\) and
  \(\U_{\I} = \U\).
\item
  (formalized) \(\T\) proves \(\PA\) for \(\U_{\I}\): for every
  \(A : \U_{\I}\), \(\const : A \to (\U_{\I} \to A)\) is an equivalence.
\end{enumerate}

\end{proposition}

\begin{proof}

\begin{enumerate}
\def\labelenumi{(\arabic{enumi})}
\item
  \(\Prop\) is a locally small set, since
  \((p = q) \simeq (\langle p \rangle \simeq \langle q \rangle)\), and a
  bounded distributive lattice under \(\wedge\),
  \(\vee := \lVert - + - \rVert\), \(\bot\), and \(\top\), and
  \(\bot \neq \top\); \(\mathsf{Bool}\), like every small type, is
  \(\Prop\)-null by \cref{lem:prop-null}.
\item
  Let \(g : \U_{\I} \to A\) and \(X : \U_{\I}\). The family
  \(E(i) := ([i = 1] \to X)\) lands in \(\U_{\I}\), again by closure of
  null types under exponentials, with \(E(1) \simeq X\) and
  \(E(0) \simeq 1\) (as \(0 \neq 1\)). Since \(A\) is \(\I\)-null,
  \(g \circ E : \I \to A\) is constant, so
  \(g(X) = g(E(1)) = g(E(0)) = g(1)\) by univalence. Thus every \(g\) is
  constant at \(g(1)\).
\end{enumerate}

\end{proof}

Part (2) is the analogue, for \(\I\)-null types, of a result of Lord's:
\(\PA\) holds for the modal types of the modality that nullifies a
family of small inhabited types, one of which is a set with two distinct
points (\citeproc{ref-Lord2026PA}{Lord 2026}, Corollary 5.2.2). The
proof above does not use the reflector, which matters because \(\I\)
need not be small.

So \(\T\) is, up to the choice of subuniverse, the same thing as
\(\PA\), and, by \cref{prop:prop-null} below, the same thing as the
negation of weak excluded middle. One gives up the claim that \emph{all}
small types are null, and keeps the essential content: an interval that
is directed (a lattice with \(0 \neq 1\)) and connected (for the types
one cares about). The axioms on \(\I\) are close to those on the
directed interval of simplicial type theory
(\citeproc{ref-RiehlShulman2017}{Riehl and Shulman 2017};
\citeproc{ref-GratzerWeinbergerBuchholtz2024}{Gratzer et al. 2024}). The
difference is that nothing here requires the interval to be
\emph{total}, or requires the theory to be judgmentally extended, and
the subuniverse of interest is carved out by nullness rather than by a
modality on the judgmental level.

Taking \(\I := \Prop\) sharpens this. The proof of \cref{prop:T-PA}(2)
uses neither the lattice nor the nullity of \(\mathsf{Bool}\), only two
points and the small propositions \([i = 1]\), which hold at \(1\) and
fail at \(0\). \(\Prop\) has these in plain HoTT, with
\([p = \top] \simeq \langle p \rangle\). So the \(\Prop\)-null types
satisfy \(\PA\) with no axiom at all, and what an axiom has to supply is
types that are \(\Prop\)-null.

\begin{proposition}[The $\Prop$-null types, formalized]\label{prop:prop-null}

Write \(\U_{\Prop}\) for the subuniverse of \(\Prop\)-null small types,
and \(\mathsf{WLEM}\) for weak excluded middle,
\(\prod_{p : \Prop} \neg p + \neg\neg p\).

\begin{enumerate}
\def\labelenumi{\arabic{enumi}.}
\tightlist
\item
  \(\U_{\Prop}\) satisfies \(\PA\), and it contains every subuniverse
  that contains the propositions and satisfies \(\PA\). Hence \(\PA\)
  holds if and only if every small type is \(\Prop\)-null.
\item
  The following are equivalent: there is an interval as in \cref{def:T};
  \(\mathsf{Bool}\) is \(\Prop\)-null; \(\neg\mathsf{WLEM}\). Under
  them, every type with decidable equality is \(\Prop\)-null.
\item
  Under \(\mathsf{WLEM}\), every \(\Prop\)-null type is a proposition.
\item
  For every interval \(\I\), every \(\I\)-null type is \(\Prop\)-null:
  \(\U_{\I} \subseteq \U_{\Prop}\).
\item
  A small type \(Y\) is \(\Prop\)-null if and only if \cref{thm:shp-id}
  holds for the maps into \(Y\), and already if it holds for the points
  \(1 \to Y\).
\end{enumerate}

\end{proposition}

\begin{proof}

\begin{enumerate}
\def\labelenumi{(\arabic{enumi})}
\item
  That \(\U_{\Prop}\) satisfies \(\PA\) is the proof of
  \cref{prop:T-PA}(2) with \(\I := \Prop\). For maximality, let \(V\) be
  such a subuniverse, \(A\) in \(V\), and \(g : \Prop \to A\). The map
  \(X \mapsto g(\isContr(X))\) out of \(V\) is constant, by \(\PA\) for
  \(V\), and it agrees with \(g\) on the propositions, which lie in
  \(V\), so \(g\) is constant. For the second claim,
  \cref{lem:prop-null} gives one direction, and if every small type is
  \(\Prop\)-null, then \(\U_{\Prop}\) is all of \(\U\). This equivalence
  can also be read off from Lord's results
  (\citeproc{ref-Lord2026PA}{Lord 2026}, Corollary 2.0.9 and Proposition
  4.2.4); what is new here is that the subuniverse satisfies \(\PA\)
  unconditionally.
\item
  Given an interval and \(w : \mathsf{WLEM}\), applying \(w\) to
  \([i = 1]\) gives a map \(\I \to \mathsf{Bool}\) that takes different
  values at \(0\) and \(1\), so \(\mathsf{Bool}\) is not \(\I\)-null.
  Conversely, assume \(\neg\mathsf{WLEM}\), and let \(f : \Prop \to A\),
  where \(A\) has decidable equality. If \(f(q) \neq f(\bot)\) for some
  \(q\), then for every \(p\), deciding whether
  \(f(p \wedge q) = f(\bot)\) gives \(\neg p\) if it holds, since \(p\)
  would make \(p \wedge q = q\), and \(\neg\neg p\) if it fails, since
  \(\neg p\) would make \(p \wedge q = \bot\). That is weak excluded
  middle, so \(f(q) = f(\bot)\) for every \(q\), and \(A\) is
  \(\Prop\)-null. In particular \(\mathsf{Bool}\) is, and then \(\Prop\)
  is an interval, as in the proof of \cref{prop:T-PA}(1). That
  \(\mathsf{Bool}\) is \(\Prop\)-null exactly when weak excluded middle
  fails is also (\citeproc{ref-Lord2026PA}{Lord 2026}, Proposition
  2.0.4).
\item
  Given \(x, y : X\) and \(w : \mathsf{WLEM}\), the map sending \(p\) to
  \(x\) if \(\neg p\) and to \(y\) if \(\neg\neg p\) takes \(\bot\) to
  \(x\) and \(\top\) to \(y\). If \(X\) is \(\Prop\)-null, the map is
  constant, so \(x = y\).
\item
  Given \(f : \Prop \to X\) and \(q : \Prop\), the map
  \(i \mapsto f([i = 1] \wedge q)\) out of \(\I\) is constant if \(X\)
  is \(\I\)-null, and its values at \(0\) and \(1\) are \(f(\bot)\) and
  \(f(q)\). This is a case of (\citeproc{ref-Lord2026PA}{Lord 2026},
  Corollary 2.0.9), for which it is enough that \(\I\) be locally small,
  with two distinct points.
\item
  The proof of \cref{thm:shp-id} uses \(\PA\) only through the nullness
  of \(Y\). Conversely, a map \(g : \Prop \to Y\) is a section of the
  collage of the point \(g(\top) : 1 \to Y\) with ends \(\star\) and
  \(g(\bot)\), so the theorem for that point gives
  \(g(\top) = g(\bot)\), and applying this to
  \(q \mapsto g(p \wedge q)\) gives \(g(p) = g(\bot)\).
\end{enumerate}

Parts (1)--(4), the second direction of (5), and \cref{prop:T-PA}(2) are
formalized without \(\PA\) (module \texttt{Recursion.PropNullTypes}),
for intervals in a weaker sense: two points and a small proposition
\([i = 1]\) that holds at \(1\) and fails at \(0\). The lattice of
\cref{def:T} is not needed, and its join would need propositional
truncation, which the formalization does not have; so the statement in
(2) that \(\Prop\) is an interval in the lattice sense is on paper.

\end{proof}

So the role of \(\PA\) is not to make \emph{some} universe parametric,
since \(\U_{\Prop}\) always is, but to put every small type into it.
Part (2) is a relative of a theorem of Simpson recorded by Booij et al.
(\citeproc{ref-BELS2018}{2018}, Theorem 5): weak excluded middle holds
exactly when there is an extensional, strongly non-constant map from the
universe to \(\mathsf{Bool}\). By (4), \(\Prop\) is the best interval:
no other interval gives a larger subuniverse. So \(\U_{\Prop}\) has
three descriptions: the types that cannot distinguish the propositions,
the largest parametric subuniverse that contains them, and the types for
which the most basic structure-homomorphism principle holds.

In plain HoTT it is closed under \(\Sigma\), \(\Pi\), identity types,
retracts, and embeddings, since a type embedded in a \(\Prop\)-null type
is a sum of propositions over it. It is also closed under W-types whose
labels are \(\Prop\)-null, whatever their arities. For
\(W := W_{a : A} B(a)\) it is enough that evaluation at \(\bot\), a
retraction of \(\const : W \to (\Prop \to W)\), has contractible fibres,
and this follows by induction on \(w = \mathsf{sup}(a, h)\). The fibre
over \(w\) consists of labels \(g : \Prop \to A\) with \(g(\bot) = a\),
which form a contractible type because \(A\) is \(\Prop\)-null, and then
of subtrees over them; with the labels contracted to \(\const(a)\), what
remains is the product over \(b : B(a)\) of the fibres over the subtrees
\(h(b)\), which are contractible by the inductive hypothesis.

Under \(\neg\mathsf{WLEM}\), \(\U_{\Prop}\) contains \(\mathsf{Bool}\),
\(\mathbb{N}\), and every type with decidable equality, so it contains
many sets, and it is closed under binary sums, since a map
\(\Prop \to A + B\) composed with the tag map to \(\mathsf{Bool}\) is
constant, so the map lands in one summand. It also contains every small
type with a tight apartness: in the proof of (2), cotransitivity can
replace decidability, since if \(f(q)\) is apart from \(f(\bot)\), then
\(f(p \wedge q)\) is apart from one of them, which gives \(\neg p\) or
\(\neg\neg p\). This works for large types too, such as the Dedekind
reals, which are not small unless propositions are resized. (The
formalization has cotransitivity as a sum; the truncated form also
works, since \(\neg p + \neg\neg p\) is a proposition.) Whether it
contains types that are not sets depends on the model or additional
axioms. Since every proposition is \(\Prop\)-null, the propositions of
\(\U_{\Prop}\) are those of \(\U\), so its collages and hom operator are
the ones of this paper.

\begin{remark}[Higher types in $\U_{\Prop}$]\label{rem:higher-null}

In presheaves of spaces on a small category \(C\), let \(\I\) be a
presheaf with two global points that are disjoint, so that \(0 \neq 1\)
holds internally. A constant presheaf \(\Delta K\) is \(\I\)-null as
soon as the colimit, or shape, of \(y(c) \times \I\) is contractible for
every object \(c\), since the exponential \((\Delta K)^{\I}\) at \(c\)
is the space of maps from that shape to \(K\). This holds when \(C\) has
finite products and \(\I\) is representable, say \(\I = y(i)\), since
then \(y(c) \times \I\) is representable: so in presheaves on finite
nonempty posets with \(\I := y[1]\), and in Lord's models of
\(\infty\)-functor categories on nonempty finite sets with
\(\I := y(2)\). It also holds in simplicial spaces with
\(\I := \Delta[1]\), since \(\Delta[n] \times \Delta[1]\) is the nerve
of a poset with a least element. In these models \(\T\) holds, since
\(\mathsf{Bool}\) is constant, and every constant presheaf is
\(\I\)-null, hence \(\Prop\)-null by \cref{prop:prop-null}(4). So
\(\U_{\Prop}\) contains the constant presheaves of every homotopy type,
the circle and the spheres among them, which interpret the higher
inductive types. When \(C\) has finite products and \(\I = y(i)\), more
is true: a presheaf \(X\) is \(\I\)-null exactly when each
\(X(c) \to X(c \times i)\) is an equivalence, a condition preserved by
colimits, which are computed pointwise. The same holds in every slice,
so \(\U_{\I}\), a subuniverse of \(\U_{\Prop}\), is closed under
colimits internally there. For these models, and as far as colimits go,
this answers a question of Lord's: whether the parametric universe is
closed under quotients and higher inductive types as they are formed in
the ambient universe (\citeproc{ref-Lord2026PA}{Lord 2026, sec. 6.2}).

On nonempty finite sets, with \(\I := y(2)\), more is true still:
\(\U_{\Prop} = \U_{\I}\). The map \(e : \I \to \Prop\),
\(i \mapsto [i = 1]\), has a retraction \(r\), which sends a sieve on
\(c\) to the set of points \(1 \to c\) that it contains, that is, to a
map \(c \to 2\); \(r\) is natural because every map acts on both sides
by preimage. Then \(\const_{\I} = e^* \circ \const_{\Prop}\) and
\(\const_{\Prop} = r^* \circ \const_{\I}\), with
\(e^* \circ r^* = \mathrm{id}\), exhibit \(\const_{\I}\) as a retract of
\(\const_{\Prop}\), so every \(\Prop\)-null type is \(\I\)-null; the
converse is \cref{prop:prop-null}(4). Moreover, the closed \(\I\)-null
types there are exactly the constant presheaves. Nullness gives
equivalences \(X(1) \simeq X(2^n)\) along the terminal maps, and every
nonempty finite set \(c\) is a retract of some \(2^n\), so the map
\(X(1) \to X(c)\) is a retract of one of these, hence an equivalence.
(For the universe that nullifies all the representables, this
description is in (\citeproc{ref-Lord2026PA}{Lord 2026, sec. 5.2.2}).)
So in this model, which is the simplest of Lord's, with spaces as the
base, the closed \(\Prop\)-null types are exactly the spaces, and
\(\U_{\Prop}\) is closed under colimits internally. In simplicial spaces
and on finite nonempty posets, the representables are \(\Prop\)-null as
well. An element of a representable is determined by its restrictions to
points, where \(\Prop\) has only \(\bot\) and \(\top\), and over \([1]\)
the truth values that hold only at \(1\) and only at \(0\) join these in
both directions, which a monotone map must collapse. So there
\(\U_{\Prop}\) contains the constant presheaves and the representables,
and it is not closed under pushouts.

\end{remark}

\begin{corollary}[The paper in $\U_{\Prop}$]\label{cor:wlem-reading}

\begin{enumerate}
\def\labelenumi{\arabic{enumi}.}
\tightlist
\item
  In plain HoTT, every result of \cref{sec:collage,sec:recursion} and of
  the first two parts of \cref{sec:instances} that assumes \(\PA\) holds
  for graphs and families whose hom-types are \(\Prop\)-null, over
  arbitrary types of objects and parameters, except the two statements
  of \cref{rem:why-poly}, which also need the identity types of the type
  of objects to be \(\Prop\)-null, for instance \(\mathsf{Ob}\) in
  \(\U_{\Prop}\). In particular, every \(\Prop\)-null type \(Y\) has a
  type \(\infty\text{-}\mathsf{Sgp}(Y)\) of \(\infty\)-semigroup
  structures, and correctness holds for it at every level
  (\cref{thm:correct}), with no axiom.
\item
  In \(\Hott + \neg\mathsf{WLEM}\), this extends to \cref{sec:sst}, and
  so to semi-simplicial types whose types of simplices are
  \(\Prop\)-null, with their comparison with the dependent tower in
  every degree (\cref{thm:sst-all}). The types of objects may as well be
  required to be \(\Prop\)-null.
\end{enumerate}

\end{corollary}

\begin{proof}

The proofs use \(\PA\) only through the \(\Prop\)-nullness of the types
involved (\cref{lem:prop-null}). Those types are built from the
hom-types and propositions by \(\Sigma\), \(\Pi\), and identity types,
under which \(\U_{\Prop}\) is closed in plain HoTT, over arbitrary
domains. The types of objects and parameters, \(\mathbb{N}\), and the
finite types that index words occur only as domains of \(\Pi\)-types or
as types of objects. Types of objects and parameters are collaged: in
the proof of \cref{thm:uniform} along a word
\(\mathsf{Fin}(m+1) \to \mathsf{Ob}\) and along a point of
\(\mathsf{Ob}'\), and at level 1 along a map from a four-element type.
These collages are never required to be \(\Prop\)-null. The polymorphic
data are evaluated at collages of family values, which are
\(\Prop\)-null, being built by \(\Sigma\), \(\Pi\), and identity types.
The exceptions are the statements of \cref{rem:why-poly}: the
obstruction uses the family \(z \mapsto (c = z)\), and the triviality of
polymorphic 2-loops needs \(\Omega^2(\mathsf{Ob}, c)\) to be
\(\Prop\)-null. The proof of \cref{thm:correct} uses \(\PA\) through the
canonical towers and at one further place, \cref{prop:glue}, at iterated
identity types of the hom-types of the target. So part (1) needs no
axiom; the canonical towers come from \cref{thm:axinf}, whose proof goes
through as it stands. In \cref{sec:sst} the thinnings are the hom-types
of \(\Delta_+^{\mathrm{op}}\), and the collages of \(\infty\)-functor
data along \(\Delta_+^{\mathrm{op}} \to \mathsf{C}[X]\) contain the
fibres of the map, which are sums over thinnings. The thinnings have
decidable equality, so they are \(\Prop\)-null under
\(\neg\mathsf{WLEM}\) (\cref{prop:prop-null}(2)), and then so are these
collages. The proof of \cref{thm:sst-all} also evaluates polymorphic
data at representable families,
\(b \mapsto \sum_{\theta} (w(\theta) = b)\) for \(\theta\) ranging over
the faces of a simplex, and these are \(\Prop\)-null for the same
reason. If the types of objects are required to be \(\Prop\)-null, the
collage in the proof of \cref{thm:uniform} is too, and
\(\neg\mathsf{WLEM}\) takes care of it. The same argument works for
\(\U_{\I}\) in place of \(\U_{\Prop}\) under \(\T\), since there every
type with decidable equality is \(\I\)-null. This is a reading of the
formalization, checked against it module by module, but not itself
formalized. Without \(\neg\mathsf{WLEM}\), the construction of
\cref{sec:sst} does not go through for \(\U_{\Prop}\), since
\(\mathsf{Bool}\) is a retract of every set of thinnings with two
distinct elements.

\end{proof}

Under weak excluded middle the corollary is degenerate, since
\(\U_{\Prop}\) then consists of just the propositions.

\subsection{A synthetic method}\label{sec:outlook}

\cref{cor:wlem-reading} suggests a \emph{relative} formulation of the
coherence problem: for a given subuniverse \(V\) of \(\U\), one may just
as well ask for the existence of coherent structures relative to \(V\)
as for the full universe \(\U\). For some choices of \(V\), this is
trivial, e.g.~for \(V = \U_{\leq n}\), the subuniverse of
\(n\)-truncated small types, any higher coherent structure over \(V\)
bottoms out at some finite level and so it is possible to give a direct
definition of higher structures over such a universe. To avoid such
triviality, we require that the choice of \(V\) be such that HoTT cannot
prove that \(V\) is not the whole of \(\U\), as this forces any solution
to the coherence problem for \(V\) to be something that could, in
principle, apply to arbitrary types and hence must furnish a properly
\emph{uniform} definition of higher coherences.

By \cref{cor:wlem-reading}, one can take \(V = \U_{\Prop}\) to obtain a
solution to this relativized version of the problem: in ordinary HoTT
for \(\infty\)-semigroups and \(\infty\)-semicategories, and, by the
construction of \cref{sec:sst}, for semi-simplicial types under the
negation of weak excluded middle. What HoTT cannot do on its own is show
that \(\U_{\Prop}\) contains any types beyond just the propositions
themselves, since HoTT admits classical (and weakly classical) models in
which \(\U_{\Prop}\) contains only the propositions. But neither can
HoTT distinguish \(\U_{\Prop}\) from the full universe \(\U\), since it
likewise admits models in which \(\U_{\Prop} = \U\) (namely, every model
of \(\mathsf{HoTT} + \PA\)).

But nothing in this is special to \(\U_{\Prop}\), apart from the fact
that bare HoTT already provides it. What matters is that the universe
over which one works satisfies the Parametricity Axiom.

\begin{definition}[Parametric universes]\label{def:parametric}

A \emph{parametric universe} is a subuniverse
\(\mathcal{P} \subseteq \U\) that contains the propositions, is closed
under \(\Sigma\), identity types, and \(\Pi\) over arbitrary types, and
satisfies \(\mathsf{PA}_{\mathcal{P}}\).

\end{definition}

Bare HoTT has the parametric universe \(\U_{\Prop}\). Extensions of it
may present others: \(\U_{\I}\), for the interval of a model of \(\T\);
the universe of discrete types, in cohesive HoTT with sufficient
cohesion (\citeproc{ref-Shulman2018}{Shulman 2018};
\citeproc{ref-Aberle2024}{Aberlé 2024}; \citeproc{ref-Lord2026PA}{Lord
2026}); the modal types of a nullification as in
(\citeproc{ref-Lord2026PA}{Lord 2026}, Corollary 5.2.2); and \(\U\)
itself, under \(\PA\). By \cref{prop:prop-null}(1) every parametric
universe is contained in \(\U_{\Prop}\). So \cref{cor:wlem-reading}
applies to all of them, and as far as definitions are concerned,
\(\U_{\Prop}\) is the universal case. But the largest parametric
universe need not be the most useful one. In presheaves of spaces on the
finite nonempty posets, for instance, \(\U_{\Prop}\) is not closed under
pushouts, while the smaller \(\U_{\I}\) is closed under all colimits
(\cref{rem:higher-null}). What sets one parametric universe apart from
another is which types it contains, and under which constructions it is
closed.

This suggests a synthetic method for doing homotopy type theory in a
setting where semi-simplicial types and their relatives are definable:
work over a parametric universe \(\mathcal{P}\), and postulate, or
verify in the models of interest, that \(\mathcal{P}\) contains the
types one needs. The possible assumptions form a ladder.

\begin{enumerate}
\def\labelenumi{\arabic{enumi}.}
\tightlist
\item
  \emph{\(\mathcal{P}\) contains \(\mathsf{Bool}\) and \(\mathbb{N}\)},
  and so the finite types. This implies the negation of weak excluded
  middle, by \cref{prop:prop-null}(2), and then the whole paper can be
  read for families valued in \(\mathcal{P}\), by
  \cref{cor:wlem-reading}(2). For \(\mathcal{P} = \U_{\Prop}\) it is
  equivalent to the negation of weak excluded middle, and gives every
  type with decidable equality, and every small type with a tight
  apartness.
\item
  \emph{\(\mathcal{P}\) contains particular higher inductive types},
  such as the circle, the spheres, and suspensions of types in
  \(\mathcal{P}\).
\item
  \emph{\(\mathcal{P}\) is closed under pushouts}, or under higher
  inductive types generally, so that it contains every cell complex
  built from types in \(\mathcal{P}\).
\item
  \emph{\(\mathcal{P}\) contains a univalent universe \(\U_0\)}, closed
  under the type formers of HoTT, so that \(\mathcal{P}\) is an internal
  model of HoTT with one univalent universe.
\item
  \emph{\(\mathcal{P}\) is all of \(\U\)}, which is \(\PA\). Over a
  universe \(\U\) that is closed under all of the above constructions,
  this includes each of the previous rungs.
\end{enumerate}

For \(\mathcal{P} = \U_{\Prop}\), each rung is an axiom that one may add
to bare HoTT, controlling which types may form parts of higher-coherent
structures. We have already met the first, \(\neg\mathsf{WLEM}\); and
\(\PA\), at the top, makes \(\U_{\Prop}\) the whole universe. (Over an
impredicative univalent universe, the first rung needs no axiom: such a
universe satisfies \(\neg\neg\PA\) (\citeproc{ref-Lord2026PA}{Lord
2026}, Corollary 4.5.3), and hence \(\neg\mathsf{WLEM}\).) In plain
HoTT, \(\U_{\Prop}\) contains the propositions and is closed under
\(\Sigma\), \(\Pi\), identity types, retracts, embeddings, and W-types
with \(\Prop\)-null labels. So for inductive types the only obstacle is
the sum over their constructors, which is where weak excluded middle
enters; beyond that, the obstacle is higher constructors. In particular,
in plain HoTT \(\U_{\Prop}\) is not provably closed under colimits,
since \(\mathsf{Bool} = 1 + 1\) belongs to it exactly when weak excluded
middle fails.

For a parametric universe that comes with an extension of HoTT, how far
up the ladder it goes is a question about that extension, or about a
model of it. In the presheaf models of \cref{rem:higher-null},
\(\U_{\Prop}\) reaches the second rung for the constant types, which
include the spheres, and on a site with finite products \(\U_{\I}\)
reaches the third. On nonempty finite sets the two universes agree; in
simplicial spaces and on finite nonempty posets, \(\U_{\Prop}\) stops at
the second. All of these models reach the fourth, for the constant
family on a small univalent universe of spaces. At every stage, maps
between constant presheaves are maps of spaces, since a representable
has a contractible colimit, so that family is a univalent universe
closed under \(\Sigma\), \(\Pi\), and identity types; and it and its
types are constant, hence \(\Prop\)-null.

\emph{Classical universes inside parametric ones.} The Parametricity
Axiom is anti-classical: as soon as \(\mathcal{P}\) contains
\(\mathsf{Bool}\), \(\mathsf{PA}_{\mathcal{P}}\) refutes excluded middle
for small propositions, and with it the axiom of choice for small sets.
But it says nothing against either in a smaller universe
\(\U' \subseteq \mathcal{P}\). It is a statement about maps \emph{out
of} \(\mathcal{P}\), and a map that is defined on \(\U'\) by cases need
not extend to \(\mathcal{P}\). So a parametric universe may contain a
universe in which classical mathematics can be done, and in Lord's
models this is the usual situation. For every Grothendieck
\(\infty\)-topos \(\mathcal{G}\) there is a model with a parametric
universe that contains a copy of the universe of \(\mathcal{G}\)
(\citeproc{ref-Lord2026PA}{Lord 2026}, Theorem 5.2.8). If
\(\mathcal{G}\) is the \(\infty\)-topos of spaces, the copy consists of
the constant presheaves, and satisfies excluded middle and choice
because spaces do (compare (\citeproc{ref-Lord2026PA}{Lord 2026},
Proposition 5.2.7), for universes of sets). The same holds for the
crisply discrete types in the models of real-cohesive HoTT, where
excluded middle for them is a common axiom
(\citeproc{ref-Shulman2018}{Shulman 2018}). Over such a \(\mathcal{P}\),
the Cayley recursion defines \(\infty\)-semicategories whose hom-types
are ordinary spaces.

So, at least as far as Grothendieck \(\infty\)-topoi are concerned, a
model of HoTT can always be embedded in one in which \(\PA\) is
available for reasoning about higher structures over the original. This
is not so for constructions that use classical principles. Excluded
middle for a universe passes to every universe contained in it, so a
model in which it fails cannot be embedded in this way in one in which
it holds. (The embedding is a statement about models. Whether it is
conservative to add a parametric universe above a given one is an open
question (\citeproc{ref-Lord2026PA}{Lord 2026, sec. 6.2}).)

\emph{Hierarchies of parametric universes.} The construction of such
models as outlined above can be iterated. Carried out inside a model
with a parametric universe \(\mathcal{P}\), it gives a model with a
second parametric universe \(\mathcal{P}'\) that has \(\mathcal{P}\) as
one of its types (\citeproc{ref-Lord2026PA}{Lord 2026, sec. 5.2.2} and
6.2). From the point of view of this paper, this is a strong form of the
fourth rung. Since \(\mathcal{P}'\) is closed under \(\Sigma\), \(\Pi\),
and identity types, the types of structures over \(\mathcal{P}\), such
as the type of \(\infty\)-semigroups in \(\mathcal{P}\), or that of
semi-simplicial types with simplices in \(\mathcal{P}\), belong to
\(\mathcal{P}'\). So one can use the larger parametric universe to
reason about the higher structures defined over the smaller one: they
can themselves be the objects and the hom-types of higher structures
over \(\mathcal{P}'\), and so on along any such hierarchy, of any finite
length.

In this picture, parametricity, and with it a uniform account of higher
coherence, is always available on the types that cannot distinguish the
propositions, and the foundational question becomes which types those
are. In this sense, parametricity is after all a cousin to
univalence---an axiom that serves to \emph{unlock} the latent
higher-dimensional structure of type theory.

\secend

\section{Related work}\label{sec:related}

\paragraph{Strict layers.}

Two-level type theory
(\citeproc{ref-AltenkirchCapriottiKraus2016}{Altenkirch et al. 2016};
\citeproc{ref-Annenkov2023}{Annenkov et al. 2023}) and Voevodsky's HTS
(\citeproc{ref-Voevodsky2013HTS}{Voevodsky 2013}) add an outer layer of
strict equality in which the infinite tower of coherences can be written
down directly, at the price of a fibrancy discipline. Semi-simplicial
types (\citeproc{ref-Herbelin2015}{Herbelin 2015}), complete semi-Segal
types (\citeproc{ref-CapriottiKraus2018}{Capriotti and Kraus 2018}), and
much else become definable this way. The Cayley recursion has no strict
layer. Its only strictness is the \(\beta\eta\)-associativity of
function composition, which every type theory already has, and which it
exploits through Cayley's theorem instead of through a second equality.

\paragraph{Displayed and simplicial type theories.}

Displayed type theory
(\citeproc{ref-KolomatskaiaShulman2023}{Kolomatskaia and Shulman 2023})
extends type theory with a modal form of internal unary parametricity
(``display''), in which semi-simplicial types become definable as a
coinductive type. Simplicial type theory
(\citeproc{ref-RiehlShulman2017}{Riehl and Shulman 2017};
\citeproc{ref-GratzerWeinbergerBuchholtz2024}{Gratzer et al. 2024}) adds
a directed interval and shapes, in which Segal and Rezk types are
directly expressible, and the directed glue types of Gratzer et al.
(\citeproc{ref-GratzerWeinbergerBuchholtz2024}{2024}) are the model for
the collages of \cref{def:collage}. The present approach is closest in
spirit to these. The difference is that everything is done with an
\emph{axiom} about a univalent universe, with no new judgmental
structure, so that the usual semantics of HoTT applies. This is the
advantage Lord emphasizes for \(\PA\) itself
(\citeproc{ref-Lord2026PA}{Lord 2026}). The universe cannot be a
standard one, though: it must be one for which \(\PA\) holds, such as a
subuniverse of modal types.

\paragraph{Other constructions of semi-simplicial types.}

After presenting this work on 13 December 2026, the author learned of
two constructions of semi-simplicial types by Buchholtz, both
formalized: one from the Parametricity Axiom
(\citeproc{ref-Buchholtz2026Uniform}{Buchholtz 2026b}), and one from the
axiom of choice and the principle that every type is covered by a set
(\citeproc{ref-Buchholtz2026Classical}{Buchholtz 2026a}). Both proceed
directly, by adding a family over the type of boundaries at each stage,
and are compared with the explicit definition through dimension 3. Here,
semi-simplicial types arise instead from the Cayley recursion, by way of
\(\infty\)-functors, and the comparison holds in every degree
(\cref{thm:sst-all}).

\paragraph{Internal parametricity.}

The relational tradition of Reynolds (\citeproc{ref-Reynolds1983}{1983})
has been internalized in several ways: by adding a bridge interval
(\citeproc{ref-BernardyCoquandMoulin2015}{Bernardy et al. 2015};
\citeproc{ref-CavalloHarper2021}{Cavallo and Harper 2021}), by
modalities (\citeproc{ref-NuytsVezzosiDevriese2017}{Nuyts et al. 2017}),
and without an interval at all
(\citeproc{ref-AltenkirchChamounKaposiShulman2024}{Altenkirch et al.
2024}). Lord's axiom is functorial rather than relational, and needs no
new judgmental structure. That is exactly why it can be stated about a
universe in plain HoTT, and why the hom operator of \cref{def:hom} can
be defined uniformly.

\paragraph{Coherence by contractibility.}

Lord shows that a wild category that factors orthogonally to the small
types, as many do under \(\PA\), has exactly one \(k\)-ary composition
operation for every \(k\), and with it an associator, a filler of the
pentagon, and a filler of \(K_5\), and calls such categories
\emph{parametrically coherent} (\citeproc{ref-Lord2026PA}{Lord 2026},
Corollaries 3.3.3 and 3.3.4 and Definition 3.3.7). Their higher
coherences are determined without ever being written down. This is a
different way of using parametricity for coherence. It recognizes
coherent structures among wild ones, by a property that large categories
with enough limits or colimits have, whereas the Cayley recursion
\emph{defines} the type of coherent structures on any graph. Lord notes
that small coherent \(\infty\)-categories cannot be spoken of directly
in that way (\citeproc{ref-Lord2026PA}{Lord 2026, sec. 6.2}); the
recursion does this, for categories without identities. The two
approaches meet in \cref{thm:uniform}, which shows that the universe
itself is uniform, and in \cref{thm:dim,thm:axinf}, which derive the
canonical towers from it.

\paragraph{Higher algebra.}

The relationship between \(A_\infty\)-structures and the Yoneda
(left-regular) embedding is classical in the differential-graded setting
(\citeproc{ref-Seidel2008}{Seidel 2008};
\citeproc{ref-LefevreHasegawa2003}{Lefèvre-Hasegawa 2003};
\citeproc{ref-Lurie2017HA}{Lurie 2017}). The collapse of multiplihedra
onto associahedra for strict targets goes back to Stasheff
(\citeproc{ref-Stasheff1970}{1970}) and is made precise geometrically by
Forcey (\citeproc{ref-Forcey2008a}{2008a}). What appears to be new here
is the use of the collapse as a \emph{recursion} that generates the
coherences, together with the top-cell repair of
\cref{sec:double-counting}.

\section{The Agda formalization}\label{sec:agda}

The accompanying development
(\citeproc{ref-AberleFormalization2026}{Aberlé 2026}) is written in
vanilla Agda (version 2.9.0) with \texttt{-\/-without-K}, without the
standard library. It can be browsed at
\url{https://cbaberle.github.io/coherence-from-cayley/}. It has three
postulates:

\begin{itemize}
\tightlist
\item
  \texttt{funext-isEquiv}: function extensionality, as ``\texttt{happly}
  is an equivalence'';
\item
  \texttt{univalence}: \texttt{idtoeqv} is an equivalence;
\item
  \texttt{PA}: Lord's axiom, \(\const : A \to (\mathsf{Set} \to A)\) is
  an equivalence for \texttt{A\ :\ Set}.
\end{itemize}

The modules in two-level type theory, which have Agda's
\texttt{-\/-two-level} flag, add a fourth: function extensionality for
the equality of the outer level, a standard assumption of two-level type
theory. There are no holes, no unsafe pragmas, and no other postulates.
Everything that does not need the outer level is kept apart from it. The
dimension theorem and its consequences, correctness at levels 1 to 3,
and all of \cref{sec:instances} except \cref{thm:sst-all} are plain
HoTT, with ``for every \(n\)'' a \(\Pi\)-type over the natural numbers
of the theory.

The development has about 207,000 lines in 1,176 modules.
\Cref{thm:correct}, with everything it uses, takes 32,300 lines in 112
modules, and \cref{thm:sst-all} takes 183,700 in 1,053. Most of the
latter is the part of the proof called \emph{Splitting} above: the model
of the language in diagrams over a simplex, and the proof that the two
uses made of it agree. The whole checks from scratch in about nine hours
of processor time, or 70 minutes on a laptop with 18 cores, and needs at
most 28 GB of memory for any one module. The repository also describes
what was needed to keep a development of this size checkable.

We make note of the following features of the formalization. First, the
definitions are \emph{uniform} in the sense required by the coherence
problem: \texttt{S\ :\ ℕ\ →\ Graph\ →\ Set₁} is a single function of an
internal natural number, and \texttt{S\ (suc\ n)\ H} unfolds
\emph{judgmentally} to \texttt{Σ\ (S\ n\ H)\ (Top\ (Stage∞\ n))}.
Second, \(\PA\) enters through a single lemma, \cref{lem:prop-null},
which is applied in seven modules: for \cref{thm:shp-id} and
\cref{lem:cone}; for \cref{thm:uniform}, and a direct proof of the first
instance of \(\Axinf\); for the triviality of polymorphic 2-loops in
\cref{rem:why-poly}; and for two lemmas on polymorphic loops and points,
in the \emph{Restriction} step of \cref{thm:sst-all}. It is used in
proofs, and in two constructions: the canonical oracles, and the
structure on \(\Delta_+\). The definitions of \(\Str_0\) and \(\Str_1\)
need only function extensionality and univalence. The proof of
\(\Axinf\) is kept opaque, so no computation ever unfolds it, and the
correctness proofs use only the uniqueness of the canonical oracles.

The module \texttt{Theorems} states the theorems, propositions, lemmas,
and corollaries of this paper that are marked ``formalized'', except
where \cref{tab:agda} says otherwise, and names the module that proves
each.

\begin{small}
\renewcommand{\arraystretch}{1.15}
\begin{longtable}{>{\raggedright\arraybackslash}p{0.44\textwidth}>{\raggedright\arraybackslash}p{0.5\textwidth}}
\caption{The formalized results, with their names in the module \texttt{Theorems} of the Agda development.}\label{tab:agda}\\
Result & Name in \texttt{Theorems} \\ \hline
\endfirsthead
Result & Name in \texttt{Theorems} \\ \hline
\endhead
\cref{def:collage,lem:collage-ends}: collages and their ends & \texttt{collage}, \texttt{collage-⊤}, \texttt{collage-⊥} \\
\cref{lem:prop-null}: small types are $\Prop$-null & \texttt{prop-null} \\
\cref{thm:shp-id}: SHP for the identity family & \texttt{shp-id} \\
\cref{lem:cone}: cone contraction & \texttt{cone-contraction} \\
\cref{thm:shp-bin}: SHP for binary operations & \texttt{shp-bin} \\
\cref{thm:shp-comp}: SHP for composition laws & \texttt{shp-comp} \\
\cref{prop:glue}: normal forms of glue types & \texttt{glue-sections}, \texttt{glue-identity} \\
\cref{thm:uniform}: the universe is uniform & \texttt{universe-uniform}, \texttt{families-uniform} \\
\cref{thm:dim,cor:shape}: dimension of the top cells & \texttt{dimension} \\
\cref{lem:raise}: fixing the ends raises the dimension & \texttt{raise-dimension} \\
\cref{lem:shp-op}: SHP for operations & \texttt{shp-functions}, \texttt{shp-operations} \\
\cref{thm:axinf}: canonical towers & \texttt{canonical-towers} \\
\cref{thm:level1,thm:level2,thm:level3}: correctness at levels 1, 2, and 3 & \texttt{level-1}, \texttt{level-2}, \texttt{level-3} \\
\cref{thm:correct}: correctness at every level & \texttt{correct} \\
\cref{prop:cayley-facets}: the count of the facets & \texttt{facet-count} \\
\cref{prop:resfib}: restriction fibres & \texttt{restriction-fibres} \\
\cref{cor:trunc}: truncation & \texttt{truncation-prop}, \texttt{truncation}, \texttt{truncation-functors} \\
\cref{cor:words}: bounded words & \texttt{bounded-words}, \texttt{bounded-words-functors} \\
\cref{cor:sgp1}: level-1 semigroups & \texttt{semigroups-1} \\
\cref{thm:set-valued}: structures on set-valued graphs & \texttt{set-valued}, \texttt{set-valued-embedding}, \texttt{set-valued-∞} \\
\cref{cor:delta}: the structure on $\Delta_+$ & \texttt{simplex-structure} \\
\cref{thm:sst-all}: semi-simplicial types in every degree & \texttt{sst-every-degree} \\
the same for $N \leq 4$, directly & \texttt{sst-1}, \texttt{sst-2}, \texttt{sst-3}, \texttt{sst-4} \\
\cref{thm:j4-cube}: $J_4$ with a strict target & \texttt{j4-cube} \\
\cref{thm:sst-levelwise}: levelwise sets, groupoids, and 2-types & \texttt{levelwise-sets}, \texttt{levelwise-groupoids}, \texttt{levelwise-2-types} \\
\cref{prop:prop-null}: the $\Prop$-null types & \texttt{prop-null-types-satisfy-PA}, \texttt{PA→all-prop-null}, \texttt{all-prop-null→PA}, \texttt{Bool-null→¬WLEM}, \texttt{¬WLEM→Bool-null}, \texttt{WLEM→prop-null-is-prop}; the other parts, and \cref{prop:T-PA}(2), are in \texttt{Recursion.PropNullTypes} \\
\end{longtable}
\end{small}

The heart of the definitions is short enough to quote in full:

\begin{Shaded}
\begin{Highlighting}[]
\CommentTok{{-}{-} Recursion.Step, at a fixed Ob}
\NormalTok{step }\OtherTok{:} \OtherTok{(}\NormalTok{st }\OtherTok{:}\NormalTok{ Stage}\OtherTok{)} \OtherTok{→}\NormalTok{ Oracle st }\OtherTok{→}\NormalTok{ Stage}
\NormalTok{step st c }\OtherTok{=} \KeywordTok{record}
  \OtherTok{\{}\NormalTok{ Str  }\OtherTok{=} \OtherTok{λ}\NormalTok{ H }\OtherTok{→}\NormalTok{ Σ }\OtherTok{(}\NormalTok{Str st H}\OtherTok{)} \OtherTok{(}\NormalTok{Top st}\OtherTok{)}
  \OtherTok{;}\NormalTok{ Prev }\OtherTok{=}\NormalTok{ Str st}
  \OtherTok{;}\NormalTok{ down }\OtherTok{=}\NormalTok{ fst}
  \OtherTok{;}\NormalTok{ mul  }\OtherTok{=} \OtherTok{λ}\NormalTok{ s }\OtherTok{→}\NormalTok{ mul st }\OtherTok{(}\NormalTok{fst s}\OtherTok{)}
  \OtherTok{;}\NormalTok{ can  }\OtherTok{=} \OtherTok{λ}\NormalTok{ Ob\textquotesingle{} P }\OtherTok{→}\NormalTok{ can st Ob\textquotesingle{} P , c Ob\textquotesingle{} P}
  \OtherTok{;}\NormalTok{ ι    }\OtherTok{=} \OtherTok{λ}\NormalTok{ s }\OtherTok{→}\NormalTok{ fst }\OtherTok{(}\NormalTok{snd s}\OtherTok{)}
  \OtherTok{\}}

\CommentTok{{-}{-} Recursion.Oracles, for every type of objects}
\NormalTok{step\textquotesingle{} }\OtherTok{:} \OtherTok{(}\NormalTok{st }\OtherTok{:}\NormalTok{ Stage\textquotesingle{}}\OtherTok{)} \OtherTok{→}\NormalTok{ Oracle\textquotesingle{} st }\OtherTok{→}\NormalTok{ Stage\textquotesingle{}}
\NormalTok{step\textquotesingle{} st c Ob }\OtherTok{=}\NormalTok{ C}\OtherTok{.}\NormalTok{step Ob }\OtherTok{(}\NormalTok{st Ob}\OtherTok{)} \OtherTok{(}\NormalTok{c Ob}\OtherTok{)}

\KeywordTok{mutual}
\NormalTok{  Partial\textquotesingle{} }\OtherTok{:}\NormalTok{ ℕ }\OtherTok{→} \DataTypeTok{Set₂}
\NormalTok{  Partial\textquotesingle{} zero    }\OtherTok{=}\NormalTok{ ⊤₂}
\NormalTok{  Partial\textquotesingle{} }\OtherTok{(}\NormalTok{suc n}\OtherTok{)} \OtherTok{=}\NormalTok{ Σ }\OtherTok{(}\NormalTok{Partial\textquotesingle{} n}\OtherTok{)} \OtherTok{(λ}\NormalTok{ p }\OtherTok{→}\NormalTok{ Oracle\textquotesingle{} }\OtherTok{(}\NormalTok{stageAt\textquotesingle{} n p}\OtherTok{))}

\NormalTok{  stageAt\textquotesingle{} }\OtherTok{:} \OtherTok{(}\NormalTok{n }\OtherTok{:}\NormalTok{ ℕ}\OtherTok{)} \OtherTok{→}\NormalTok{ Partial\textquotesingle{} n }\OtherTok{→}\NormalTok{ Stage\textquotesingle{}}
\NormalTok{  stageAt\textquotesingle{} zero    }\OtherTok{\_}       \OtherTok{=}\NormalTok{ stage₀\textquotesingle{}}
\NormalTok{  stageAt\textquotesingle{} }\OtherTok{(}\NormalTok{suc n}\OtherTok{)} \OtherTok{(}\NormalTok{p , c}\OtherTok{)} \OtherTok{=}\NormalTok{ step\textquotesingle{} }\OtherTok{(}\NormalTok{stageAt\textquotesingle{} n p}\OtherTok{)}\NormalTok{ c}
\end{Highlighting}
\end{Shaded}

The correctness theorems at levels 1 to 3 read

\begin{Shaded}
\begin{Highlighting}[]
\NormalTok{S₁≃Assoc }\OtherTok{:} \OtherTok{\{}\NormalTok{H }\OtherTok{:}\NormalTok{ Graph}\OtherTok{\}} \OtherTok{→}\NormalTok{ S }\DecValTok{1}\NormalTok{ H ≃ Σ }\OtherTok{(}\NormalTok{Comp H}\OtherTok{)}\NormalTok{ Assoc}
\NormalTok{S₂≃Pent  }\OtherTok{:} \OtherTok{\{}\NormalTok{H }\OtherTok{:}\NormalTok{ Graph}\OtherTok{\}} \OtherTok{→}\NormalTok{ S }\DecValTok{2}\NormalTok{ H ≃ Σ }\OtherTok{(}\NormalTok{Comp H}\OtherTok{)} \OtherTok{(λ}\NormalTok{ m }\OtherTok{→}\NormalTok{ Σ }\OtherTok{(}\NormalTok{Assoc m}\OtherTok{)} \OtherTok{(}\NormalTok{Pent m}\OtherTok{))}
\NormalTok{S₃K      }\OtherTok{:} \OtherTok{\{}\NormalTok{G }\OtherTok{:}\NormalTok{ Graph}\OtherTok{\}} \OtherTok{→}\NormalTok{ S }\DecValTok{3}\NormalTok{ G ≃ Σ }\OtherTok{(}\NormalTok{Comp G}\OtherTok{)} \OtherTok{(λ}\NormalTok{ m }\OtherTok{→}\NormalTok{ Σ }\OtherTok{(}\NormalTok{Assoc m}\OtherTok{)} \OtherTok{(λ}\NormalTok{ α }\OtherTok{→}
\NormalTok{                                    Σ }\OtherTok{(}\NormalTok{Pent m α}\OtherTok{)} \OtherTok{(}\NormalTok{K5 m α}\OtherTok{)))}
\end{Highlighting}
\end{Shaded}

with \texttt{Assoc\ m} and \texttt{Pent\ m\ α} the types displayed in
\cref{thm:level1,thm:level2}, and \texttt{K5\ m\ α\ π} the type of
\(K_5\)-fillers of \cref{app:level3}, and the two theorems about every
numeral read

\begin{Shaded}
\begin{Highlighting}[]
\NormalTok{correct }\OtherTok{:} \OtherTok{(}\NormalTok{k }\OtherTok{:}\NormalTok{ ℕᵉ}\OtherTok{)} \OtherTok{\{}\NormalTok{Ob }\OtherTok{:} \DataTypeTok{Set}\OtherTok{\}} \OtherTok{\{}\NormalTok{H }\OtherTok{:}\NormalTok{ Ob }\OtherTok{→}\NormalTok{ Ob }\OtherTok{→} \DataTypeTok{Set}\OtherTok{\}} \OtherTok{→}\NormalTok{ S Ob ⌈ k ⌉ H ≃ 𝔸 Ob k H}
\NormalTok{SST≃Dep }\OtherTok{:} \OtherTok{(}\NormalTok{N }\OtherTok{:}\NormalTok{ ℕᵉ}\OtherTok{)} \OtherTok{→}\NormalTok{ SST≤ ⌈ N ⌉ ≃ Dep≤ N}
\end{Highlighting}
\end{Shaded}

Here \texttt{ℕᵉ} is the type of outer natural numbers, and \texttt{⌈\_⌉}
maps them to the inner ones, which index the structures \texttt{S} and
the types \texttt{SST≤} of the recursion. The type \texttt{𝔸\ Ob\ k\ H}
of composition laws with \(k\) cells, and the dependent tower
\texttt{Dep≤\ N}, are defined by recursion on the outer number.

The language \(\mathcal{L}\) of \cref{sec:cayley-translation} is
represented by its syntax: contexts, types, objects, substitutions,
terms, and conversions, as mutually inductive families of the outer
level, interpreted in any graph with a composition. The Cayley
translation is a function on this syntax, and the cells \(\mathsf{K}_n\)
are defined for all \(n\) by iterating it. Since conversions are data,
the syntax does not have to be quotiented. The interpretation of a
translated term is never computed at a closed cell, which is far too
large; everything is proved for generic syntax, clause by clause. For
\(\mathsf{K}_4\) and \(\mathsf{K}_5\) the interpretation is computed in
the same way, and compared with the cells of
\cref{thm:level2,thm:level3}.

\section*{AI use}

This work was carried out in collaboration with Anthropic's Claude (Opus
5.5, and Opus 5.6 from 21 December), in conversation and in Claude Code,
in December 2026. The division of labor was as follows.

The central idea of obtaining higher coherences by iterating Cayley's
theorem is the author's, and predates this collaboration. It had been
set aside because of two obstacles: showing that the universe carries
the structure defined at each preceding level, and deriving each level's
homomorphism data automatically. On returning to the idea in December
2026, the author recognized that Lord's Parametricity Axiom resolves
both. The notion of uniform category used in \cref{thm:uniform} was
developed and described publicly by the author in January
2026.\footnote{https://mathstodon.xyz/@cbaberle/115991751815057453}

Claude contributed substantially to developing the construction into its
present form. The repair of the double counting by restricting to top
cells (\cref{sec:double-counting}) and the normal forms of glue types
(\cref{prop:glue}) are due to Claude. The polymorphism of the oracles in
the type of objects (\cref{rem:why-poly}), and the subuniverse
\(\U_{\Prop}\) with the ladder of axioms in \cref{sec:coherence}, are
due to the author. The dimension theorem and the resulting proof of
\(\Axinf\) (\cref{thm:dim,thm:axinf}), and the design of the two-level
formalization of the Cayley translation
(\cref{sec:cayley-translation,sec:agda}), were proposed by the author
and worked out and formalized by Claude. The proofs of correctness at
every level (\cref{thm:correct}) and of the comparison of
semi-simplicial types in every degree (\cref{thm:sst-all}) were worked
out and formalized by Claude, under the author's direction.

The Agda formalization (\cref{sec:agda}) was written largely by Claude,
in Claude Code, from proof sketches and plans by the author. The author
has checked that the formal statements of the results marked
``formalized'' in this paper correspond to their statements here. The
author has read and understood every proof in this paper and takes full
responsibility for any errors.

The text was written by both the author and Claude in roughly equal
parts, and has been through multiple rounds of revision by both.

\section*{Acknowledgments}

The author thanks Steve Awodey, Mike Shulman, and Astra Kolomatskaia for
encouragement, comments, and questions during the preparation of this
work, which helped to bring it to its present form.

\section*{References}

\protect\phantomsection\label{refs}

\appendix

\section{The level-2 computation}\label{app:level2}

This appendix carries out the computation of \cref{sec:level2}. It is
the informal counterpart of the proof of \cref{thm:level2}. The
identification of top cells with hexagon fillers below is steps
(i)--(iii) of that proof, and the evaluation at \(w\) is step (iv).

Fix a type \(X\) with \(s := (m, \alpha) : \Str_1(\mathsf{B}X)\),
written \(\mathsf{mul}(x, y) =: xy\), with
\(\alpha_{x,y,z} : (xy)z = x(yz)\) the associator delivered by
\cref{thm:level1}. Since \(s\) is a level-1 structure, its top cell is
level-0 hom data for \(L\). By \cref{thm:shp-comp} this is a family
\(\varphi_{x,y} : L(xy) = L(x) \circ L(y)\) with
\(\mathsf{happly}(\varphi_{x,y})(w) = \alpha_{x,y,w}\), and this is
\(\iota(s)\). The canonical level-1 structure on the strict target is
\((\circ, \refl)\).

A level-1 hom structure on \(L\) from \(s\) to \((\circ, \refl)\)
consists, by step (i), of level-0 hom data \(\psi\) for \(L\) together
with a \emph{dependent} hom between the two top cells, \(\alpha\) and
\(\refl\), over \(\psi\). The restriction condition in \(\Tp_1(s)\)
fixes \(\psi := \varphi\). By step (iii), the dependent hom is the
relational interpretation of the associativity equation
\(m(m(g,f),h) = m(g, m(f,h))\) along \(L\). It is an equality between
the two ways of going from \(L((xy)z)\) to
\(L(x) \circ (L(y) \circ L(z))\), i.e.~a filler for the hexagon of
\cref{fig:hex-pent}: \[
\ap_L(\alpha_{x,y,z}) \cdot \varphi_{x, yz} \cdot \ap_{L(x) \circ -}(\varphi_{y,z})
\;=\;
\varphi_{xy, z} \cdot \ap_{- \circ L(z)}(\varphi_{x,y}) \cdot \alpha^{\Endo}_{Lx, Ly, Lz}.
\] Now \(\alpha^{\Endo} \equiv \refl\), and \(\mathsf{happly}(-)(w)\) is
a homomorphism for path composition, with \[
\begin{array}{rcl}
\mathsf{happly}(\ap_L(\alpha_{x,y,z}))(w) & = & \ap_{u \mapsto uw}(\alpha_{x,y,z}), \\
\mathsf{happly}(\varphi_{x, yz})(w) & = & \alpha_{x, yz, w}, \\
\mathsf{happly}(\ap_{L(x) \circ -}(\varphi_{y,z}))(w) & = & \ap_{u \mapsto xu}(\alpha_{y,z,w}), \\
\mathsf{happly}(\varphi_{xy, z})(w) & = & \alpha_{xy, z, w}, \\
\mathsf{happly}(\ap_{- \circ L(z)}(\varphi_{x,y}))(w) & = & \alpha_{x, y, zw}.
\end{array}
\] By function extensionality, the type of top cells over \(s\) is
therefore equivalent to \[
\textstyle\prod_{x,y,z,w}\ \ap_{u \mapsto uw}(\alpha_{x,y,z}) \cdot \alpha_{x,yz,w} \cdot \ap_{u \mapsto xu}(\alpha_{y,z,w}) \;=\; \alpha_{xy,z,w} \cdot \alpha_{x,y,zw}.
\] This is \(\mathsf{Pent}(m, \alpha)\) of \cref{thm:level2} at
\((g, f, h, k) := (x, y, z, w)\), up to the orientation of the
identification and the bracketing of the three-fold composite, both of
which are immaterial up to equivalence. Note that the extra variable
\(w\), the argument at which \(L\)'s values are evaluated, has become
the \emph{last} letter of the pentagon. The four-letter coherence arises
from a three-letter homomorphism condition, exactly as in
\cref{prop:facets} with \(k = 3\).

\section{The level-3 computation}\label{app:level3}

This appendix describes Mac Lane's associahedron \(K_5\) as the Cayley
translation of the pentagon, and lists where each step of the proof of
\cref{thm:level3} lives in the formalization.

Fix \(m\), an associator \(\alpha\), a pentagonator \(\pi\), and
composable \(l : y \to z\), \(k : z \to x\), \(h : x \to a\),
\(f : a \to b\), and \(g : b \to d\). The top face of \(K_5\) is
\(\pi_{g,f,h,k}\) composed with \(l\). Its five vertices are the
bracketings of \(gfhk\), composed with \(l\). From each vertex, the lift
\(V_l\) of the Cayley translation leads to the right normal form
\(g(f(h(kl)))\). For example, \[
V_l\big(((gf)h)k\big) = \alpha_{(gf)h,k,l} \cdot \alpha_{gf,h,kl} \cdot \alpha_{g,f,h(kl)}, \qquad
V_l\big((gf)(hk)\big) = \alpha_{gf,hk,l} \cdot \ap_{gf\,(-)}(\alpha_{h,k,l}) \cdot \alpha_{g,f,h(kl)}.
\] Over each edge of the pentagon stands a lateral face \(\hat S_i\), a
square \[
V_l(P) \;=\; \ap_{(-)\,l}(e) \cdot V_l(Q)
\] for an edge \(e : P = Q\). It is the Cayley translation of \(e\) at
the world \(l\) (\cref{tab:K5}). A \(K_5\)-filler is a 3-path \[
(\hat S_1 \boxplus \hat S_2) \cdot (\pi_{g,f,h,k}\,l) \;=\; \hat S_3 \boxplus \hat S_4 \boxplus \hat S_5,
\] where \(\boxplus\) is horizontal pasting of squares, and the top face
\(\pi_{g,f,h,k}\,l\) acts on the bottom edge of the pasted square.

\begin{table}[ht]
\centering
\small
\renewcommand{\arraystretch}{1.3}
\begin{tabular}{p{0.15\textwidth}p{0.36\textwidth}p{0.36\textwidth}}
edge $e$ & clause of $\mathcal{C}_l$ & lateral face of $K_5$ \\ \hline
$\alpha_{gf,h,k}$ & cell at a composite argument: J-extension along the lift $\alpha_{g,f,h(kl)}$ of $gf$ & $\hat S_1$: $\pi_{gf,h,k,l}$, whiskered by $\alpha_{g,f,h(kl)}$ \\
$\alpha_{g,f,hk}$ & cell at a composite argument: J-extension along the lift $\alpha_{h,k,l}$ of $hk$ & $\hat S_2$: the naturality square of $\alpha_{g,f,-}$ along $\alpha_{h,k,l}$, then $\pi_{g,f,hk,l}$ \\
$\alpha_{g,f,h}\,k$ & $\ap$ along $(-)\,k$: naturality of $\mathcal{C}(m) = \alpha_{-,k,l}$, then the world shifts to $kl$ & $\hat S_3$: the naturality square of $\alpha_{-,k,l}$ along $\alpha_{g,f,h}$, then $\pi_{g,f,h,kl}$ \\
$\alpha_{g,fh,k}$ & cell at a composite argument: J-extension along the lift $\alpha_{f,h,kl}$ of $fh$ & $\hat S_4$: $\pi_{g,fh,k,l}$, whiskered by $g\,\alpha_{f,h,kl}$ \\
$g\,\alpha_{f,h,k}$ & $\ap$ along $g\,(-)$: naturality of $\alpha_{g,-,l}$, then $g$ applied to the translation & $\hat S_5$: the naturality square of $\alpha_{g,-,l}$ along $\alpha_{f,h,k}$, then $g\,\pi_{f,h,k,l}$ \\
$\pi_{g,f,h,k}$ & the cell itself & the top face, $\pi_{g,f,h,k}\,l$ \\
\end{tabular}
\caption{The faces of $K_5$ as clauses of the Cayley translation of the pentagon. Between them they contain the six pentagons and the three naturality squares of $K_5$, each once.}
\label{tab:K5}
\end{table}

The same reading works at every level. By \cref{prop:cayley-facets}, the
translation of a facet of \(\mathsf{K}_k\) is a pasting of one or two
facets of \(\mathsf{K}_{k+1}\), up to degenerate cells.
\Cref{tab:clauses} lists them, by the kind of the facet, and
\cref{tab:K5} is its instance at \(k = 4\).

\begin{table}[ht]
\centering
\small
\renewcommand{\arraystretch}{1.3}
\begin{tabular}{>{\raggedright\arraybackslash}p{0.2\textwidth}>{\raggedright\arraybackslash}p{0.18\textwidth}>{\raggedright\arraybackslash}p{0.24\textwidth}>{\raggedright\arraybackslash}p{0.26\textwidth}}
facet of $\mathsf{K}_k$, with block $B$ & clause of $\mathcal{C}_w$ & the same block & a second facet \\ \hline
the top face, $c_{k-1}(\vec x)\,x_k$ & $\ap$ along $(-)\,x_k$ & the naturality cell of $\alpha_{-,x_k,w}$ along $c_{k-1}(\vec x)$ & block $x_k\,w$: $c_k(x_1, \dots, x_{k-1}, x_k w)$, by the shift of world \\
$x_1\,c_{k-1}(x_2, \dots, x_k)$ & $\ap$ along $x_1\,(-)$ & the naturality cell of $\alpha_{x_1,-,w}$ along $c_{k-1}(x_2, \dots, x_k)$ & block $B\,w$: $x_1\,c_k(x_2, \dots, x_k, w)$ \\
$c_{k-1}$ at a composite letter $B$ & J-extension along the lift of $B$ & $c_k$ at the composite letter $B$ & block $B\,w$, if $B$ ends the word: the naturality cell of $c_{k-1}$ in its last letter, along $\alpha(B, w)$ \\
the naturality cell of $c_r$ along $c_s(B)$ & translation of a naturality cell & the naturality cell of $c_{r+1}(\dots, w)$ along $c_s(B)$ & block $B\,w$, if $B$ ends the word: the naturality cell of $c_r$ in its last letter, along $c_{s+1}(B, w)$ \\
\end{tabular}
\caption{What the Cayley translation of a facet of $\mathsf{K}_k$ contributes to the boundary of $\mathsf{K}_{k+1}$, up to degenerate cells, in the proof of \cref{prop:cayley-facets}.}
\label{tab:clauses}
\end{table}

In the formalization, in the folder \texttt{LowLevels}:

\begin{itemize}
\tightlist
\item
  \textbf{The type.} The type of \(K_5\)-fillers is \texttt{K5}, in
  \texttt{Level3.MacLaneK5}. The square algebra (whiskering, pasting a
  naturality square, applying a function to a square) is defined there
  by path induction.
\item
  \textbf{The faces as clauses.} \texttt{Cells.K5FromK4} defines the
  J-extensions of the pentagonator at a lifted second and third argument
  by induction on the lift alone.

  \begin{itemize}
  \tightlist
  \item
    At the actual lifts, their types are the types of \(\hat S_4\) and
    \(\hat S_2\) judgmentally, and they agree with the explicitly
    conjugated faces.
  \item
    The faces \(\hat S_1\), \(\hat S_3\), and \(\hat S_5\) are literally
    the corresponding clauses.
  \item
    Hence the Cayley translation of the pentagon, \texttt{K5T}, is
    equivalent to \texttt{K5}.
  \end{itemize}
\item
  \textbf{Facets.} \texttt{Cells.Facets} has the count of
  \cref{prop:cayley-facets}, for every \(k\). \texttt{Cells.K4K5K6}
  computes \(\mathsf{K}_4\), \(\mathsf{K}_5\), and \(\mathsf{K}_6\)
  clause by clause, and \texttt{Cells.FacetsK6} splits the boundaries of
  the last two into their facets.
\item
  \textbf{The proof of \cref{thm:level3}}, in \texttt{Level3}:

  \begin{itemize}
  \tightlist
  \item
    the explicit bases, \texttt{Base0}, \texttt{Base1}, and
    \texttt{Base2};
  \item
    the two structure identity principles, in
    \texttt{IdentityPrinciple1} and in \texttt{IdentityPrinciple2};
  \item
    paths in fibres, \texttt{FibrePoints};
  \item
    the core lemma, \texttt{CoreLemma1} to \texttt{CoreLemma3}, whose
    output is the multiplihedron \(J_4\), in \texttt{Multiplihedron};
  \item
    the compatibility of the two clauses, \texttt{BaseFibration} and
    \texttt{ClauseCompatibility};
  \item
    the evaluation of \(J_4\) to \(K_5\), \texttt{MultiplihedronFaces}.
    There the five evaluated lateral squares are identified with
    \(\hat S_1, \dots, \hat S_5\) by five lemmas, one for each of the
    first five rows of \cref{tab:K5}, and the evaluated top face is the
    pentagon.
  \item
    The theorem itself is \texttt{S₃K}, in \texttt{Correctness}.
  \end{itemize}
\end{itemize}


\begin{CSLReferences}{1}{1}
\bibitem[\citeproctext]{ref-Aberle2024}
Aberlé, Corinthia Beatrix. 2024. {``Parametricity via Cohesion.''}
\emph{Electronic Notes in Theoretical Informatics and Computer Science}
4.

\bibitem[\citeproctext]{ref-AberleFormalization2026}
Aberlé, Corinthia Beatrix. 2026. \emph{Coherence from {C}ayley: The
{A}gda Formalization}. Formalization in Agda,
\url{https://github.com/cbaberle/coherence-from-cayley}.

\bibitem[\citeproctext]{ref-AltenkirchCapriottiKraus2016}
Altenkirch, Thorsten, Paolo Capriotti, and Nicolai Kraus. 2016.
{``Extending Homotopy Type Theory with Strict Equality.''} \emph{25th
EACSL Annual Conference on Computer Science Logic (CSL 2016)}, LIPIcs,
vol. 62: 21:1--17.

\bibitem[\citeproctext]{ref-AltenkirchChamounKaposiShulman2024}
Altenkirch, Thorsten, Yorgo Chamoun, Ambrus Kaposi, and Michael Shulman.
2024. {``Internal Parametricity, Without an Interval.''}
\emph{Proceedings of the ACM on Programming Languages} 8 (POPL).

\bibitem[\citeproctext]{ref-Annenkov2023}
Annenkov, Danil, Paolo Capriotti, Nicolai Kraus, and Christian Sattler.
2023. {``Two-Level Type Theory and Applications.''} \emph{Mathematical
Structures in Computer Science} 33 (8): 688--743.

\bibitem[\citeproctext]{ref-BernardyCoquandMoulin2015}
Bernardy, Jean-Philippe, Thierry Coquand, and Guilhem Moulin. 2015. {``A
Presheaf Model of Parametric Type Theory.''} \emph{Mathematical
Foundations of Programming Semantics (MFPS XXXI)}, Electronic notes in
theoretical computer science, vol. 319: 67--82.

\bibitem[\citeproctext]{ref-BernardyJanssonPaterson2012}
Bernardy, Jean-Philippe, Patrik Jansson, and Ross Paterson. 2012.
{``Proofs for Free: Parametricity for Dependent Types.''} \emph{Journal
of Functional Programming} 22 (2): 107--52.
\url{https://doi.org/10.1017/S0956796812000056}.

\bibitem[\citeproctext]{ref-BoardmanVogt1973}
Boardman, J. Michael, and Rainer M. Vogt. 1973. \emph{Homotopy Invariant
Algebraic Structures on Topological Spaces}. Vol. 347. Lecture Notes in
Mathematics. Springer.

\bibitem[\citeproctext]{ref-BELS2018}
Booij, Auke B., Martín H. Escardó, Peter LeFanu Lumsdaine, and Michael
Shulman. 2018. {``Parametricity, Automorphisms of the Universe, and
Excluded Middle.''} \emph{22nd International Conference on Types for
Proofs and Programs ({TYPES} 2016)}, Leibniz international proceedings
in informatics (LIPIcs), vol. 97: 7:1--14.
\url{https://doi.org/10.4230/LIPIcs.TYPES.2016.7}.

\bibitem[\citeproctext]{ref-Buchholtz2026Classical}
Buchholtz, Ulrik. 2026a. \emph{Semi-Simplicial Types from Classical
Choice}. Formalization in {AnTT},
\url{https://github.com/UlrikBuchholtz/classical-sst}, commit
4977844324, 20 December 2026.

\bibitem[\citeproctext]{ref-Buchholtz2026Uniform}
Buchholtz, Ulrik. 2026b. \emph{Semi-Simplicial Types from Uniformity}.
Formalization in {Agda},
\url{https://github.com/UlrikBuchholtz/uniform-sst}, commit 0c3d1f92fe,
15 December 2026.

\bibitem[\citeproctext]{ref-CapriottiKraus2018}
Capriotti, Paolo, and Nicolai Kraus. 2018. {``Univalent Higher
Categories via Complete Semi-{S}egal Types.''} \emph{Proceedings of the
ACM on Programming Languages} 2 (POPL): 44:1--29.

\bibitem[\citeproctext]{ref-CavalloHarper2021}
Cavallo, Evan, and Robert Harper. 2021. {``Internal Parametricity for
Cubical Type Theory.''} \emph{Logical Methods in Computer Science} 17
(4).

\bibitem[\citeproctext]{ref-Cayley1854}
Cayley, Arthur. 1854. {``On the Theory of Groups, as Depending on the
Symbolic Equation \(\theta^n = 1\).''} \emph{Philosophical Magazine} 7
(42): 40--47.

\bibitem[\citeproctext]{ref-Forcey2008a}
Forcey, Stefan. 2008a. {``Convex Hull Realizations of the
Multiplihedra.''} \emph{Topology and Its Applications} 156 (2): 326--47.

\bibitem[\citeproctext]{ref-Forcey2008b}
Forcey, Stefan. 2008b. {``Quotients of the Multiplihedron as
Categorified Associahedra.''} \emph{Homology, Homotopy and Applications}
10 (2): 227--56.

\bibitem[\citeproctext]{ref-GratzerWeinbergerBuchholtz2024}
Gratzer, Daniel, Jonathan Weinberger, and Ulrik Buchholtz. 2024.
\emph{Directed Univalence in Simplicial Homotopy Type Theory}.
arXiv:2407.09146.

\bibitem[\citeproctext]{ref-Herbelin2015}
Herbelin, Hugo. 2015. {``A Dependently-Typed Construction of
Semi-Simplicial Types.''} \emph{Mathematical Structures in Computer
Science} 25 (5): 1116--31.

\bibitem[\citeproctext]{ref-KolomatskaiaShulman2023}
Kolomatskaia, Astra, and Michael Shulman. 2023. \emph{Displayed Type
Theory and Semi-Simplicial Types}. arXiv:2311.18781.

\bibitem[\citeproctext]{ref-LefevreHasegawa2003}
Lefèvre-Hasegawa, Kenji. 2003. {``Sur Les
{\(A_\infty\)}-Cat{é}gories.''} PhD thesis, Universit{é} Paris 7.

\bibitem[\citeproctext]{ref-Lord2025}
Lord, Jem. 2025. \emph{Easy Parametricity}. Abstract, Workshop on
Homotopy Type Theory and Univalent Foundations ({HoTT/UF} 2025).

\bibitem[\citeproctext]{ref-Lord2026PA}
Lord, Jem. 2026. \emph{The Parametricity Axiom}. arXiv:2612.30913.

\bibitem[\citeproctext]{ref-Lurie2017HA}
Lurie, Jacob. 2017. \emph{Higher Algebra}.

\bibitem[\citeproctext]{ref-MacLane1963}
Mac Lane, Saunders. 1963. {``Natural Associativity and Commutativity.''}
\emph{Rice University Studies} 49 (4): 28--46.

\bibitem[\citeproctext]{ref-NuytsVezzosiDevriese2017}
Nuyts, Andreas, Andrea Vezzosi, and Dominique Devriese. 2017.
{``Parametric Quantifiers for Dependent Type Theory.''}
\emph{Proceedings of the ACM on Programming Languages} 1 (ICFP):
32:1--29.

\bibitem[\citeproctext]{ref-Reynolds1983}
Reynolds, John C. 1983. {``Types, Abstraction and Parametric
Polymorphism.''} \emph{Information Processing 83, Proceedings of the
IFIP 9th World Computer Congress}, 513--23.

\bibitem[\citeproctext]{ref-RiehlShulman2017}
Riehl, Emily, and Michael Shulman. 2017. {``A Type Theory for Synthetic
\(\infty\)-Categories.''} \emph{Higher Structures} 1 (1): 147--224.

\bibitem[\citeproctext]{ref-Seidel2008}
Seidel, Paul. 2008. \emph{Fukaya Categories and {P}icard--{L}efschetz
Theory}. Zurich Lectures in Advanced Mathematics. European Mathematical
Society.

\bibitem[\citeproctext]{ref-Shulman2018}
Shulman, Michael. 2018. {``Brouwer's Fixed-Point Theorem in
Real-Cohesive Homotopy Type Theory.''} \emph{Mathematical Structures in
Computer Science} 28 (6): 856--941.
\url{https://doi.org/10.1017/S0960129517000147}.

\bibitem[\citeproctext]{ref-Shulman2019}
Shulman, Michael. 2019. \emph{All \((\infty,1)\)-Toposes Have Strict
Univalent Universes}. arXiv:1904.07004.

\bibitem[\citeproctext]{ref-Stasheff1970}
Stasheff, James. 1970. \emph{H-Spaces from a Homotopy Point of View}.
Vol. 161. Lecture Notes in Mathematics. Springer.

\bibitem[\citeproctext]{ref-Stasheff1963}
Stasheff, James Dillon. 1963. {``Homotopy Associativity of {H}-Spaces.
{I}, {II}.''} \emph{Transactions of the American Mathematical Society}
108: 275--92, 293--312.

\bibitem[\citeproctext]{ref-HoTTBook}
The Univalent Foundations Program. 2013. \emph{Homotopy Type Theory:
Univalent Foundations of Mathematics}. Institute for Advanced Study.
\url{https://homotopytypetheory.org/book}.

\bibitem[\citeproctext]{ref-Voevodsky2013HTS}
Voevodsky, Vladimir. 2013. {``A Simple Type System with Two Identity
Types.''} Unpublished manuscript.

\end{CSLReferences}
\end{document}